# DFT-level continuum solvation from small molecules to proteins with an equivariant neural network

Yue Yang[1], Hsuan-Hao Hsu[2*] and Shiang-Tai Lin[1]*

[1]Department of Chemical Engineering, National Taiwan University, Taipei 106319, Taiwan

[2]Max Planck Institute for Polymer Research, Ackermannweg 10, 55128 Mainz, Germany

*Corresponding authors: hsuh@mpip-mainz.mpg.de, stlin@ntu.edu.tw

## Abstract

Quantum-chemical solvation models such as COSMO-SAC predict liquid-mixture thermodynamics from molecular structure, but their need for DFT calculations limits the number and size of molecules. We present CosMACE, an equivariant neural network that learns only the electrostatic potential on the solute cavity from frozen MACE-OMol features; an exact solve then gives the screening charges, σ-profile and dielectric energy. For a 104-atom peptide, CosMACE is 86 times faster than its ωB97M-V/def2-TZVP reference, and on one GPU it has been demonstrated for proteins of up to 10,357 atoms. For held-out molecules of up to 580 atoms, σ-profiles differ from the reference by 1–3% (median), closer than cheaper DFT levels. COSMO-SAC predicts nearly the same phase equilibria on CosMACE and DFT surfaces, also with a model trained without these compounds. Octanol/water partition coefficients of 8,984 molecules reveal a size-dependent error of COSMO-SAC, shared by DFT surfaces, that one empirical parameter substantially reduces.

The activity coefficients of a liquid mixture determine its phase equilibria, solubilities and partition coefficients. The COSMO-SAC model (COSMO, conductor-like screening model; SAC, segment activity coefficient) predicts them from a quantum-chemical calculation on each molecule, without experimental data for the components[1-4]. Built on COSMO[5] and sharing its foundations with COSMO-RS[6], it is widely used for chemical, pharmaceutical and polymer systems[7-10]. All molecule-specific information enters through the screening charge density on the molecular surface, summarized in a distribution called the σ-profile, which depends on the three-dimensional structure of a molecule as well as on its atoms[11,12].

This information costs a quantum-chemical calculation for every molecule and each of its conformers, which forces a compromise between the level of theory, the number of molecules, their size and the number of conformers. The largest σ-profile database holds 361,583 molecules of at most 250 g $mol^{-1}$, at semiempirical geometries and with a small basis set[13]; the CHAOS database keeps a higher level of theory for 53,091 molecules[14]. Studies that average over conformers have covered fewer than a thousand compounds[11,12,15,16], and molecules of more than a few hundred atoms, such as proteins, are out of routine reach.

Surrogate models avoid the calculation. σ-Profiles have been estimated from group contributions[17], by machine-learning models on atomic environments[18], SMILES strings[19], molecular graphs[20,21] or pretrained structure-based networks[22], and as the first stage of models for activity coefficients, including our own TeNNet-SAC[23]. They are fast and accurate for common small molecules, but most take a SMILES string or a graph, so one constitution yields one σ-profile. Some also return the cavity area and volume[17,21,23], but none that we found returns the surface potential or the dielectric energy.

We take a different route: instead of the σ-profile itself, we learn the self-consistent electrostatic potential on the cavity surface, from which the σ-profile, the screening charges and the dielectric energy follow exactly. Foundation interatomic potentials make this practical. MACE-OMOL-0 (hereafter MACE-OMol), built on the equivariant MACE architecture[24,25] and trained on OMol25, about $10^8$ density functional theory (DFT) calculations on molecules[26], gives molecular geometries at low cost, and the frozen features of such interatomic potentials already predict other properties of atoms[27]. Neural networks also reproduce molecular electrostatic potentials[28,29], long-range electrostatics through latent charges[30,31] and, with equivariant architectures, quantum-mechanical properties in implicit water from gas-phase geometries[32].

Here we present CosMACE (COSMO with MACE), a network on the frozen features of MACE-OMol that predicts the potential on the COSMO cavity of a DFT calculation (ωB97M-V/def2-TZVP in ORCA[33]). With structures optimized by MACE-OMol, the route from a molecular structure through CosMACE and COSMO-SAC (together, CosMACE-SAC) to activity coefficients needs no quantum-chemical calculation. On held-out molecules, CosMACE reproduces its DFT reference, ωB97M-V/def2-TZVP, more closely than cheaper DFT levels do. Its σ-profiles differ from DFT by a median of 1–3%, and by less than 2% for the three largest structures with a reference (303–580 atoms). On identical CPU nodes, CosMACE is about 86 times faster than DFT for a 104-atom cyclic peptide; on one GPU it takes 0.40 s, about 2,100 times faster than DFT on the CPU. It scales to whole proteins, computing the screening-charge surface of human serum transferrin (10,357 atoms) in about 2.5 h on one GPU. Used in COSMO-SAC, these surfaces give activity coefficients that differ from those on DFT surfaces by no more than the numerical noise of cavity construction. A single CosMACE surface serves all four COSMO-SAC models tested, and a CosMACE model trained on only 7% of the data, excluding all compounds to which COSMO-SAC 2002 was fitted, stays much closer to DFT than COSMO-SAC is to experiment. CosMACE also reproduces the DFT transfer free energies of cyclic-peptide conformers. Finally, octanol/water partition coefficients ($K_{\mathrm{ow}}$) of about 9,000 molecules reveal a size-dependent COSMO-SAC error that a one-parameter empirical correction substantially reduces.

# Results

## CosMACE learns only the potential on the COSMO cavity and takes seconds per conformer

In a COSMO calculation, only the self-consistent electrostatic potential of the solute on the cavity surface requires quantum chemistry. The solvent is replaced by a perfect conductor on the surface of a cavity built from atom-centered spheres, and the screening charges on the surface segments follow from a linear system,

$$\mathbf{A}\,\mathbf{q}^{*} = -\boldsymbol{\phi}, \qquad \mathbf{q}^{\mathrm{corr}} = \mathbf{q}^{*} - \kappa\,\mathbf{A}^{-1}\mathbf{1}, \tag{1}$$

in which $\boldsymbol{\phi}$ is the potential at the segments, the matrix $\mathbf{A}$ depends only on the cavity[5], and the scalar $\kappa$ restores the total screening charge that Gauss’s law requires (Methods). With a smooth cavity construction[34], the segments, their areas and $\mathbf{A}$ are closed-form functions of the atomic positions and radii.

CosMACE predicts the potential on the cavity of a given structure, which we optimize first with MACE-OMol (Fig. 1a). One linear solve of equation (1) then gives the screening charges and the σ-profile. The potential and the screening charges together give the dielectric energy, which contributes to the free energy of each conformer in solution (Methods).

Away from the atoms, the potential of a molecule can be expanded in multipoles of its $N$ atoms,

$$\phi_m = k_e \sum_{i=1}^{N} \left[ \frac{q_i}{r_{mi}} + \frac{\mathbf{p}_i \cdot \hat{\mathbf{r}}_{mi}}{r_{mi}^{2}} + \frac{\hat{\mathbf{r}}_{mi}^{\top} \boldsymbol{\Theta}_i \, \hat{\mathbf{r}}_{mi}}{r_{mi}^{3}} + O\left(r_{mi}^{-4}\right) \right], \tag{2}$$

in which $r_{mi}$ and $\hat{\mathbf{r}}_{mi}$ are the length and direction of the vector from atom $i$ to segment $m$, $k_e$ is the Coulomb constant, and $q_i$, $\mathbf{p}_i$ and $\boldsymbol{\Theta}_i$ are the charge, dipole and traceless quadrupole of the atom. The design of CosMACE follows this expansion with a long-range multipole term and a short-range term (Fig. 2; Methods):

$$\hat{\phi}_m = \hat{\phi}_m^{\mathrm{mp}} + \hat{\phi}_m^{\mathrm{short}} \tag{3}$$

The long-range term has the form of the first three orders, screened near the atoms. Everything else fades quickly with distance and is left to the short-range term.

Both terms start from the frozen feature vector of MACE-OMol[25,26], refined by a small trainable equivariant adapter. Following the probe-point approach of electron-density model-s[35,36], the short-range term collects at each segment the features of atoms within 5 Å, projected onto the direction to that segment and weighted by distance. The latent atomic multipoles of the long-range term are learned only from the surface potential; the term has no cutoff and its charges sum to the total charge, so it carries the far field, including the Coulomb field of an ion. Of the two, the long-range term accounts for most of the DFT potential and the short-range term adds the fine detail (Fig. 2c). The latent multipoles reproduce the molecular dipole, although no dipole was used in training (Extended Data Fig. 1; Supplementary Note 1). CosMACE was trained on 45,098 DFT surfaces of closed-shell molecules, ions, ion pairs, zwitterions and clusters, covering 22 elements, nearly all at the ωB97M-V level (Methods).

Each component of CosMACE contributes to its accuracy (Extended Data Fig. 2). In ablations on a 7% subset of the training data (Methods), tested on held-out molecules, replacing the frozen MACE-OMol features by a network trained from scratch raised the median errors in the potential, the σ-profile and infinite-dilution activity coefficients ($\ln \gamma^{\infty}$) in 18 solvents by 97–145%, and removing the short-range term or all angular information raised them by 68–135% (Extended Data Fig. 2a). Removing the long-range term raised them by only 19–25%, but the error grew with the length of a peptide chain: at 48 Å, the potential gradient was only 0.73 times that of DFT, against 1.04 with the term (Extended Data Fig. 2b). On the three largest structures with ωB97M-V references, removing it raised the potential error by 39–130% (Supplementary Note 2). The long-range term is therefore needed for large molecules.

CosMACE is much faster than the DFT calculation it replaces. For a 104-atom cyclic peptide, the ωB97M-V COSMO single point takes 14 min on a 36-core CPU node and CosMACE takes 9.7 s on an identical node, about 86 times faster from the optimized geometry to the screening charges; for the 168-atom chignolin it is about 105 times faster (Fig. 1b; Methods). On the CPU, most of the time goes to the exact charge solve. On one NVIDIA H200 GPU, CosMACE takes 0.40 s, about 2,100 times faster than DFT on the CPU node, on different hardware. On the same GPU, it also computes the screening-charge surfaces of whole proteins of up to 10,357 atoms (Fig. 1b,d). Transferrin is too large for DFT, but its σ-profile from CosMACE is reasonable: it has the same overall shape as that from fixed charges, and the two differ in the same way as for villin, where CosMACE agrees with DFT (Fig. 1e). The method itself has no size limit; in practice the limit is GPU memory, about 117 GB for the largest protein.

## CosMACE reproduces screening-charge surfaces and activity coefficients at DFT level

On held-out molecules, CosMACE surfaces can hardly be told apart from DFT surfaces (Fig. 3). We held out about 7.5% of the compounds (Methods; Extended Data Table 1) and tested on four sets: 1,563 neutral organic molecules of the Tsai set[37], 91 ions of ionic liquids, 667 neutral structures from OMol25, all but 15 away from a minimum (the off-equilibrium set), and 1,171 clusters and other charged species, 998 of them charged. The σ-profiles differ from DFT by a median of about 1% for the Tsai set and the ions and 3% for the other two sets (Fig. 3b).

The potential behind them has a median root-mean-square error (RMSE; Methods) of 0.007–0.008 V for the Tsai set and the ions and 0.023 V for the other two sets (Fig. 3a). The error is larger for structures away from an energy minimum and for chemistry absent from training. Across the held-out sets, neutral structures off the minimum have about three times the median error of those at equilibrium (Extended Data Fig. 3a). In the off-equilibrium set, the error grows with the largest force on an atom, and structures with clashing atoms have large errors until relaxed with MACE-OMol (Extended Data Fig. 4); for a sample recomputed with DFT after relaxation, the median error falls from 0.026 to 0.018 V (Supplementary Note 3). Tsai-set molecules whose ring scaffold is absent from training, or that have no close neighbor in it, have a median RMSE of 0.011–0.013 V and a $\sigma$-profile difference of 1.6–1.7%, against 0.005–0.007 V and 0.7–1.1% for molecules with a seen scaffold or a close neighbor (Supplementary Note 4). For every neutral functional group the median error per atom is below 0.01 V (Extended Data Fig. 3b; Supplementary Note 5). All test structures carry charges between −3 and +3. Highly charged ions kept out of training differ more from DFT. For the 48 of them with reference-level surfaces (charges −10 to +8), the median $\sigma$-profile difference is 4.8% and the median RMSE 0.067 V (Supplementary Note 4).

CosMACE’s potential also gives the dielectric energy, which deviates from DFT by a median of 0.024 kcal $mol^{-1}$ for neutral molecules at equilibrium, about 0.3% of its value (Extended Data Fig. 5a). It also serves solvents of finite dielectric constant, in which the screening charges are scaled down as in ORCA. For small neutral molecules, its dielectric energies differ from those of the scaled DFT surface by a median of 0.02–0.03 kcal $mol^{-1}$, whereas at low dielectric constant the scaling deviates from DFT in that solvent by about 0.6 kcal $mol^{-1}$ (Supplementary Note 6).

For activity coefficients in organic mixtures, the difference from DFT is as small as the variation that the cavity discretization itself introduces when the molecule is rotated. For 1,000 random binary mixtures of held-out Tsai-set molecules at 298 K, CosMACE-SAC differs from COSMO-SAC on DFT surfaces by 0.006 in $\ln \gamma$ (mean absolute difference), and rotating the molecules before their cavities are built changes $\ln \gamma$ by 0.008. The difference is 0.0025 on the VLE set, 360 binary vapor–liquid systems from the TeNNet-SAC data set[23] whose compounds are in the training data (Methods), against 0.0045 for rotation (Supplementary Note 7). On an 18-solvent panel (Methods), the median root-mean-square difference in $\ln \gamma^{\infty}$ per 200 $Å^2$ of cavity area is below 0.01 for the Tsai set and 0.03–0.07 for the other sets (Fig. 3c).

On the full route of Fig. 1a, where the structure is relaxed with MACE-OMol, the $\sigma$-profile and panel differences stay near or below the rotation noise. We set aside 104 molecules of the SangsterLogP collection of octanol/water partition coefficients[38], stratified by size, whose connectivity occurs nowhere in our data, and computed DFT surfaces at their MACE-OMol structures (the route test; Methods). The potential error is about twice that of the Tsai set and rises mainly at 100 atoms or more (median 0.023 V, against 0.011–0.015 V below), whereas neither the relative $\sigma$-profile difference nor the panel difference per area rises (Fig. 3d–f; Supplementary Note 8). Cheaper DFT levels are both slower than CosMACE and farther from $\omega$B97M-V: on the 64 of these molecules with 12–66 atoms (mean 36), BP86/def2-SVP, $r^2$SCAN-3c and BP86/def2-TZVP take 14–36 times as long as CosMACE (Fig. 1c), and their potential errors are 3–6 times and their panel differences 6–26 times those of CosMACE (Extended Data Table 2; Supplementary Note 8). For Trp-cage (303 atoms), the poly(ethylene glycol) PEG57 (402) and villin (580), the largest structures with ωB97M-V references, the σ-profiles differ from DFT by less than 2%, against 11–18% for BP86/def2-SVP (Fig. 3g and Supplementary Note 8).

## CosMACE replaces DFT for different COSMO-SAC models

CosMACE and DFT surfaces computed at the same MACE-OMol minima give nearly the same phase equilibria with four COSMO-SAC models (Methods; Supplementary Note 9): COSMO-SAC 2002, COSMO-SAC 2010, COSMO-SAC DHB(VSEPR), and COSMO-tSAC (the segment-interaction predictor of TeNNet-SAC[23]). These models differ in how the hydrogen-bonding interactions are treated and how the σ-profiles are turned into activity coefficients (Methods). All four were fitted to DFT surfaces, so together they test whether CosMACE surfaces can replace DFT surfaces whichever approach is used. The comparisons are in-sample. The VLE set is in the fitting set of all four models, and all its compounds are in the training data of CosMACE. The σ-profiles of the 15 compounds of Fig. 4 differ from DFT by 0.2–3.1% (Fig. 4i). With COSMO-SAC 2002, the phase diagrams are hard to tell apart in Fig. 4a–c,f,g; they differ slightly in the pressure of Fig. 4d (about 0.5%) and near the computed critical points of Fig. 4e,h (about 2 K). Over the whole data sets, the two surfaces give nearly the same results with all four models (Extended Data Fig. 6; Supplementary Table 1). The median error in the predicted pressure over the VLE set changes by less than 0.1 percentage points (Methods). In the Chang 2018 set of liquid–liquid systems[4], the two surfaces agree on whether a miscibility gap exists at 98–99% of the measured temperatures, with nearly equal errors in the coexisting compositions. With COSMO-SAC 2002, they also agree on ionic liquids and FlexiSol[16] partition ratios. CosMACE changes $\ln \gamma^{\infty}$ by 0.005 and log K by 0.08, whereas COSMO-SAC deviates from experiment by 0.64 and 2.1 (Fig. 5b).

## A model trained on 7% of the data stays close to DFT

A model that has never seen the compounds of the VLE set differs from DFT far less than COSMO-SAC deviates from experiment (Fig. 5). We trained the same architecture on the 7% subset of the ablations, which contains neither water nor any other compound of the VLE set (Methods). Among the molecules of Fig. 5a, its σ-profiles differ from DFT by less than 3% for the three neutral organic molecules, including $C_{76}H_{154}$, which is larger than any structure it was trained on. For water, the ions and the zwitterion, which it has not seen, they differ by 7–21%, against 1–5% for CosMACE. Over the VLE set, its mean absolute difference from DFT in $\ln \gamma$ is $0.014 \pm 0.003$ (three seeds; 0.10–0.17 in the 24 systems with water, where COSMO-SAC on DFT surfaces deviates from experiment by 0.27), whereas COSMO-SAC on DFT surfaces deviates from experiment by 0.106 (Fig. 5b). On liquid–liquid equilibria, on ionic liquids whose ions it has not seen and on the FlexiSol partition ratios, its difference from DFT is 4–28% of the deviation of COSMO-SAC from experiment (Fig. 5b). Without the MACE-OMol features, the 7% model differs from DFT by 15–87% of that deviation. Against experiment, the typical per-system difference between the errors of the 7% model and those with DFT surfaces is at most 0.05 percentage points in pressure and 0.003 in liquid–liquid mole fraction (Supplementary Note 7; examples in Extended Data Fig. 7).

## CosMACE follows DFT for conformers of a cyclic peptide

CosMACE distinguishes the conformers of a flexible cyclic peptide. We tested it on 60 conformers of 20 N-methylated cyclic hexapeptides from CycPeptMPDB[39] (104 atoms); the training data contain no cyclic peptide larger than a diketopiperazine. CosMACE reproduces the DFT σ-profiles to about 1.3% (Fig. 6a,b) and the free energies of transfer of the single conformers from water to cyclohexane to 0.09 kcal $mol^{-1}$ root mean square (Pearson r = 0.999; Fig. 6c). Within the same peptide, conformers chosen to span polarity differ in transfer free energy by a median of 2.3 kcal $mol^{-1}$ per pair, about 16 times the error in these differences (Supplementary Note 10). Their differences in dielectric energy agree with DFT to 0.20 kcal $mol^{-1}$ root mean square (Extended Data Fig. 5b).

## Large molecules expose a size-dependent error in COSMO-SAC

Because CosMACE is fast, we could test COSMO-SAC on thousands of molecules. The CosMACE potentials, screening charges and σ-profiles of the roughly 47,000 conformers of 8,984 molecules of the SangsterLogP collection took about 2.1 h on two consumer-grade GPUs (NVIDIA GTX 1080 Ti); by the timings of Fig. 1b, the DFT single points would take about 70 days on one 36-core CPU node. With the usual Staverman–Guggenheim combinatorial term (SG), the mean error in log $K_{\mathrm{ow}}$ rises from +0.18 below 30 atoms to +4.25 at 70 atoms or more (Fig. 6d and Extended Data Fig. 8a).

The error does not come from CosMACE. DFT surfaces share it (Supplementary Notes 8 and 11): on the 30 partition ratios at 70 atoms or more of the FlexiSol benchmark[16], the RMSE against experiment is 4.47 with CosMACE surfaces and 4.42 with DFT surfaces. The trend is known for COSMO-RS[40] and for combinatorial terms of this type[41], and on FlexiSol the mean error of openCOSMO-RS[42] rises from +0.31 below 30 atoms to +5.71 at 70 atoms or more (Supplementary Note 11).

On SangsterLogP, conformers do not explain the error with SG. Even the gas-phase conformer that agrees best with experiment, out of up to ten per molecule, still leaves a mean error of +3.48 at 70 atoms or more. Replacing the SG term with the Flory–Huggins combinatorial term (FH) lowers the mean error from +4.25 to +0.91 (Fig. 6d,f; Supplementary Note 11).

We therefore correct the size-dependent error empirically. The damped Staverman–Guggenheim term (dSG) reduces the cavity area contribution for large solutes with one parameter, fitted on FlexiSol and then fixed (Methods). The RMSE over the 8,984 molecules falls from 1.50 to 1.05. At 70 atoms or more, it falls from 4.97 to 2.41 and the mean error from +4.25 to +1.45 (Fig. 6e). Parameter-free FH is slightly better at 70 atoms or more, with an RMSE of 2.29 (Fig. 6f), but it is less accurate for small molecules (0.91 against 0.65 for dSG below 30 atoms) and removes the predicted liquid–liquid gap at 336 of the 2,631 experimental temperatures of the type II and III systems, whereas dSG leaves small-molecule results essentially unchanged (Supplementary Note 11). On FlexiSol, where dSG was fitted, FH has the largest mean absolute error of the three terms below 30 atoms (1.85) and is close to dSG at 70 atoms or more (1.43 against 1.47; Fig. 6g). There, dSG is comparable to COSMO-RS (COSMOtherm)[43]. For the log D of 233 cyclic peptides between decadiene and water[44], dSG lowers the RMSE from 5.50 to 1.66 by removing an offset, but this is still larger than the standard deviation of the measured values, 1.26 (Extended Data Fig. 8b).

# Discussion

CosMACE gives screening-charge surfaces at DFT level for each conformer of a molecule; in the four test sets, its $\sigma$-profiles differ from DFT by a median of 1–3%. On one GPU, it also computes the surfaces of proteins of up to 10,357 atoms (Fig. 1b). Unlike most surrogates, which take a SMILES string or a graph and so give one $\sigma$-profile per constitution, CosMACE separates the conformers of one molecule as DFT does (Fig. 6c), and it also gives the surface potential and the dielectric energy.

COSMO-SAC parameterizations fitted to DFT surfaces work on CosMACE surfaces without refitting. A model trained on 7% of the data, without any compound of the VLE set, differs from DFT in $\ln \gamma$ by 0.014 and, in ionic liquids whose ions it never saw, in $\ln \gamma^{\infty}$ by 0.026, against deviations of COSMO-SAC from experiment of 0.106 and 0.64 (Fig. 5b). In the 24 systems with water, which this model never saw but CosMACE did, the difference rises to 0.10–0.17, against a deviation of COSMO-SAC from experiment of 0.27 in these systems. The accuracy of a prediction is therefore set mainly by the COSMO-SAC model rather than by the source of the $\sigma$-profile.

The training data cover closed-shell species of 22 elements, and our radius table (Supplementary Table 2) omits transition metals, lanthanides and the heaviest elements. Highly charged ions kept out of training have been compared with the reference level only for charges from −10 to +8 and up to 290 atoms, and within that range their $\sigma$-profiles differ from it by a median of about 5%, against 1–3% for the test sets. CosMACE surfaces have been compared with $\omega$B97M-V only up to 580 atoms (Supplementary Note 8).

Because CosMACE surfaces are cheap and close to DFT, COSMO-SAC can be run at DFT level over thousands of molecules, and errors of COSMO-SAC itself become easier to find. Partition coefficients of about 9,000 molecules showed a bias that grows with size and is shared by DFT surfaces, and one empirical parameter removes much of it (Fig. 6d,e). With CosMACE, what limits COSMO-SAC predictions for conformer ensembles and large molecules is no longer the quantum-chemical step but the thermodynamic model.

# Figure legends

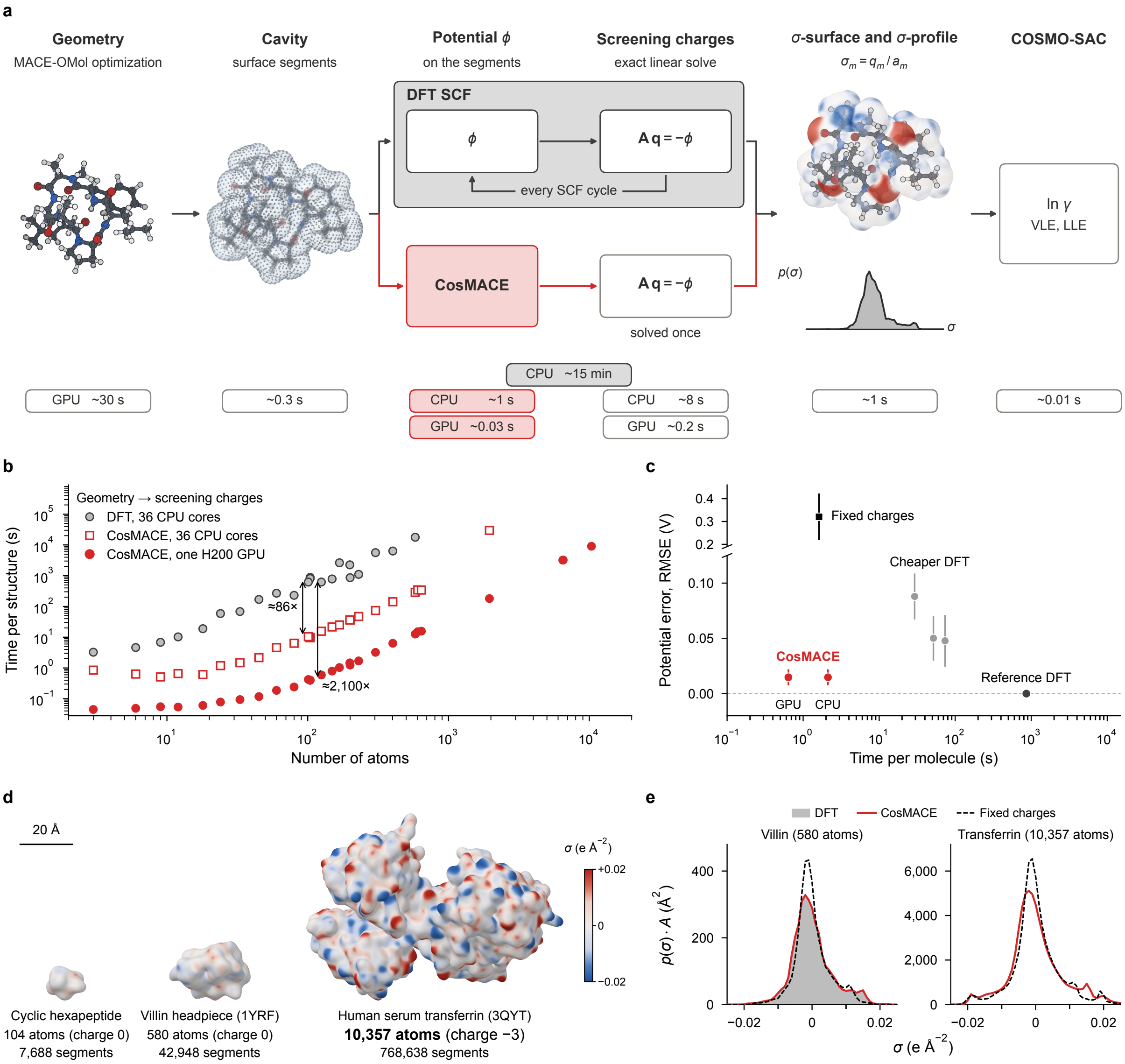

**Fig. 1 | CosMACE replaces the quantum-chemical step of a COSMO calculation.**

**a**, The COSMO calculation with CosMACE. The geometry is optimized with MACE-OMol, and its cavity is divided into surface segments. The electrostatic potential $\phi$ on the segments comes from a DFT calculation (grey) or from CosMACE (red). The DFT calculation solves equation (1) in every self-consistent-field (SCF) cycle; CosMACE predicts the self-consistent potential directly, so equation (1) is solved once. The screening charges follow exactly from equation (1) and give the $\sigma$-surface and the $\sigma$-profile, from which COSMO-SAC computes activity coefficients and phase equilibria. The row below gives rough times per step for a 104-atom cyclic peptide on a 36-core CPU node and on one NVIDIA H200 GPU. Unlabeled times are about the same on either device. The example is a cyclic hexapeptide[39] with its DFT surface. **b**, Time per structure from the optimized geometry to the screening charges against the number of atoms, from water (3 atoms) to human serum transferrin (10,357 atoms; Methods). On the GPU, CosMACE takes 1–16 s for proteins of 168–642 atoms, 3 min for lysozyme (1,952 atoms), 53–54 min for two antibody Fab fragments of about 6,500 atoms and 2.5 h for transferrin. DFT structures too large for the node’s memory ran on fewer cores, and their times are scaled to 36 cores; for the three largest proteins, the CosMACE cavity time is extrapolated from the smaller structures. **c**, Error of the surface potential against computing time for the 64 molecules of the route test with 12–66 atoms (mean 36; Supplementary Note 8): root-mean-square difference from $\omega$B97M-V/def2-TZVP at the same structure and cavity (mean and one standard deviation) against the mean time from the optimized geometry to the screening charges on four cores of one machine (GPU, one NVIDIA GTX 1080 Ti in that machine). Cheaper DFT, from left to right: BP86/def2-SVP, $r^2$SCAN-3c and BP86/def2-TZVP; fixed charges, MMFF94 point charges with the same cavity and charge solve. **d**, CosMACE σ-surfaces of the cyclic hexapeptide of **a**, the villin headpiece and transferrin at one scale. **e**, σ-profiles of the two proteins in **d** from CosMACE, DFT (ωB97M-V/def2-TZVP; villin only) and fixed charges, here CHARMM36 point charges with the same cavity and charge solve. The two proteins have different vertical scales. The σ-surfaces in **a** and **d** are colored by σ: near-white, non-polar; blue, hydrogen-bond donor hydrogens; red, acceptor atoms.

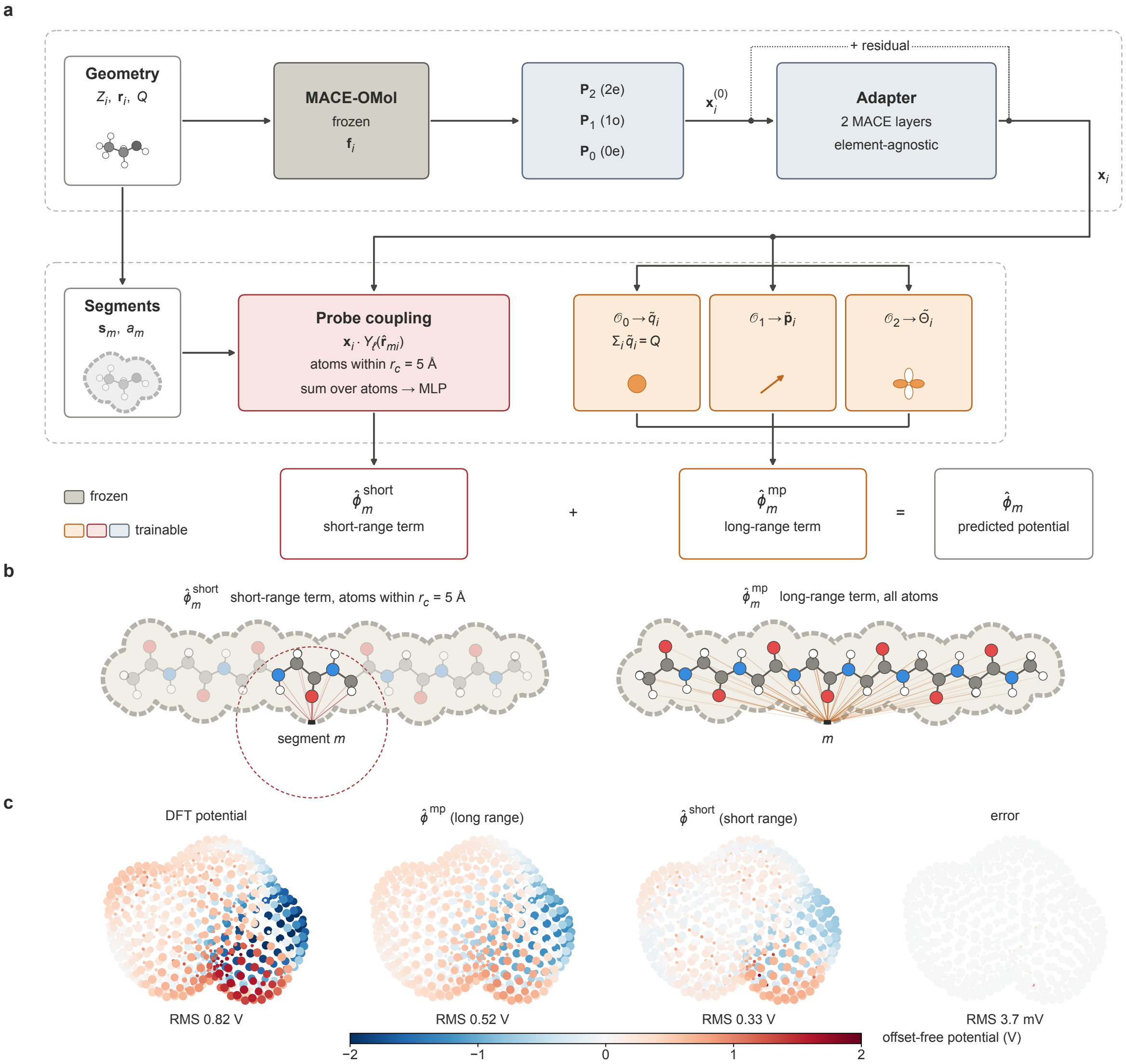

**Fig. 2 | Architecture of CosMACE.**

**a**, The inputs are the atomic numbers, positions and total charge Q. The frozen MACE-OMol model provides atomic features, and a smooth cavity construction[34] provides the segments with their areas. The features are projected separately for each irreducible representation and refined by an adapter of two MACE layers into the atom features $\mathbf{x}_i$. In the probe coupling, each segment receives from every atom within $r_c$ = 5 Å its features contracted with spherical harmonics of the direction to the segment, weighted by a learned radial function and a smooth envelope. The sum over atoms passes through a multilayer perceptron (MLP) and a linear readout to give the short-range term. Three equivariant heads turn $\mathbf{x}_i$ into latent atomic charges, dipoles and quadrupoles, whose potential, summed over all atoms without cutoff, is the long-range term. Grey, frozen; colored, trainable. **b**, Atoms that contribute to each term at one segment m (black tile) of Ac-$(Gly)_6$-NHMe. The short-range term receives only the atoms within $r_c$ (dashed circle; atoms beyond it are faded), the long-range term every atom. Line opacity schematically indicates the distance weighting. **c**, The DFT potential, the two terms of CosMACE and the error on the surface of ethanol, a compound of the training data, on one color scale; RMS, root mean square; dot area follows segment area.

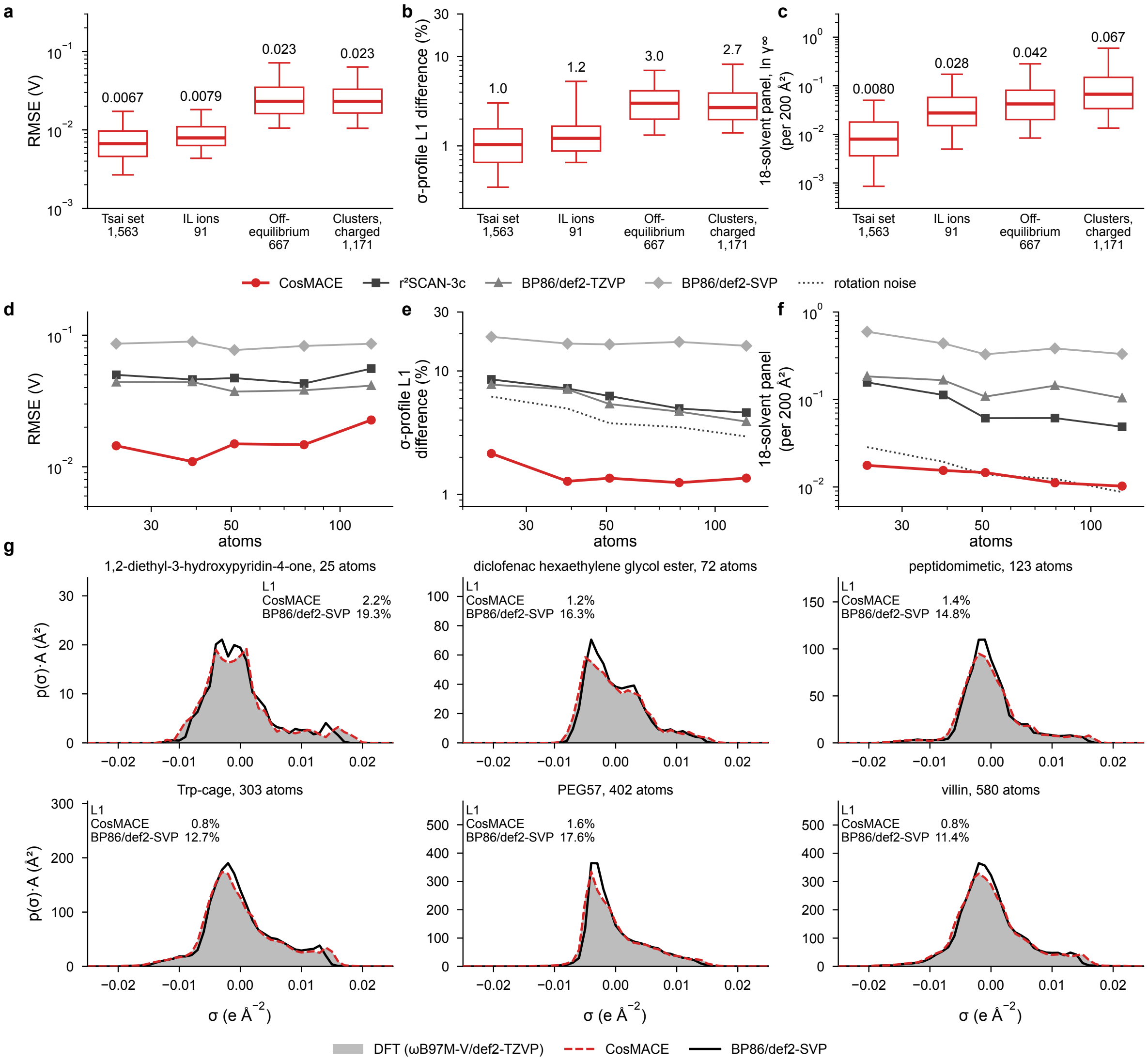

**Fig. 3 | CosMACE against DFT on held-out molecules.**

**a–c**, Held-out molecules by test set (IL ions, ions of ionic liquids): RMSE of the potential (**a**), relative L1 difference of the σ-profile from DFT (**b**) and root-mean-square change in $\ln \gamma^{\infty}$ on the 18-solvent panel per 200 $Å^2$ of cavity area (**c**; nine polar liquids for charged species; Methods). Thick lines and numbers, medians; boxes, quartiles; whiskers, 5th and 95th percentiles. **d–f**, The same three quantities on the route of Fig. 1a, against ωB97M-V at the same MACE-OMol structures: medians by size for the 104 held-out molecules (24, 24, 16, 20 and 20 from small to large), for CosMACE and three cheaper DFT levels, with COSMO-SAC parameters fitted to ωB97M-V. Points at the median number of atoms of each size class; dotted lines in **e** and **f**, the change on rotating the molecule into four random orientations before its cavity is built. **g**, σ-profiles from DFT (grey area), CosMACE (red dashed line) and BP86/def2-SVP, the fastest of the three cheaper levels of Fig. 1c (black line), at the same structures, with their relative L1 differences from DFT, for three molecules of the route test of **d–f** (25, 72 and 123 atoms) and the three largest structures with ωB97M-V references, none of them in the training data.

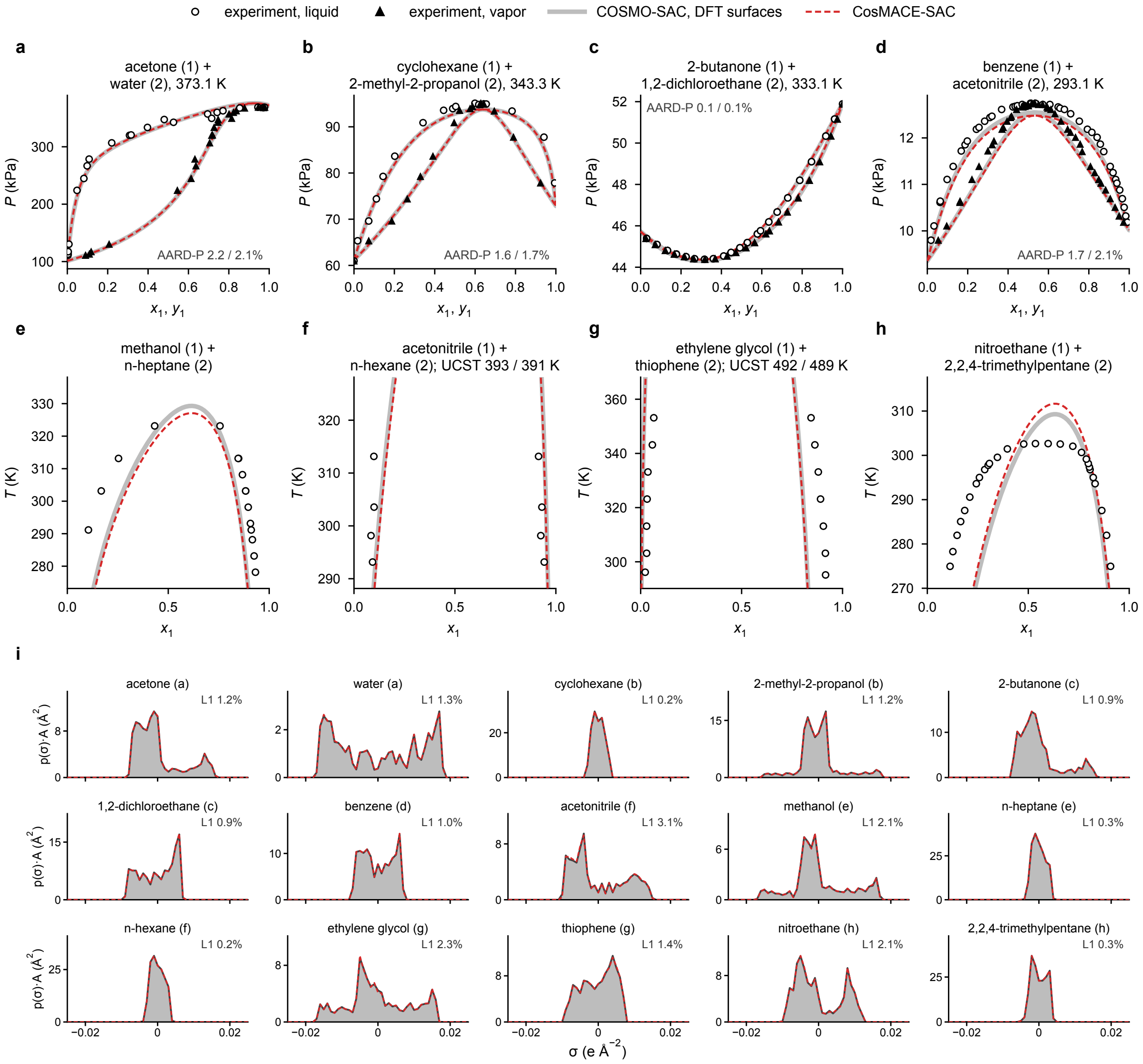

**Fig. 4 | One CosMACE surface serves phase-equilibrium calculations.**

COSMO-SAC 2002 with parameters fitted to DFT surfaces, evaluated with σ-profiles from DFT (grey solid lines) and CosMACE (red dashed lines). **a–d**, Isothermal vapor–liquid equilibria. Numbers, average absolute relative deviation in pressure (AARD-P) with DFT / CosMACE surfaces. **e–h**, Liquid–liquid binodals of the Chang 2018 set[4,45], traced to the computed upper critical solution temperature (UCST), given in the panel title where it lies far above the data. **i**, σ-profiles of the 15 compounds of **a–h**, each at the structure used in the panels in parentheses, with their relative L1 differences from DFT. Differences of this size leave the curves of **a–c**, **f** and **g** nearly indistinguishable but move the pressure in **d** and the binodals of **e** and **h** near their UCSTs. The parameters were fitted on the VLE set[23], not on the liquid–liquid data, and all compounds are in the CosMACE training data; Extended Data Fig. 7 repeats the figure with a model that has not seen them.

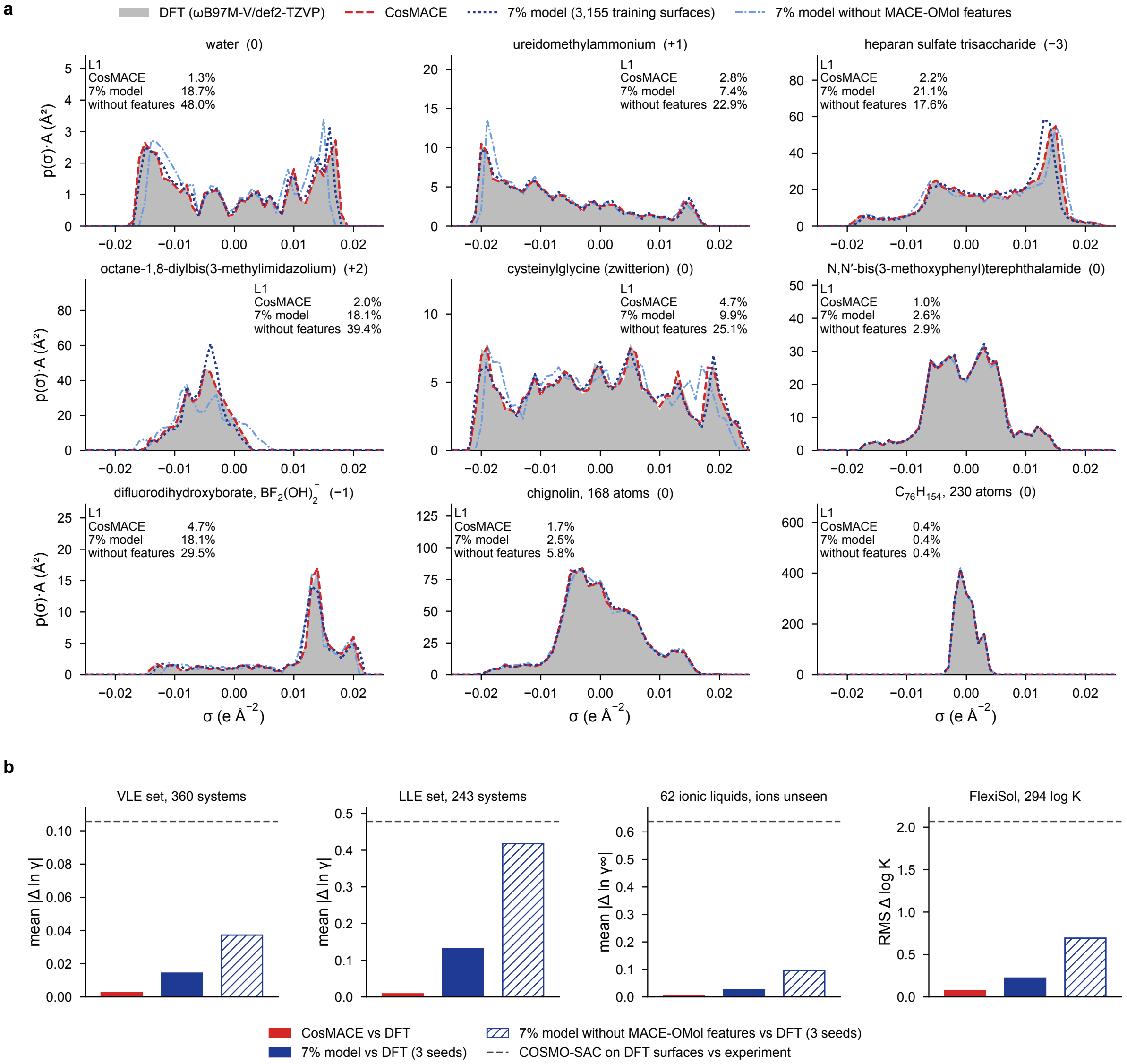

**Fig. 5 | A model trained on 7% of the data stays close to DFT.**

COSMO-SAC 2002 with parameters fitted to DFT surfaces. 7% model, the architecture of CosMACE trained on a 7% subset of the data that contains neither water nor any other compound of the VLE set (Methods); without MACE-OMol features, the same with the frozen MACE-OMol features replaced by a MACE network trained from scratch (Extended Data Fig. 2). **a**, σ-profiles from DFT (grey area), CosMACE (red dashed line), the 7% model (dark blue dotted line) and the 7% model without MACE-OMol features (light blue dash-dotted line), one of three seeds each, with their relative L1 differences from DFT; total charge in parentheses. Water is in the training data of CosMACE but not of the 7% models; the six molecules, one of each kind (a cation, a trianion, a dication, a zwitterion, a drug-like neutral molecule and a borate anion), and chignolin are in neither; $C_{76}H_{154}$ is in the training data of CosMACE and larger than any structure of the 7% subset (at most 194 atoms). **b**, Difference from DFT surfaces in four properties: mean absolute difference in $\ln \gamma$ over the 360 systems of the VLE set (Methods); mean absolute difference in $\ln \gamma$ of both compounds at the 4,553 measured phase compositions of the 243 liquid–liquid systems of the Chang 2018 set in which neither compound, nor a stereoisomer of it, is in the 7% training data; mean absolute difference in $\ln \gamma^\infty$ in the 62 ionic liquids whose cation and anion are both absent from the 7% training data (16,072 values[46], with the solute surfaces of the same model in both); and root-mean-square difference in log K of the 294 partition ratios of FlexiSol[16]. Bars, CosMACE and the mean of three seeds. Dashed lines, the deviation of COSMO-SAC on DFT surfaces from experiment on the same systems: mean absolute deviation in $\ln \gamma$ (VLE set), mean $|\ln a' - \ln a''|$ of both compounds over the 656 measured tie lines (liquid–liquid, with $a = x\gamma$ in the two phases), mean absolute deviation in $\ln \gamma^\infty$ (ionic liquids) and RMSE in log K (FlexiSol).

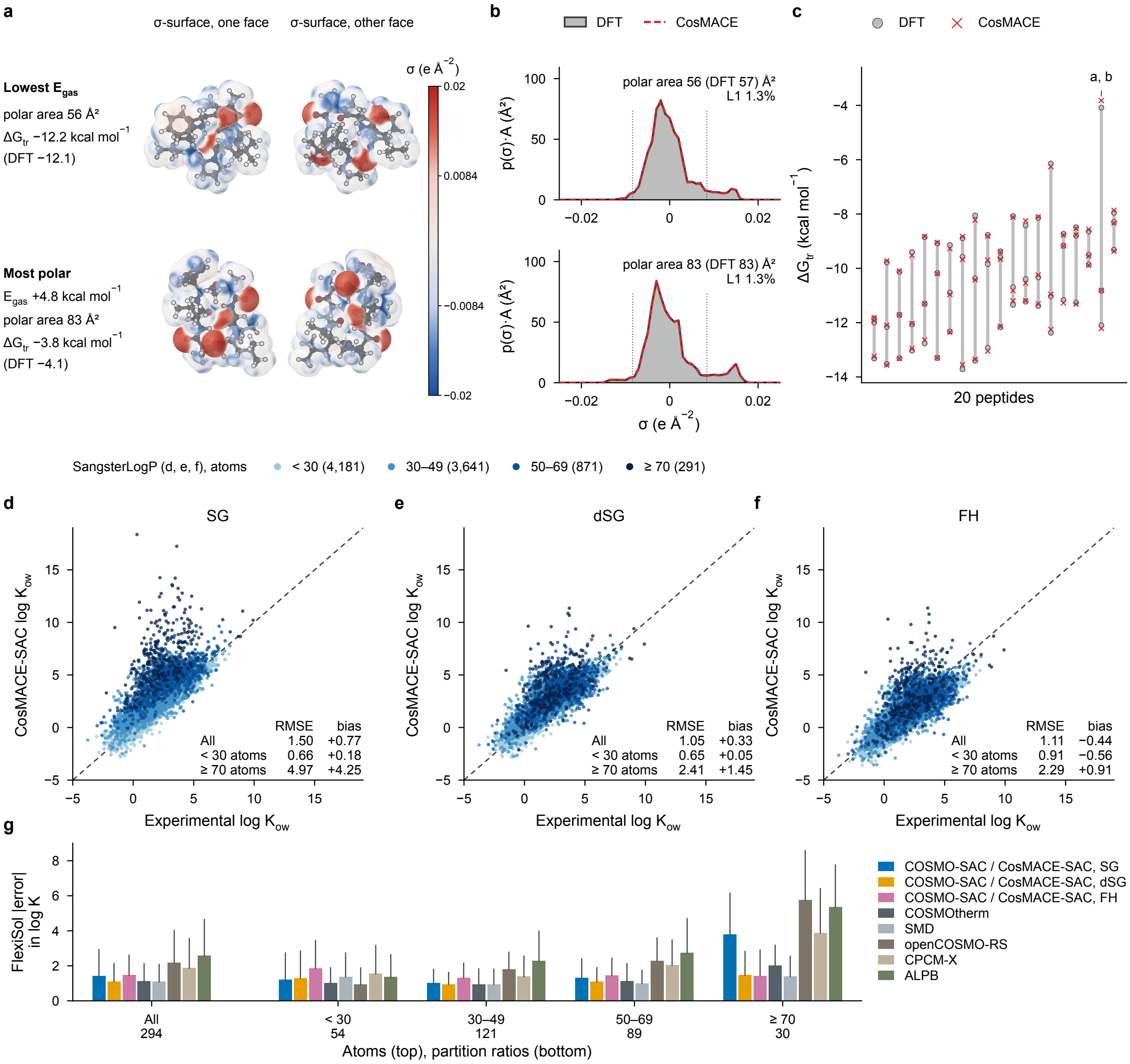

**Fig. 6 | Conformers of a cyclic peptide and partitioning at scale.**

CosMACE-SAC with COSMO-SAC 2002. **a**, Two conformers, aligned on the backbone, of the N-methylated cyclic hexapeptide from CycPeptMPDB[39] whose conformers differ most in free energy of transfer from water to cyclohexane, $\Delta G_{tr}$, among the 20 peptides of **c**: both faces of the CosMACE σ-surface, colored by σ (color bar); $E_{gas}$, gas-phase energy from MACE-OMol. **b**, Their σ-profiles from DFT (grey area) and CosMACE (red dashed line), with the polar area ($|\sigma| > 0.0084$ e Å$^{-2}$; dotted lines) and the relative L1 difference from DFT. **c**, $\Delta G_{tr}$ of the 60 conformers of 20 peptides; grey bars, the range of each peptide; "a, b", the peptide above. **d–f**, log $K_{ow}$ of 8,984 molecules of the SangsterLogP collection[38] of 4–232 atoms against experiment, with the Staverman–Guggenheim term (**d**, SG), with the damped term (**e**, dSG, fitted on FlexiSol and then fixed) and with the Flory–Huggins term (**f**, FH). Numbers, RMSE and bias (mean error). **g**, Absolute error in log K on the FlexiSol benchmark[16] (12–141 atoms) by number of atoms, with the number of partition ratios per group: mean (bar) and standard deviation (whisker, upward). COSMO-SAC on DFT surfaces and CosMACE-SAC share one bar for each of SG, dSG and FH (values, CosMACE-SAC; they differ by at most 0.046). The one parameter of dSG was fitted on these 294 partition ratios, so the dSG bars are in-sample. The other bars, COSMO-RS (COSMOtherm)[43], SMD[47], openCOSMO-RS[42], CPCM-X[48] and ALPB[49], were computed from FlexiSol’s per-point result files, without the 3σ outlier filter of that paper, and are Boltzmann-weighted over conformer ensembles (openCOSMO-RS, two points fewer), whereas the COSMO-SAC bars use one structure per phase.

# Methods

## COSMO reference calculations

Reference surfaces were computed with ORCA 6.1.1[33,50,51] at the ωB97M-V/def2-TZVP level[52,53] with the conductor-like polarizable continuum model (C-PCM) in the conductor limit on ORCA’s Gaussian cavity[54] (settings in Supplementary Note 9). Every species was a closed-shell singlet at its total charge and at the geometry of its source. The cavity radii (Supplementary Table 2) are the COSMO-RS radii[55] where these exist, the six-coordinate ionic radius[56] plus 0.8 Å for the alkali and alkaline-earth metals and Al, and otherwise 1.17 times the van der Waals radius[57]; transition metals, lanthanides, Po, Rn and the seventh period are not covered. The functional is that of the OMol25 data set. The basis set omits diffuse functions, which place electron density outside the cavity. For CosMACE, the cavity is rebuilt from the coordinates and radii with the same construction[34,54], which reproduces ORCA’s cavity (Supplementary Note 12). On each atom $I$ of radius $R_I$, a Lebedev grid of about five points per $\text{Å}^2$, with unit vectors $\hat{\mathbf{u}}_k$ and weights $w_k$ that sum to $4\pi$, gives the segments

$$
\begin{gathered}
\mathbf{s}_{Ik} = \mathbf{r}_I + R_I \hat{\mathbf{u}}_k, \qquad a_{Ik} = w_k R_I^2 S_{Ik}, \qquad \zeta_{Ik} = \frac{\zeta_N}{R_I \sqrt{w_k}}, \\
S_{Ik} = \prod_{J \neq I} \frac{1}{2} \{ 1 + \operatorname{erf} [ \zeta_{Ik} ( |\mathbf{s}_{Ik} - \mathbf{r}_J| - R_J ) ] \},
\end{gathered}
\tag{4}
$$

where $\zeta_N$ depends only on the size of the grid (Supplementary Note 9) and segments with $S_{Ik} < 10^{-7}$ are discarded. In atomic units, the matrix of equation (1) is

$$
A_{mn} = \frac{\operatorname{erf}(\zeta_{mn} d_{mn})}{d_{mn}}, \qquad \zeta_{mn} = \frac{\zeta_m \zeta_n}{\sqrt{\zeta_m^2 + \zeta_n^2}}, \qquad A_{mm} = \frac{\zeta_m \sqrt{2/\pi}}{S_m},
\tag{5}
$$

with $d_{mn}$ the distance between segments $m$ and $n$. The cavity area is the sum of the segment areas, and the volume follows from the divergence theorem.

## Training data

The data set comprises 51,342 reference surfaces of structures from three sources: the Tsai set of organic molecules at BP86/TZP minima[37], OMol25[26], and structures generated in this work (Supplementary Note 4 and Supplementary Table 3). Together, they cover 22 elements: H, Li, Be, B, C, N, O, F, Na, Mg, Al, Si, P, S, Cl, K, Ca, As, Se, Br, Sb and I. The OMol25 structures are neutral molecules, charged molecules and molecular clusters, mostly snapshots rather than minima. The structures generated in this work are 2,888 common compounds with measured phase-equilibrium data, each optimized at the ωB97M-V/def2-TZVPD level; small molecules, ions, zwitterions, ion pairs, water clusters and hydrated ions; molecules with rare elements and bonding motifs; and 318 highly charged ions with charges from −13 to +29 and up to 766 atoms, for most of which a lower level of theory or a coarser cavity was used (Supplementary Note 4).

Each source covers what the others lack. The Tsai set provides neutral organic molecules, but only at their minima and with 11 elements. OMol25 adds distorted geometries, charged molecules, metal cations and contacts between molecules. The structures generated in this work fill the remaining gaps. The common compounds are at their DFT minima, close to the MACE-OMol minima at which CosMACE is applied. The ions represent ionic liquids and electrolytes, and the small molecules, water clusters and rare motifs represent chemistry that is scarce in the other two sources. Finally, without the highly charged ions, only 22 of 51,024 structures have a charge beyond ±3 and none has more than 230 atoms, whereas proteins can exceed both; the lower level of theory keeps the cost of these large ions manageable. Only closed-shell singlets were kept. Entries suspected of open-shell character were checked with ORCA’s stability analysis, and unstable ones were relaxed with MACE-OMol and recomputed or dropped (Supplementary Note 4).

We split the data by compound, so that the test errors show how CosMACE treats compounds it has not seen. All conformers, stereoisomers and protonation states of a compound went to the same split (entries with the same first block of the InChIKey, which encodes the connectivity of the atoms); clusters without an InChIKey were grouped by composition. The split is random, not by scaffold or chemical family (Supplementary Note 4). About 4.5% of the compounds were used for validation and 7.5% for testing (Extended Data Table 1). The test structures form the four sets of Fig. 3: the Tsai set, the ions of ionic liquids, the neutral OMol25 structures (the off-equilibrium set), and all others (clusters and other charged species; Supplementary Table 3). “Held-out” means outside the training and validation data of CosMACE; such molecules may be in the training data of MACE-OMol.

The common compounds, which include every compound of the VLE set, are all in training, because they are the compounds to which CosMACE will most often be applied; test molecules that are the same compound as one of them were excluded, so that no test compound is in the training data. The 318 highly charged ions are used only for training, to extend it beyond the charges of the test sets (−3 to +3).

The ablations and the 7% model use a smaller subset, which makes it affordable to train many variants and contains no compound of the VLE set. The 7% model therefore tests the VLE set as unseen compounds, which CosMACE itself cannot. Leaving out the highly charged ions, we removed every entry of more than one molecule and every compound of the VLE set, even as a fragment, and then drew 10% of the rest (3,155 training entries, 7% of those of CosMACE; Supplementary Note 4).

## CosMACE architecture

CosMACE maps a structure, given by its atomic numbers, positions and total charge $Q$, together with the cavity segments $\mathbf{s}_m$, to a potential $\hat{\phi}_m$ at every segment (Fig. 2). It is implemented in PyTorch 2.9.0[58] with e3nn 0.4.4[59] and mace-torch 0.3.16[24].

The atomic representation concatenates the node features of the three interaction layers of the frozen MACE-OMOL-0 model[25,26], 1,024 channels of each of $0e$, $1o$ and $2e$ from the first two layers and 1,024 scalars from the last, into a vector $\mathbf{f}_i$ of 19,456 components per atom. MACE-OMol embeds the total charge with the elements, so $\mathbf{f}_i$ depends on it; its spin multiplicity is fixed at 1. An equivariant linear map, applied irrep by irrep, projects $\mathbf{f}_i$ to $\mathbf{x}_i^{(0)}$ with 64 channels of each of $0e$, $1o$ and $2e$. Because the frozen features were trained for energies and forces, not for the potential outside the molecule, an adapter refines this projection and lets neighboring atoms exchange information for this new task. A linear map reduces $\mathbf{x}_i^{(0)}$ to 32 channels, two MACE interaction layers act on all atom pairs within 6 Å, and a second linear map restores 64 channels and adds the result to $\mathbf{x}_i^{(0)}$ to give $\mathbf{x}_i$. This second map starts at zero, so training starts from the projection alone. In each interaction layer, the edges are described by 8 Bessel functions with a polynomial cutoff ($p = 5$) and by spherical harmonics up to $\ell = 2$, a radial multilayer perceptron ($8 \rightarrow 64 \rightarrow 64 \rightarrow 64$) gives one weight of the tensor product per channel and coupling path, the messages are divided by a fixed normalization constant, and the product basis has correlation order 3 with a self-connection. The adapter is element-agnostic, so the elements enter only through $\mathbf{f}_i$. After the projection and after each adapter layer, every irrep block passes through an equivariant soft cap that multiplies each channel by $[1 + (\mathrm{rms}/\tau)^4]^{-1/4}$, with rms the root mean square of its $2\ell + 1$ components and $\tau$ a learnable scale per block (initially 4); it keeps the polynomial MACE product bounded on compact, densely coordinated structures.

For a segment $m$ and an atom $i$, let $\mathbf{r}_{mi}$ be the vector from the atom to the segment, with length $r_{mi}$ and direction $\hat{\mathbf{r}}_{mi}$. The short-range term treats the segment as a probe point that receives from each atom its features contracted with real spherical harmonics of the direction to the segment,

$$s_{mi,c\ell} = \frac{1}{\sqrt{2\ell + 1}} \sum_{M=-\ell}^{\ell} x_{i,c\ell M} \, Y_{\ell M}(\hat{\mathbf{r}}_{mi}),$$

$$u_{m,c\ell} = \sum_{i} \omega(r_{mi}) \, R_{c\ell}(r_{mi}) \, s_{mi,c\ell}, \tag{6}$$

$$\hat{\phi}_m^{\text{short}} = \mathbf{w}^{\top} \text{MLP}_{\text{post}}(\mathbf{u}_m).$$

The contraction is invariant because both factors transform with the same Wigner matrix. The radial functions $R_{c\ell}$ are produced by a multilayer perceptron ($64 \rightarrow 64 \rightarrow 192$, SiLU) from 64 Gaussian functions $\exp[-(r/r_s - \mu_k)^2/\Delta^2]$ with fixed centers $\mu_k$ evenly spaced on [0, 4], $\Delta = 4/63$ (their spacing) and $r_s = 3$ Å, shared by all atoms. The envelope $\omega(r) = 1 - 21x^5 + 35x^6 - 15x^7$, with $x = r/r_c$, vanishes with its first two derivatives at $r_c = 5$ Å (the polynomial envelope of DimeNet[60] with $p = 5$). $\text{MLP}_{\text{post}}$ ($192 \rightarrow 128 \rightarrow 128$, SiLU) acts once per segment after the sum, and $\mathbf{w}$ is a linear readout. The message of each atom is linear in $\mathbf{x}_i$, so atomic contributions superpose before the nonlinearity.

The long-range term is the potential of latent atomic multipoles. Three equivariant heads map $\mathbf{x}_i$ to a charge $\tilde{q}_i$ ($0e$), a dipole $\tilde{\mathbf{p}}_i$ ($1o$) and a traceless quadrupole $\tilde{\mathbf{\Theta}}_i$ ($2e$); they are learned only through the surface potential. Each head is a small equivariant network with 16 hidden channels. The charge head maps the 64 scalar channels through a SiLU layer to one scalar; the dipole and quadrupole heads use gated nonlinearities (SiLU), in which 16 scalar channels gate 16 channels of $1o$ or $2e$, before a linear map to one output. The charges from the head, $q_i^0$, are shifted uniformly to sum to the total charge $Q$, $\tilde{q}_i = q_i^0 - \left(\sum_{j=1}^{N} q_j^0 - Q\right)/N$, and the potential is summed over all $N$ atoms without cutoff,

$$\hat{\phi}_m^{\mathrm{mp}} = k_e \sum_{i=1}^{N} \left[ \tilde{q}_i\, G(r) - (\tilde{\mathbf{p}}_i \cdot \hat{\mathbf{r}})\, G'(r) + \frac{1}{3}\, \hat{\mathbf{r}}^{\top} \tilde{\mathbf{\Theta}}_i\, \hat{\mathbf{r}}\, (G''(r) - \frac{G'(r)}{r}) \right]_{r=r_{mi}},$$

$$G(r) = \frac{1}{r} \operatorname{erf}\left( \frac{r}{\sqrt{2}\, w_s} \right), \tag{7}$$

with $k_e = 14.399645$ V Å $e^{-1}$ and $w_s = 1$ Å. For $r \gg w_s$ the bracket is the potential of point multipoles, and it stays finite as $r \to 0$.

Both terms are invariant to rotations, translations and permutations of the atoms. The model has 642,042 trainable parameters.

## Training

A constant added to the potential does not change the screening charges (equation (1)), so the loss compares potentials with their area-weighted molecular mean removed, marked by a ring accent. The loss of a molecule is

$$L = \frac{\sum_m w_m\, H_\delta\left( \mathring{\hat{\phi}}_m - \mathring{\phi}_m \right)}{\sum_m w_m} + \beta \left[ 1 - \rho_a\left( \mathring{\hat{\phi}}, \mathring{\phi} \right) \right],$$

$$w_m = a_m \left( 1 + 2 \left| \mathring{\phi}_m \right| / (1\,\mathrm{V}) \right), \tag{8}$$

with the Huber function $H_\delta$[61] at $\delta = 0.5$ V, the area-weighted correlation coefficient $\rho_a$ and $\beta = 0.1$. Area weighting leaves out almost completely buried segments, and the second factor of $w_m$ emphasizes strongly polar regions. Molecular losses are averaged with one weight per molecule. The conformers and snapshots of a compound share one weight, so that compounds with many structures do not dominate, and the highly charged ions computed with BP86 have one tenth of the weight of those at the reference level (Supplementary Note 4). The model was trained for 300 epochs with AdamW[62] (learning rate $10^{-3}$, weight decay $10^{-4}$), a linear warm-up over five epochs followed by cosine decay to 5% of the initial rate, and gradient clipping at norm 10, on batches of at most 64 molecules and $6 \times 10^5$ atom–segment pairs within $r_c$, with random seed 5. The released model is that of the last epoch, and in its training the validation split only monitored the loss. Training took 20 h on one NVIDIA H200 GPU. The ablations and seed replicates on the 7% subset used the same recipe with batches of $6.3 \times 10^5$ pairs, except the variant without the short-range term, which does not use $r_c$ and was trained with batches limited to $1.2 \times 10^6$ atom–segment pairs counted within 10 Å (seed spread in Supplementary Note 2). In the variant trained from scratch, a randomly initialized MACE network of three interaction layers (64 channels each of $0e$, $1o$ and $2e$, $\ell \leq 2$, cutoff radius 6 Å) replaces the frozen features, and all 939,643 parameters of the model are trained.

## From the potential to σ-profiles and the dielectric energy

Given the potential $\boldsymbol{\phi}$ on the $M$ segments of a cavity, the screening charges follow from equation (1) with

$$\kappa = \frac{\mathbf{1}^\top \mathbf{q}^* - Q_s}{\mathbf{1}^\top \mathbf{A}^{-1} \mathbf{1}},$$

where $Q_s = -Q$ is the total screening charge that Gauss’s law requires in the conductor limit. These are ORCA’s outlying-charge-corrected charges, and they do not change when a constant is added to $\boldsymbol{\phi}$. Equation (1) is solved by LU factorization, or for large molecules by Jacobi-preconditioned conjugate gradients in double precision on the GPU to a relative residual of $10^{-10}$. Fed with ORCA’s own potential, this chain reproduces ORCA’s σ-profiles (Supplementary Note 12).

The usual dielectric energy $1/2\boldsymbol{\phi}^\top \mathbf{q}^*$ depends on the absolute level of the potential, which CosMACE does not predict. We therefore use the dielectric energy of the corrected charges,

$$E^{\text{diel}} = \frac{1}{2}\, \boldsymbol{\phi}'^\top \mathbf{q}^{\text{corr}} = -\frac{1}{2}\, \boldsymbol{\phi}'^\top \mathbf{A}^{-1} \boldsymbol{\phi}', \qquad \boldsymbol{\phi}' = \boldsymbol{\phi} + \kappa \mathbf{1}, \tag{9}$$

the energy of the conductor response $\mathbf{q}^{\text{corr}}$ to the shifted potential $\boldsymbol{\phi}'$, which does not change when a constant is added to $\boldsymbol{\phi}$. For a neutral solute this is ORCA’s corrected dielectric energy (Supplementary Note 12).

## COSMO-SAC models

Four COSMO-SAC variants are examined in this work. All four models share the screening-charge surface and the Staverman–Guggenheim combinatorial term (SG), and differ in the treatment of segment interactions, above all hydrogen bonding, and in the calculation of segment activity coefficients from the σ-profile. COSMO-SAC 2002 allows hydrogen bonds between any sufficiently polar segments of opposite sign, COSMO-SAC 2010 distinguishes the segments by atom type, and COSMO-SAC DHB(VSEPR) also by direction; COSMO-tSAC replaces equation (12) with a neural network. Their parameters were fitted to the ORCA DFT surfaces; with CosMACE surfaces they are used unchanged (the other models in Supplementary Note 13, parameters in Supplementary Table 4).

The charge densities $\sigma_n^*$ ($= \frac{q_n^{\text{corr}}}{a_n}$, equation (1)) are averaged over a disk of area $a_{\text{eff}}$ to give the apparent charge densities[1,2],

$$\begin{gathered}
\sigma_m = \frac{\sum\limits_n \sigma_n^* \frac{r_n^2 r_{\text{eff}}^2}{r_n^2 + r_{\text{eff}}^2} \exp\left(-f_{\text{decay}} \frac{d_{mn}^2}{r_n^2 + r_{\text{eff}}^2}\right)}{\sum\limits_n \frac{r_n^2 r_{\text{eff}}^2}{r_n^2 + r_{\text{eff}}^2} \exp\left(-f_{\text{decay}} \frac{d_{mn}^2}{r_n^2 + r_{\text{eff}}^2}\right)}, \\
r_n = \sqrt{\frac{a_n}{\pi}}, \quad r_{\text{eff}} = \sqrt{\frac{a_{\text{eff}}}{\pi}},
\end{gathered} \tag{10}$$

with $f_{\text{decay}} = 3.571064$. The σ-profile is the probability of finding a surface segment with charge density σ,

$$p_i(\sigma) = \frac{A_i(\sigma)}{A_i}, \qquad p_S(\sigma) = \frac{\sum\limits_i x_i A_i p_i(\sigma)}{\sum\limits_i x_i A_i}, \tag{11}$$

where $A_i(\sigma)$ is the area of compound $i$ with charge density $\sigma$, on a grid from −0.05 to 0.05 e $\text{Å}^{-2}$ in steps of 0.001 e $\text{Å}^{-2}$ with linear splitting between neighboring bins, $A_i$ is its cavity area and $S$ is the mixture. The segment activity coefficients in a liquid $j$ (the mixture $S$ or the pure compound $i$) solve

$$\ln \Gamma_j(\sigma_m) = -\ln\left\{\sum_{\sigma_n} p_j(\sigma_n)\Gamma_j(\sigma_n)\exp\left[-\frac{\Delta W(\sigma_m,\sigma_n)}{RT}\right]\right\}, \tag{12}$$

and the activity coefficient of compound $i$ in the mixture is

$$\ln \gamma_{i/S} = \frac{A_i}{a_{\text{eff}}}\sum_{\sigma_m} p_i(\sigma_m)\left[\ln \Gamma_S(\sigma_m) - \ln \Gamma_i(\sigma_m)\right] + \ln \gamma_{i/S}^{\text{comb}}. \tag{13}$$

The combinatorial term is the Staverman–Guggenheim term (SG),

$$\begin{aligned}
\ln \gamma_{i/S}^{\text{comb}} &= \ln\frac{\varphi_i}{x_i} + \frac{z}{2} q_i \ln\frac{\theta_i}{\varphi_i} + l_i - \frac{\varphi_i}{x_i}\sum_j x_j l_j \\
&= \left[\ln\frac{\varphi_i}{x_i} + 1 - \frac{\varphi_i}{x_i}\right] - \frac{z}{2} q_i\left[\ln\frac{\varphi_i}{\theta_i} + 1 - \frac{\varphi_i}{\theta_i}\right], \\
\varphi_i &= \frac{x_i r_i}{\sum_j x_j r_j}, \qquad \theta_i = \frac{x_i q_i}{\sum_j x_j q_j}, \qquad l_i = \frac{z}{2}(r_i - q_i) - (r_i - 1),
\end{aligned} \tag{14}$$

with $r_i = V_i/r_0$ and $q_i = A_i/q_0$ for the cavity volume $V_i$, $z = 10$, $r_0 = 66.693927\ \text{Å}^3$ and $q_0 = 79.531954\ \text{Å}^2$. The first bracket is the Flory–Huggins term (FH). In COSMO-SAC 2002[1], the exchange energy between two segments is

$$\begin{gathered}
\Delta W(\sigma_m,\sigma_n) = \frac{\alpha'}{2}(\sigma_m + \sigma_n)^2 + c_{\text{hb}}\max[0, \sigma_{\text{acc}} - \sigma_{\text{hb}}]\min[0, \sigma_{\text{don}} + \sigma_{\text{hb}}], \\
\alpha' = f_{\text{pol}} K a_{\text{eff}}^{3/2}, \qquad c_{\text{hb}} = \frac{1}{2} f_{\text{pol}} K a_{\text{hb}}^{3/2},
\end{gathered} \tag{15}$$

where $\sigma_{\text{acc}}$ and $\sigma_{\text{don}}$ are the larger and smaller of $\sigma_m$ and $\sigma_n$, $\sigma_{\text{hb}} = 0.0084$ e $\text{Å}^{-2}$ and $K = 1.07\sqrt{4\pi} \times 332.06$ kcal $\text{mol}^{-1}$ Å $\text{e}^{-2}$.

The polarization factor $f_{\text{pol}} = 0.6932$ is not fitted but follows from the DFT calculations alone[63], as the square of the slope of a regression through the origin of the ideal-solvation charging free energy on the usual dielectric energy $1/2\boldsymbol{\phi}^{\top}\mathbf{q}^*$ of the uncorrected charges. The regression uses the 139 compounds of our binary vapor–liquid systems and takes the charging free energy as the energy in the conductor minus the gas-phase energy at the same geometry. The areas $a_{\text{eff}}$ and $a_{\text{hb}}$ were fitted to the VLE set by minimizing a Huber loss ($\delta = 0.20$) of the residuals in $\ln \gamma$, with every binary system given the same total weight, divided equally among its data sets, then among the points of each data set and finally among the components kept at each point; $a_{\text{eff}}$ was found by golden-section search over 3.5–9 $\text{Å}^2$, with $a_{\text{hb}}$ optimized over 5–60 $\text{Å}^2$ at each trial value. Transferability was checked by five-fold cross-validation over compound pairs stratified by hydrogen-bonding class.

COSMO-SAC 2010[2] and COSMO-SAC DHB(VSEPR)[3], the variant with directional hydrogen bonding whose hydrogen-bond centers are placed by VSEPR rules, use the 2002 charge averaging. Their parameters were refitted jointly to vapor–liquid and liquid–liquid data with equal, fixed weights, with $a_{\mathrm{eff}}$ kept at the COSMO-SAC 2002 value. The vapor–liquid data include the VLE set[23], with vapor pressures from the Wagner equations[37]; the liquid–liquid data are our binary database of 338 systems, based on the DECHEMA collection[45]. Supplementary Note 14 and Supplementary Table 5 compare the ORCA DFT surfaces with ADF DFT surfaces, for which published parameters of these models exist.

COSMO-tSAC is the segment-interaction predictor of TeNNet-SAC[23]. From the published model pretrained on synthetic data, its final network (41,217 parameters) was fine-tuned on ORCA σ-profiles with the activity coefficients of the VLE set and the same Huber loss as COSMO-SAC 2002; ten models trained with different seeds and compound-pair splits (70/20/10, stratified by hydrogen-bonding type) form the ensemble used here, whose $\ln \gamma$ is the mean of the ten. Each model was trained with Adam (learning rate $3 \times 10^{-4}$, chosen over $10^{-4}$ on the validation split of one seed; gradient clipping at norm 1) on batches of 32 systems for at most 1,000 epochs, stopping after 30 epochs without improvement of the validation loss and keeping the best epoch.

## Damped Staverman–Guggenheim term

The damped Staverman–Guggenheim term (dSG) is an empirical modification to SG (equation (14)) that keeps SG for molecules of ordinary size but tends to the Flory–Huggins (FH) form for a solute much larger than the average molecule of the mixture. This is done by replacing the surface-area parameter $q_i$ in the non-FH term with a composition-dependent $q_i'$. With $\varphi_i$, $\theta_i$ and $q_i$ of equation (14), dSG is defined by the excess Gibbs energy

$$
\begin{gathered}
\frac{g^E}{RT} = \sum_i x_i \ln \frac{\varphi_i}{x_i} - \frac{z}{2} \sum_i x_i q_i' B_i, \qquad q_i' = q_i \, e^{-u_i^2}, \qquad u_i = \frac{q_i}{c \langle q \rangle}, \\
\langle q \rangle = \sum_j x_j q_j, \qquad B_i = \ln y_i + 1 - y_i, \qquad y_i = \frac{\varphi_i}{\theta_i},
\end{gathered}
\tag{16}
$$

and the logarithms of its activity coefficients are the partial derivatives of $n \, g^E/RT$ with respect to the amounts $n_i$,

$$
\begin{gathered}
\ln \gamma_{i/S}^{\mathrm{comb}} = \ln \frac{\varphi_i}{x_i} + 1 - \frac{\varphi_i}{x_i} - \frac{z}{2} q_i' B_i + \frac{z}{2} \frac{\varphi_i - \theta_i}{x_i} D - z \left( \frac{\theta_i}{x_i} - 1 \right) E, \\
D = \sum_j x_j q_j' (1 - y_j), \qquad E = \sum_j x_j q_j' u_j^2 B_j.
\end{gathered}
\tag{17}
$$

Because equation (17) derives from one excess Gibbs energy, the Gibbs–Duhem equation holds exactly. The limit $c \to \infty$ recovers SG ($D = E = 0$) and $c \to 0$ gives FH.

At infinite dilution in a pure solvent S, $D$ and $E$ vanish and the second bracket of equation (14) is multiplied by the weight $\exp[-(q_i/(c \, q_{\mathrm{S}}))^2]$. Transfer free energies in pure solvents follow this limit; partition coefficients, whose octanol phase is a mixture, the VLE set, liquid–liquid equilibria and ionic liquids, the last treated as one component, use equation (17). At $c = 13.010$, the weight for a solute of 850 $Å^2$ is 0.10 in water and 0.86 in the octanol phase, so dSG acts almost exclusively in water.

The form of dSG and the value of $c$ were chosen on FlexiSol: least squares in log K over all 294 points on the DFT surfaces, which gives 13.010, and 12.7–13.4 across ten folds by molecule. No other parameter was refitted. Other data do not give this value (Supplementary Note 11), so dSG is an empirical correction for partitioning with water, not a property of the combinatorial term.

With $c$ fixed, dSG was tested on SangsterLogP, the cyclic peptides, liquid–liquid equilibria, the VLE set, ionic liquids and conformer transfer free energies.

## Metrics

All comparisons with DFT use the same geometry and the same cavity.

**Potential.** The error in the potential is the area-weighted root-mean-square error over the segments, with the molecule’s area-weighted mean error removed, because it does not affect the screening charges (equation (1)),

$$
\begin{gathered}
e_m = (\hat{\phi}_m - \phi_m) - \frac{\sum_k a_k(\hat{\phi}_k - \phi_k)}{\sum_k a_k}, \\
\mathrm{RMSE} = \sqrt{\frac{\sum_m a_m \, e_m^2}{\sum_m a_m}}.
\end{gathered}
\tag{18}
$$

Where an error is given per atom (Extended Data Fig. 3b; by element, Supplementary Fig. 1), it is the area-weighted mean of $e_m$ over the patch of the atom, the segments on its sphere in equation (4); fully buried atoms have no patch.

**σ-profile.** The relative L1 difference between the normalized profiles is

$$
\mathrm{L1} = 100\% \times \sum_{\sigma} \left| \hat{p}(\sigma) - p(\sigma) \right|.
$$

**Activity coefficients at infinite dilution.** Thermodynamic metrics use COSMO-SAC 2002 with fixed parameters. The 18-solvent panel compares $\ln \gamma^{\infty}$ from the CosMACE and the DFT σ-profile, with molecule $i$ as a dilute solute in each liquid $s$ and as the solvent for it, at 298.15 K,

$$
\mathrm{panel} = \frac{200\ \mathrm{Å}^2}{A_i} \sqrt{\frac{1}{N} \sum_s \left[ (\Delta \ln \gamma_{i/s}^{\infty})^2 + (\Delta \ln \gamma_{s/i}^{\infty})^2 \right]},
\tag{19}
$$

where $N$ is the number of differences. The division by area is there because the change in $\ln \gamma$ grows with molecular size. The liquids are water, methanol, ethanol, 1-butanol, ethylene glycol, acetone, n-hexane, benzene, toluene, chloroform, carbon tetrachloride, diethyl ether, ethyl acetate, acetonitrile, dimethyl sulfoxide, triethylamine, pyridine and N,N-dimethylformamide. Charged molecules count only as solutes; in Fig. 3c and the main text, their panel uses only the nine polar liquids water, methanol, ethanol, 1-butanol, ethylene glycol, acetone, acetonitrile, dimethyl sulfoxide and N,N-dimethylformamide.

**Activity coefficients in mixtures.** The VLE-set fidelity compares $\ln \gamma$ from the two surfaces over the 62,110 values of the VLE set, with the weights $w_k$ of the COSMO-SAC fit,

$$F = \frac{\sum_k w_k \left| \ln \hat{\gamma}_k - \ln \gamma_k \right|}{\sum_k w_k}.$$

With the same weights, COSMO-SAC 2002 on DFT surfaces deviates from experiment by 0.106.

**Long-range response.** For $\text{Ac-(Gly)}_n\text{-NHMe}$ ($n$ = 1–12, extended MACE-OMol geometries), this is the ratio of the CosMACE to the DFT slope of the atom-averaged potential along the chain.

**Rotation noise.** The Lebedev grids are aligned with fixed Cartesian axes, so the segments, and every quantity derived from them, depend on the orientation of the molecule. This is a property of the cavity discretization, shared by DFT and CosMACE surfaces, not an error of CosMACE: between random orientations, the σ-profiles and 18-solvent panels of DFT change as much as those of CosMACE (Supplementary Note 15). We measure it with CosMACE, which is cheap to run in many orientations. Rotation noise is the change in CosMACE’s prediction when the molecule is rotated at random and its cavity rebuilt, relative to its prediction in the original orientation. Each rotation gives one such change, and these are summarized over molecules and rotations with the same metric and statistic as the difference between the CosMACE and the DFT prediction of the same quantity.

Held-out results are medians over the test molecules described under Training data.

**Statistics.** Intervals are 95% percentile bootstrap intervals. The interval of the rank correlation of permeability combined over groups of stereoisomers (Supplementary Note 10) comes instead from Fisher’s z transformation. When two surfaces or models are compared, both are evaluated on the same resample, so the comparison is paired. When a ratio compares two different sets of molecules, the two sets are resampled independently. In the ratio of the route test to the Tsai set (Supplementary Note 8), the median of the Tsai set is held fixed. The resampled unit is the molecule, except for vapor–liquid and liquid–liquid equilibria, where it is the binary system, and for activity coefficients in ionic liquids, where each ionic liquid is resampled with all its solutes. Solvent activities of oligomers are resampled by isotherm (Supplementary Note 11). The difference in rank correlation of log D within groups of stereoisomers is resampled by group (Supplementary Note 10). Supplementary Note 16 compares levels of theory by refitting COSMO-SAC 2002 to each surface on the VLE set. In this comparison, the compounds are resampled instead of the systems, because most compounds occur in more than one system. The relaxed OMol25 structures and the molecules of the route test were drawn within strata of force or size (Supplementary Notes 3 and 8), and their estimates resample within each stratum. Four estimates on route molecules resample them regardless of stratum: the comparison with cheaper levels below 70 atoms and the slope without the largest molecules (Supplementary Note 8), the mixtures at route structures (Supplementary Note 7) and log $K_{ow}$ at each level’s own parameters (Supplementary Note 16).

Unless stated here, intervals use 10,000 resamples. The comparison of ORCA and ADF DFT surfaces on the VLE set (Supplementary Table 5), the 7% models against experiment (Supplementary Note 7), the ionic liquids (Supplementary Note 10), Extended Data Fig. 8a and the slopes with size in Supplementary Note 8 use 2,000. The functional groups (Supplementary Note 5) and the slope in water in Supplementary Note 11 use 1,000, as does the interval of $c$ in the same note, with $c$ refitted in each resample. In Supplementary Note 11, the comparison with the Crippen log $P$ method on FlexiSol uses 5,000, and the comparison of dSG with a term in the square of the area in water, with both parameters refitted in each resample, uses 300. A Hodges–Lehmann estimate summarizes the per-system differences between two surfaces or models. It is the median of the pairwise averages of these differences. Paired ratios of errors are summarized by their geometric mean. Results of three training seeds are given as mean ± s.d.

## Phase-equilibrium evaluation

The VLE set contains 360 binary systems of 121 compounds, based on the data set used to fine-tune TeNNet-SAC[23], with 31,479 data points between 238 and 598 K. Experimental activity coefficients use vapor pressures from the Wagner equations[37]. Systems with compounds that associate in the vapor (carboxylic acids) or are gases ($NH_3$, $H_2S$, $CO_2$), points at a reduced temperature of 0.9 or above and components with $y_i < 0.02$ are excluded, leaving 62,110 values of $\ln \gamma$. The average absolute relative deviation in the predicted bubble pressure of a system is

$$
\begin{gathered}
\text{AARD-P} = \frac{1}{N_{\text{pts}}} \sum_{\text{pts}} \left| \frac{P_{\text{calc}}}{P} - 1 \right|, \\
\frac{P_{\text{calc}}}{P} = \sum_i y_i \exp\left( \ln \gamma_i^{\text{calc}} - \ln \gamma_i^{\text{exp}} \right), \qquad \gamma_i^{\text{exp}} = \frac{y_i P}{x_i P_i^{\text{sat}}},
\end{gathered} \tag{20}
$$

over the points of the system where both values of $\ln \gamma$ remain, and we report the median over the 358 systems that have such points.

The liquid–liquid test uses the Chang 2018 set of binary systems[4], based on the DECHEMA Liquid–Liquid Equilibrium Data Collection[45]. The systems are divided into types by hydrogen bonding. Type I comprises the 70 systems in which neither compound has a hydrogen bonded to N, O or F; the other 189 systems are of types II and III. At each experimental temperature of a system, a flash calculation searches the lower convex hull of the Gibbs energy of mixing on a grid for a tie line and refines it by Newton iteration.

The per-system error is the root-mean-square difference between the calculated and measured mole fractions of compound 1, $x_1$, over all measured points of the system. Points at temperatures without a predicted miscibility gap are included, so that a system for which a model predicts no gap stays in the statistic. We report the median of this error over systems. Where no gap is predicted, the calculated $x_1$ of a point is a midpoint chosen in this order. If the point was reported in the same data row as the composition of the coexisting phase, the midpoint is the mean of the two. Otherwise, if the system has at least one data row with both compositions, the midpoint is the median of the midpoints of these rows. If the system has no such row, the midpoint is the mean of two medians of the measured $x_1$ of the system, one over the values below 0.5 and one over the values at or above 0.5; if all values of such a system lie on one side of 0.5, the midpoint is 0.5. We also report the per-system fraction of points with a predicted gap, averaged over systems. When two surfaces are compared, we report the fraction of flash calculations in which both surfaces agree on whether a gap exists.

## Partition coefficients

Partition coefficients are computed at 298.15 K with COSMO-SAC 2002 and the parameters of Supplementary Table 4. The octanol/water partition coefficient $K_{\mathrm{ow}}$ of a solute $M$ is calculated as

$$\log K_{\mathrm{ow}} = \log \frac{x_{M,\mathrm{o}}\, c_{\mathrm{o}}}{x_{M,\mathrm{w}}\, c_{\mathrm{w}}} = \frac{\mathcal{G}_{M/\mathrm{w}} - \mathcal{G}_{M/\mathrm{o}}}{RT \ln 10} + \log \frac{V_{\mathrm{m,w}}}{V_{\mathrm{m,o}}}, \tag{21}$$

where $\mathcal{G}_{M/S}$ is its chemical potential in liquid $S$ without the ideal mixing term ($\mu_{M/S} = \mathcal{G}_{M/S} + RT \ln x_M$) and $x_M$ is the mole fraction of $M$. The concentration of $M$ in $S$ is $x_M c_S$, with $c_S = 1/V_{\mathrm{m},S}$ the molar concentration and $V_{\mathrm{m},S}$ the molar volume of the liquid. The term with $V_{\mathrm{m}}$ converts the ratio of mole fractions into a ratio of concentrations. For large, flexible molecules such as cyclic peptides, the dominant conformations can differ between the octanol-rich and the water-rich phase (Supplementary Fig. 2). To consider the conformation distribution in each phase, we divide the conformational space of species $M$ into conformers $i$, each with chemical potential $\mu_{i/S} = \mathcal{G}_{i/S} + RT \ln x_i$, where $x_M = \sum\limits_i x_i$. At equilibrium, every conformer has the same chemical potential as $M$. This gives the fraction of the molecules $M$ in $S$ that are in conformer $i$, and the free energy of $M$ as a Boltzmann sum over its conformers,

$$\frac{x_i}{x_M} = \exp\left(-\frac{\mathcal{G}_{i/S} - \mathcal{G}_{M/S}}{RT}\right), \qquad \mathcal{G}_{M/S} = -RT \ln \sum_i e^{-\mathcal{G}_{i/S}/RT}. \tag{22}$$

For conformer $i$, $\mathcal{G}_{i/S}$ follows from the thermodynamic cycle of COSMO-SAC[1]. The conformer, held at a fixed position (denoted by an asterisk), is transferred from the gas phase into a perfect conductor (ideal solvation, is), from the conductor into $S$ (restoring, res), and a cavity is formed in $S$ (cav), giving

$$\mathcal{G}_{i/S} = G^{*}_{i,\mathrm{gas}} + \Delta G^{*\mathrm{is}}_{i} + \Delta G^{*\mathrm{res}}_{i/S} + RT \ln \gamma^{\mathrm{comb}}_{i/S} + \Delta G^{*\mathrm{cav}}_{i/i} + RT \ln c_i + RT \ln\left(N_{\mathrm{A}} \Lambda^3\right), \tag{23}$$

where $G^{*}_{i,\mathrm{gas}}$ is the free energy of the conformer at a fixed position in the gas phase, $\Delta G^{*\mathrm{is}}_{i}$ is the ideal solvation free energy, which does not depend on $S$, $\Delta G^{*\mathrm{res}}_{i/S}$ is the restoring free energy, and $\Delta G^{*\mathrm{cav}}_{i/i}$ is the cavity formation free energy. Here $i/i$ denotes the pure liquid of conformer $i$ and $c_i$ its molar concentration, $N_{\mathrm{A}}$ the Avogadro constant and $\Lambda$ the thermal de Broglie wavelength of $M$, the same for all conformers. We approximate $\mathcal{G}_{i/S}$ by the COSMO-SAC free energy $G_{i/S}$ of the conformer and a term $K'_i$ that does not depend on the solvent,

$$\begin{gathered} \mathcal{G}_{i/S} \approx G_{i/S} + K'_i, \\ G_{i/S} = E^{\mathrm{gas}}_i + \sqrt{f_{\mathrm{pol}}}\, E^{\mathrm{diel}}_i + RT \frac{A_i}{a_{\mathrm{eff}}} \sum_{\sigma_m} p_i(\sigma_m) \ln \Gamma_S(\sigma_m) + RT \ln \gamma^{\mathrm{comb}}_{i/S}, \end{gathered} \tag{24}$$

where $E_i^{\text{gas}}$ is the MACE-OMol energy of the conformer at its gas-phase geometry, which is used unchanged in both phases. The second term is the ideal solvation free energy, for the transfer from the gas phase into the conductor, with the dielectric energy $E_i^{\text{diel}}$ of equation (9). The third is the restoring free energy, for the change from the conductor to the solvent, with the σ-profile $p_i(\sigma_m)$ of the conformer and the segment activity coefficients $\Gamma_S(\sigma_m)$ of the solvent. The last is the combinatorial term at infinite dilution, from SG (equation (14)) or, where stated, from dSG (equation (17)). $K_i' = G_i^{\text{rv}} + \Delta G_{i/i}^{*\text{cav}} + RT \ln c_i + RT \ln(N_{\text{A}} \Lambda^3)$ collects the terms of equation (23) that do not depend on the solvent: the rotational and vibrational free energy, the two terms of the pure liquid of the conformer and the translational term. The rotational and vibrational free energy $G_i^{\text{rv}}$ is defined by $G_{i,\text{gas}}^{*} \approx E_i^{\text{gas}} + G_i^{\text{rv}}$. We assume that $K_i'$ is the same for all conformers of a molecule. It then factors out of the Boltzmann sum of equation (22) and, because it does not depend on the solvent, cancels between the two phases in equation (21). The two phases are mutually saturated, as in the shake-flask measurement: the octanol-rich phase has mole fractions 0.726 octanol and 0.274 water[64], and the water-rich phase is taken as pure water. The solute is at infinite dilution, and the σ-profiles of the solvents are from DFT. The molar volumes are 18.07 (water) and 120.0 $cm^3$ $mol^{-1}$ (octanol-rich phase).

FlexiSol[16] contains 294 partition ratios of 285 molecules between water and another solvent. The other solvent is octanol in 249 ratios, toluene in 24, ethanol in 10, chloroform in 8, methanol in 2 and benzene in 1. The octanol, toluene, benzene and chloroform ratios use the two mutually saturated phases, with water mole fractions in the organic phase of 0.274, 0.0028, 0.0031 and 0.0057 and molar volumes of 120.0, 106.6, 89.2 and 80.4 $cm^3$ $mol^{-1}$ (Supplementary Note 11). Ethanol and methanol mix with water in all proportions; those twelve values are ratios of the solubilities in the two pure solvents, and we compute them between the pure solvents. FlexiSol lists the two methanol ratios, of thalidomide and trimethoprim, as water over methanol; in the source it cites, they are methanol over water, the order of all other ratios, and we use that order. The molar volumes of ethanol and methanol are 58.7 and 40.7 $cm^3$ $mol^{-1}$. Each phase uses one structure, the conformer of lowest $G_{i/S}$ in the pure solvent among the benchmark’s conformers of that phase. The 579 structures chosen in this way were computed with CosMACE and with the DFT reference protocol.

SangsterLogP[38] contains 23,520 unique compounds. We kept the molecules that are a single fragment, have no ionizable group and were measured by a shake-flask method. We also left out every molecule that is in FlexiSol, including its stereoisomers. For each molecule, we generated 30 initial conformers with ETKDGv3[65] in RDKit[66] and optimized them with MMFF94[70]. We kept up to ten conformers of lowest MMFF94 energy, with pruning at an RMSD of 0.5 Å. They were relaxed with MACE-OMol to a maximum force of 0.05 eV $Å^{-1}$. Conformers whose bond graph changed in the relaxation were dropped. This left 8,984 molecules. In each phase, the conformers of a molecule are Boltzmann-weighted (equation (22)).

The cyclic-peptide log D values[44] were measured between decadiene and water. Decadiene takes the place of octanol in equation (21) and is taken as pure (Supplementary Note 11), with a molar volume of 185.3 $cm^3$ $mol^{-1}$. Of the 288 rows of the source, we removed the 40 with |log D| of at least 3, because Naylor et al.[44] note that values above 3 are generally unreliable, owing to the limited dynamic range of the shake-flask measurement. We applied the same bound to negative values, which removed one of the 40 rows (log D −3.35). After seeing the results, we also removed 15 rows whose SMILES disagrees with the molecular weight in the same row. This left 233 peptides.

The conformers of these peptides and of the cyclic peptides of Fig. 6a–c were made with the same procedure. For each peptide, we generated 300 initial conformers with ETKDGv3 using macrocycle torsions and optimized them with MMFF94. We then pruned them at a heavy-atom RMSD of 0.75 Å. From the conformers that remained, we chose up to 40 per peptide for diversity within 15 kcal $mol^{-1}$ of the MMFF94 minimum. These were relaxed with MACE-OMol to a maximum force of 0.02 eV $Å^{-1}$, with harmonic restraints (2 eV $rad^{-2}$) on the ring torsions. The 233 peptides have 9,237 conformers, which are Boltzmann-weighted in each phase.

## Timing

Both routes were timed from the optimized geometry to the unaveraged screening charges, where the DFT calculation ends. For CosMACE this comprises the MACE-OMol features, the network, the cavity construction and the charge solve (equation (1), in double precision); charge averaging and binning are the same for both routes and were not timed. CosMACE was timed on one NVIDIA H200 GPU (141 GB) with 12 cores of an Intel Xeon Platinum 8480+, and on a CPU node identical to that of the DFT reference (36 threads), with the model loaded once, on 26 stable structures from water (3 atoms) to hen egg-white lysozyme (1,952 atoms), and on three larger proteins up to human serum transferrin (10,357 atoms; GPU only). Their cavities were built on another machine, and their cavity time on the GPU node is extrapolated by a power law in the number of segments, fitted to the cavity times of the structures with at least 300 atoms (exponent 1.95). Times are medians of three runs up to 300 atoms and single runs above; the times quoted for the 104-atom cyclic peptide are means over its three conformers. The DFT reference is ORCA’s total run time for the COSMO single point of the training protocol on one node with two Intel Xeon E5-2686 v4 processors (36 cores, 63 GB) and 36 MPI ranks; structures that do not fit in memory with 36 ranks were run with fewer ranks and are reported as core-hours divided by 36, which assumes perfect parallel scaling and favors DFT. Times relative to CosMACE in Fig. 1c are medians of the per-molecule ratios to CosMACE on the CPU. The structures and their preparation, the solvers of equation (1), the settings of the three cheaper DFT levels of the route test and the measurement of Fig. 1c are given in Supplementary Note 17.

## Route test and comparators

The route test (Supplementary Note 8) measures how far CosMACE and its alternatives lie from ωB97M-V/def2-TZVP surfaces on 104 molecules (Fig. 3d–g); the 64 of them with 12–66 atoms also give Fig. 1c and Extended Data Table 2. We drew them with a fixed seed, uniformly within five size strata, from the 7,618 molecules of SangsterLogP whose connectivity occurs nowhere in our data, and relaxed them with MACE-OMol. We did not use this sample to select the model. At these structures, surfaces were computed with the same radii and conductor at ωB97M-V/def2-TZVP and at three cheaper DFT levels, BP86/def2-SVP, BP86/def2-TZVP and $r^2$SCAN-3c[67-69]. Fixed-charge surfaces take the potential of MMFF94[70] or GFN2-xTB[71] charges (xtb 6.7.1; gas phase, and ALPB[49] water) on the same cavity, followed by the exact solve of equation (1). For the two proteins of Fig. 1e, the fixed charges are those of CHARMM36, a force field for proteins[72] (Supplementary Note 8).

Models that learn the σ-profile directly are compared on these and other molecules in Supplementary Note 18 and Supplementary Tables 6 and 7.

## Use of large language models

Claude (Anthropic) and ChatGPT (OpenAI) were used to write, run and document analysis code and computational workflows, and to draft and edit the text. All code, results and text were checked by the authors, who take full responsibility for the content.

## Data availability

The reference DFT surfaces of the training and test molecules are available from the corresponding authors upon reasonable request. Third-party data are available from their sources under their own terms: OMol25[26], SangsterLogP[38], FlexiSol[16] (https://github.com/grimme-lab/flexisol), DECHEMA collection[45], CycPeptMPDB[39], the cyclic-peptide distribution coefficients[44] and the infinite-dilution activity coefficients[46].

## Code availability

The CosMACE package, with the weights of the released model and the COSMO-SAC models used here, is available at https://github.com/yueyue2299/CosMACE under the MIT license. It requires MACE-OMOL-0, which its authors distribute under an academic, non-commercial license and which is downloaded separately (https://github.com/ACEsuit/mace-foundations).

## Acknowledgements

The computation and storage services from the National Center for High-Performance Computing and National Taiwan University are acknowledged.

## Funding

The work was financially supported by the National Science and Technology Council of Taiwan (NSTC 115-2224-E-002-002, 115-2221-E-002-045-MY3, and 113-2923-E-006-011), the Advanced Research Center for Green Materials Science and Technology of NTU, and National Taiwan University (115L890701).

## Author contributions

**Yue Yang:** Conceptualization, Methodology, Software, Validation, Formal analysis, Investigation, Data curation, Writing – original draft, Writing – review & editing, Visualization, Project administration.

**Hsuan-Hao Hsu:** Conceptualization, Methodology, Software, Writing – review & editing, Supervision.

**Shiang-Tai Lin:** Conceptualization, Resources, Writing – original draft, Writing – review & editing, Supervision, Funding acquisition.

## Competing interests

The authors declare no competing interests.

# Extended Data

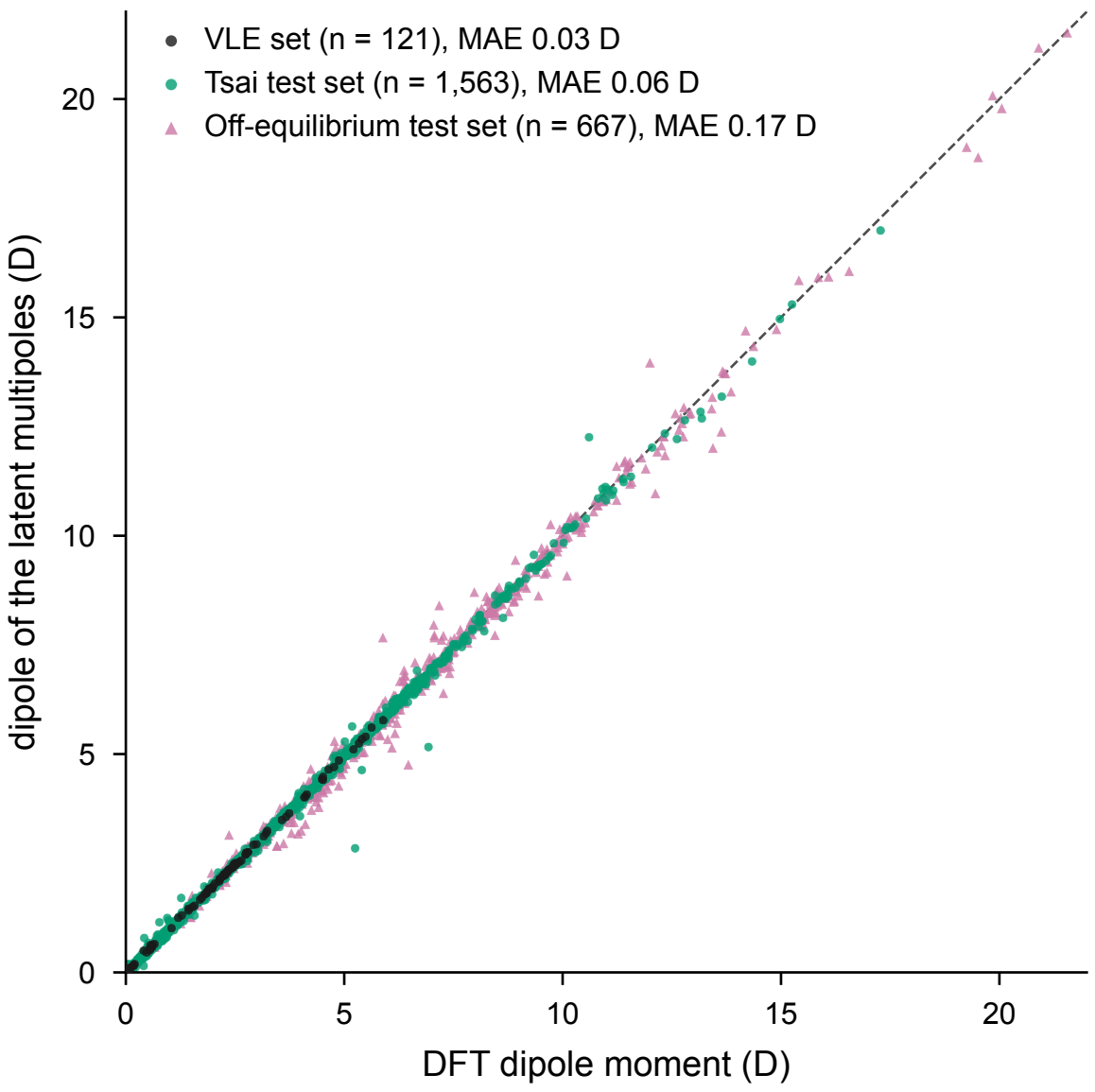

**Extended Data Fig. 1 | Molecular dipole of the latent multipoles.**
Dipole moment $|\boldsymbol{\mu}|$, with $\boldsymbol{\mu} = \sum_i (\tilde{q}_i \mathbf{r}_i + \tilde{\mathbf{p}}_i)$ over the latent atomic charges $\tilde{q}_i$ and dipoles $\tilde{\mathbf{p}}_i$ of the long-range term (equation (7); $\mathbf{r}_i$, position of atom $i$), against the DFT dipole moment, for neutral molecules of the Tsai and off-equilibrium test sets and of the VLE set, which is training data.

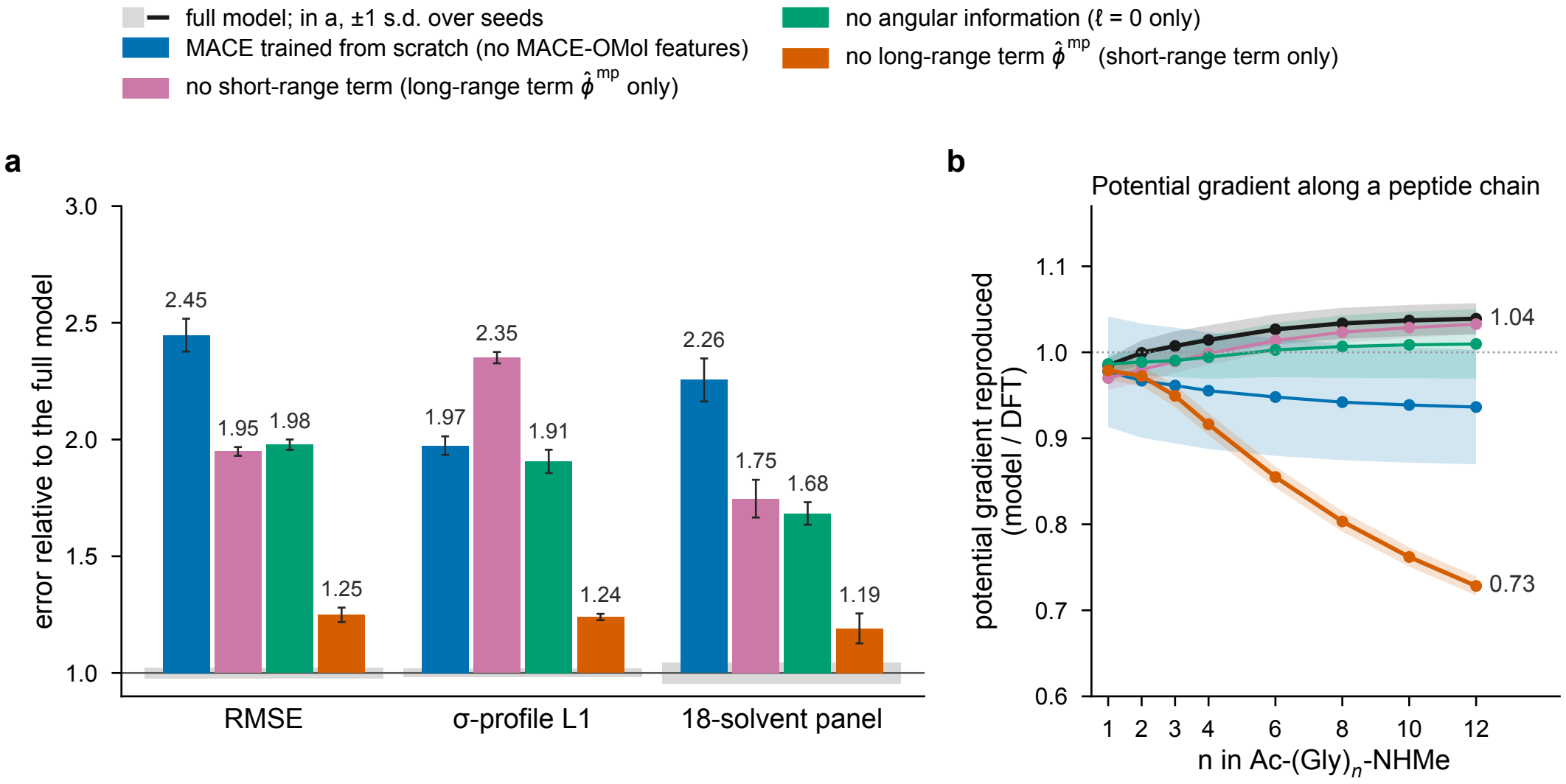

**Extended Data Fig. 2 | Ablations of the CosMACE architecture.**
Models trained on a 7% subset of the data without highly charged ions, multi-molecule entries or any compound of the VLE set, even as a fragment (Methods; three seeds each). The variants replace the frozen MACE-OMol features by a MACE network trained from scratch, or remove the short-range term, the angular information ($\ell = 0$ only in both terms) or the long-range term. The MACE-OMol features were trained on far more data than the 7% subset, possibly including the test molecules (Methods). **a**, Median RMSE, σ-profile L1 and 18-solvent panel per 200 $Å^2$ on the 3,154 metal-free molecules of the four test sets of Fig. 3, pooled, relative to the mean of the three seeds of the full model (0.030 V, 4.2% and 0.061). Supplementary Note 2 gives the test sets separately. Bars, mean over seeds; error bars, s.d.; grey band, ±1 s.d. of the full model over its three seeds. **b**, Ratio of the potential gradient of each model to that of DFT along Ac-(Gly)$_n$-NHMe ($n$ = 1–12, 48 Å at $n$ = 12) (lines, mean over seeds; bands, s.d.); without the long-range term, the ratio falls steadily with chain length, to 0.73 at n = 12, against 1.04 for the full model and 0.94 with a MACE network trained from scratch.

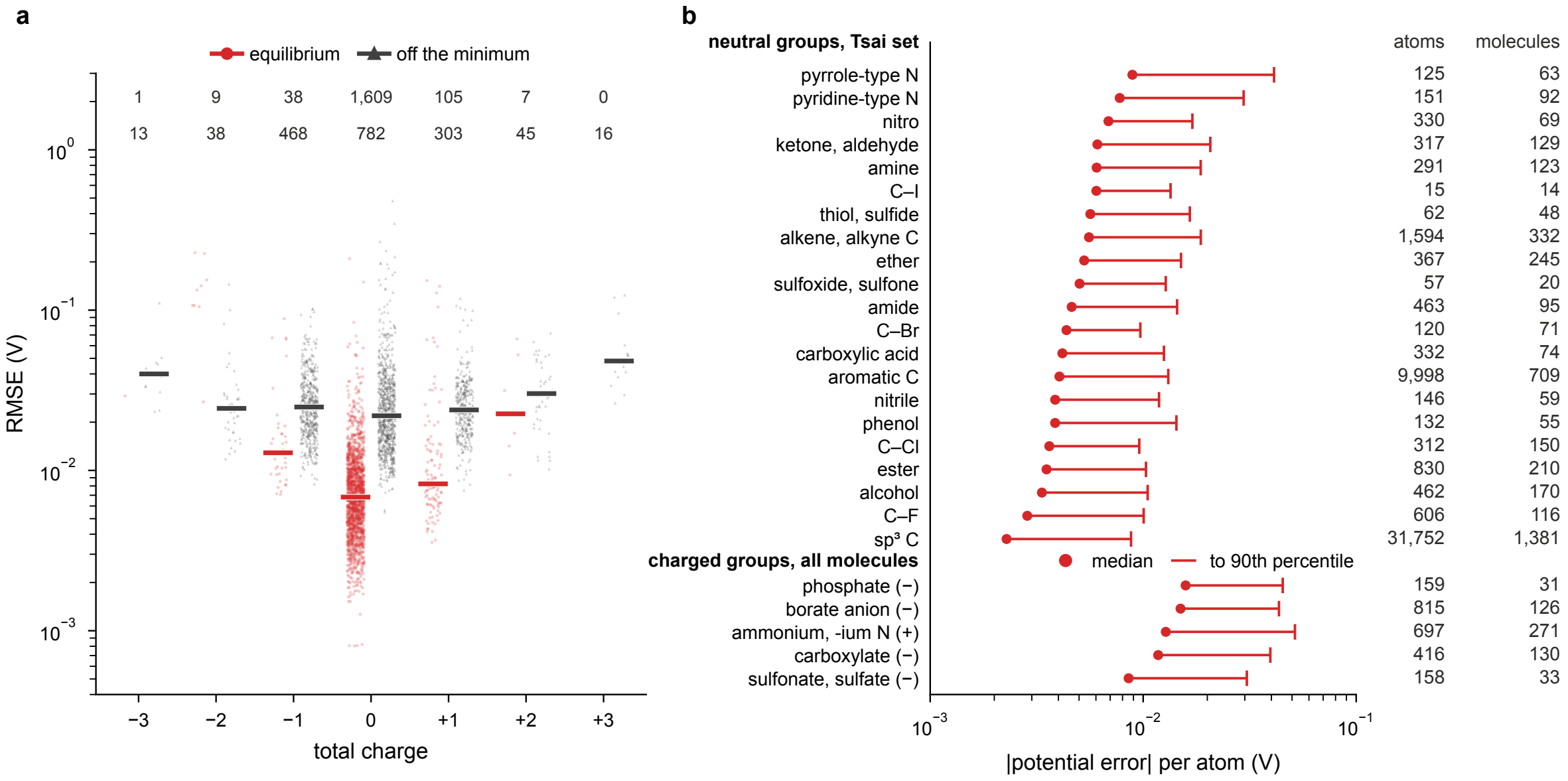

**Extended Data Fig. 3 | Error by total charge and by functional group.**

**a**, RMSE of held-out molecules by total charge, for single molecules and ions at equilibrium and for structures off the minimum: points, structures; lines, medians of bins with at least five compounds; numbers at the top, structures at equilibrium (upper row) and off the minimum (lower row). **b**, Median and 90th percentile of the absolute potential error per atom (the error averaged over the surface patch of the atom) by functional group. Each atom is assigned to one group, in the order charged groups, polyatomic groups, single heteroatoms and carbon; each hydrogen goes to the group of its heavy atom. Neutral groups come from the 1,549 neutral molecules of the Tsai set with assigned bonds, and charged groups from all held-out molecules. Right, numbers of atoms and of molecules. Not shown: groups found in fewer than five molecules. The error by element is in Supplementary Fig. 1.

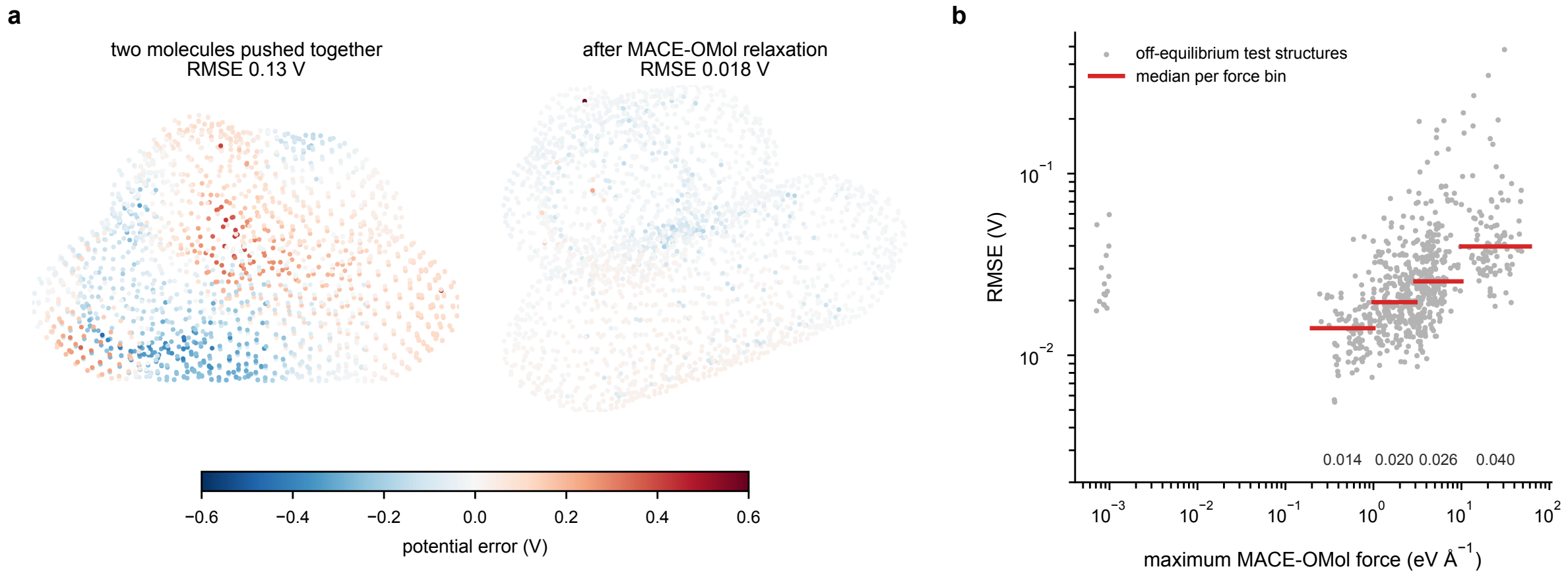

**Extended Data Fig. 4 | Structures far from a minimum.**

**a**, Potential error, with its mean over the molecule removed, on a test structure of two molecules pushed into each other (closest C–C contacts 1.7–2.0 Å), chosen for its large error, and on the same atoms after relaxation with MACE-OMol: RMSE 0.13 V before and 0.018 V after. **b**, RMSE of the off-equilibrium test structures against the maximum MACE-OMol force: the bin medians grow from 0.014 V at 0.1–1 eV Å$^{-1}$ to 0.040 V above 10 eV Å$^{-1}$; the structures on the left are near a minimum, with a median of 0.023 V. After relaxation with MACE-OMol, the four bins above 0.1 eV Å$^{-1}$ end at medians of 0.014–0.022 V, still above the 0.0067 V of the Tsai set (Supplementary Note 3).

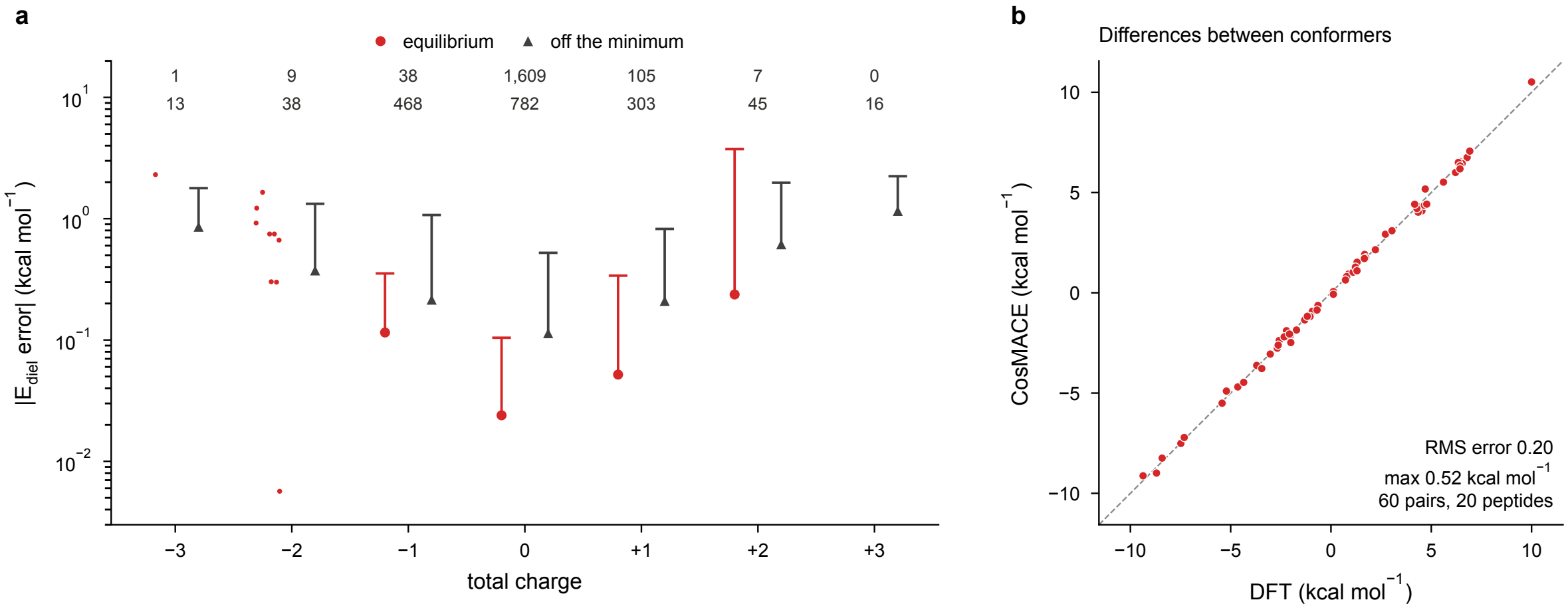

**Extended Data Fig. 5 | Dielectric energy for conformer weighting.**

**a**, Absolute error of the dielectric energy (equation (9)) against DFT for held-out molecules by total charge, for single molecules and ions at equilibrium and for structures off the minimum. Markers, medians of bins with at least five compounds, with lines up to their 90th percentiles; dots, structures of the other bins; numbers at the top, structures at equilibrium (upper row) and off the minimum (lower row). The error grows with the charge, and so does the dielectric energy. Relative to that energy, the median error at equilibrium is 0.29% for neutral species and 0.10–0.15% at charges ±1 and +2, and off the minimum 0.50% for neutral and 0.19–0.27% for charged species. **b**, Dielectric contribution to the energy difference between two conformers, CosMACE against DFT, for 60 conformer pairs of 20 cyclic peptides (root-mean-square 0.20 kcal mol$^{-1}$, maximum 0.52 kcal mol$^{-1}$).

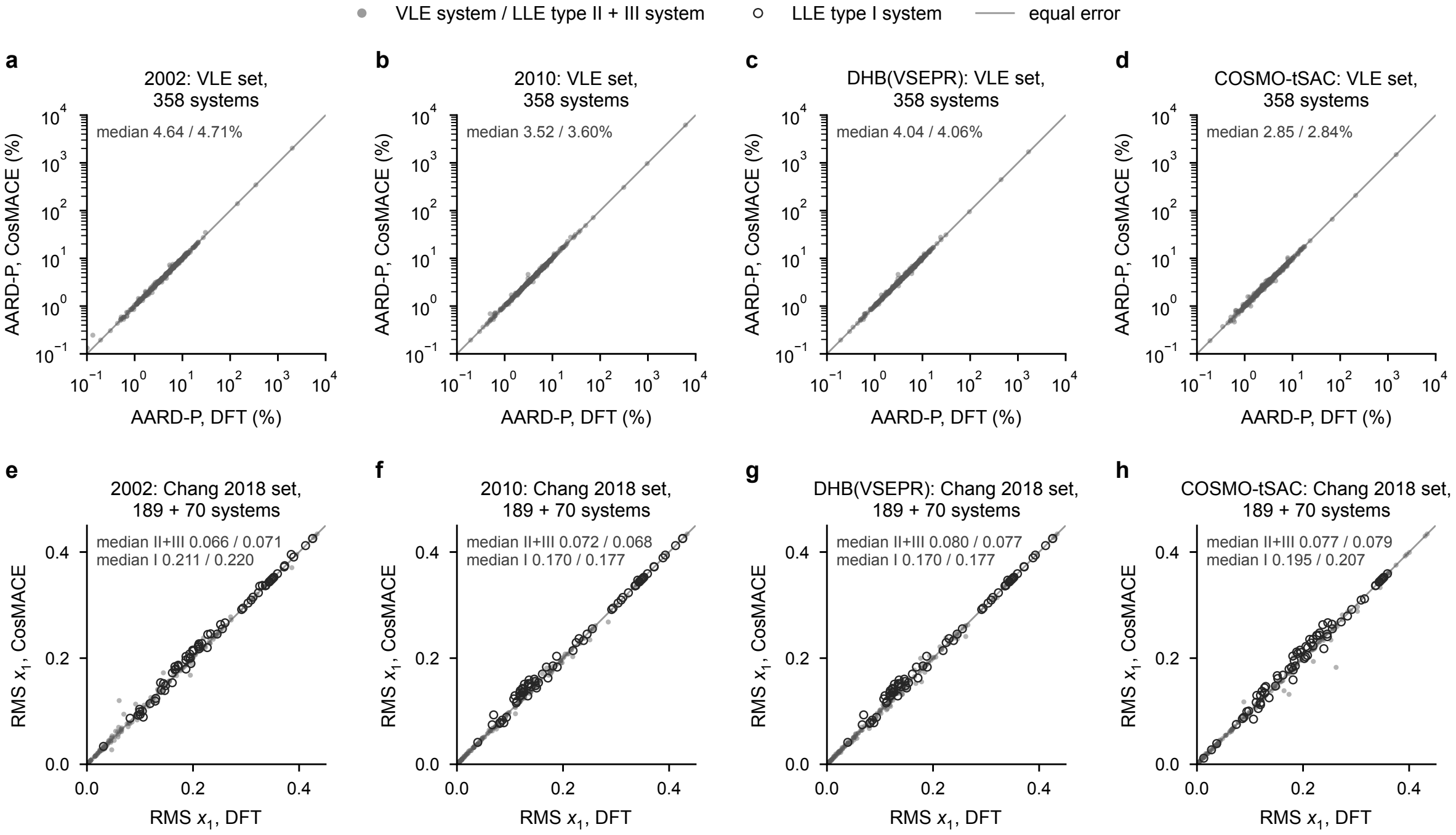

**Extended Data Fig. 6 | CosMACE surfaces in four COSMO-SAC models.**

COSMO-SAC 2002, 2010, DHB(VSEPR) and COSMO-tSAC (columns): per-system error with CosMACE surfaces against that with DFT surfaces; numbers, medians on DFT / CosMACE surfaces. **a–d**, Average absolute relative deviation in pressure (AARD-P) of the 358 systems of the VLE set. **e–h**, Root-mean-square error in $x_1$ over all measured points of the Chang 2018 liquid–liquid set[4,45] (Methods), for 189 type II and III systems (grey dots) and 70 type I systems (open circles). On type I, where no hydrogen-bonding terms apply, 2010 and DHB(VSEPR) coincide. The parameters of all four models (for COSMO-tSAC, its final network) were fitted to DFT surfaces and are used unchanged; they were fitted on data that include the VLE set and, for 2010 and DHB(VSEPR), also our liquid–liquid database (Methods).

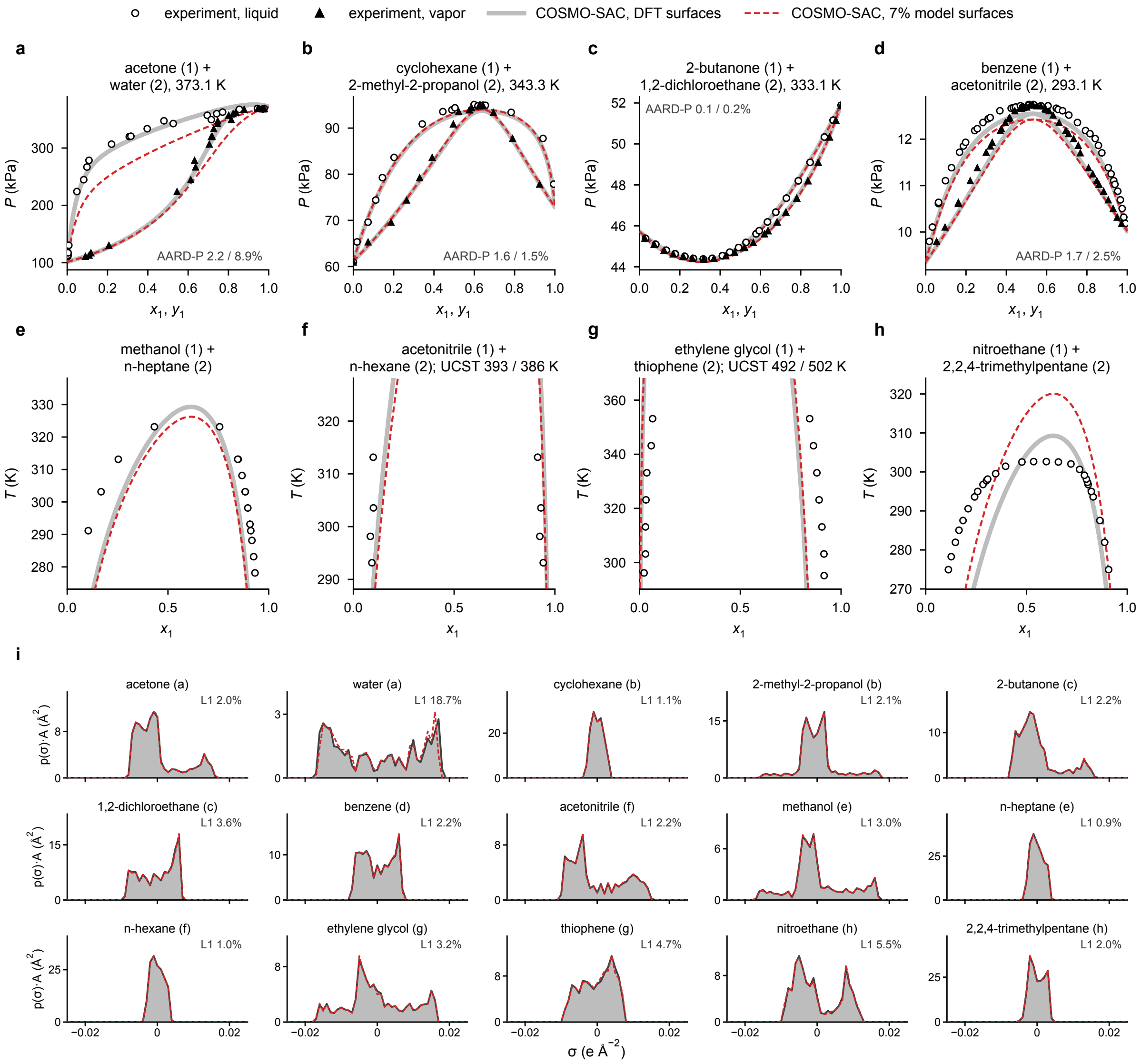

**Extended Data Fig. 7 | Phase equilibria from a model that has not seen the compounds.**
As Fig. 4, with the surfaces of a model trained on the 7% subset of the data, which contains neither water nor any other compound of the VLE set (Methods), in place of CosMACE (red dashed lines); seed 5 of the three models of Supplementary Table 8. **a–d**, Isothermal vapor–liquid equilibria; numbers, AARD-P with DFT / 7% model surfaces. **e–h**, Liquid–liquid binodals. **i**, σ-profiles of the 15 compounds of **a–h** with their relative L1 differences from DFT.

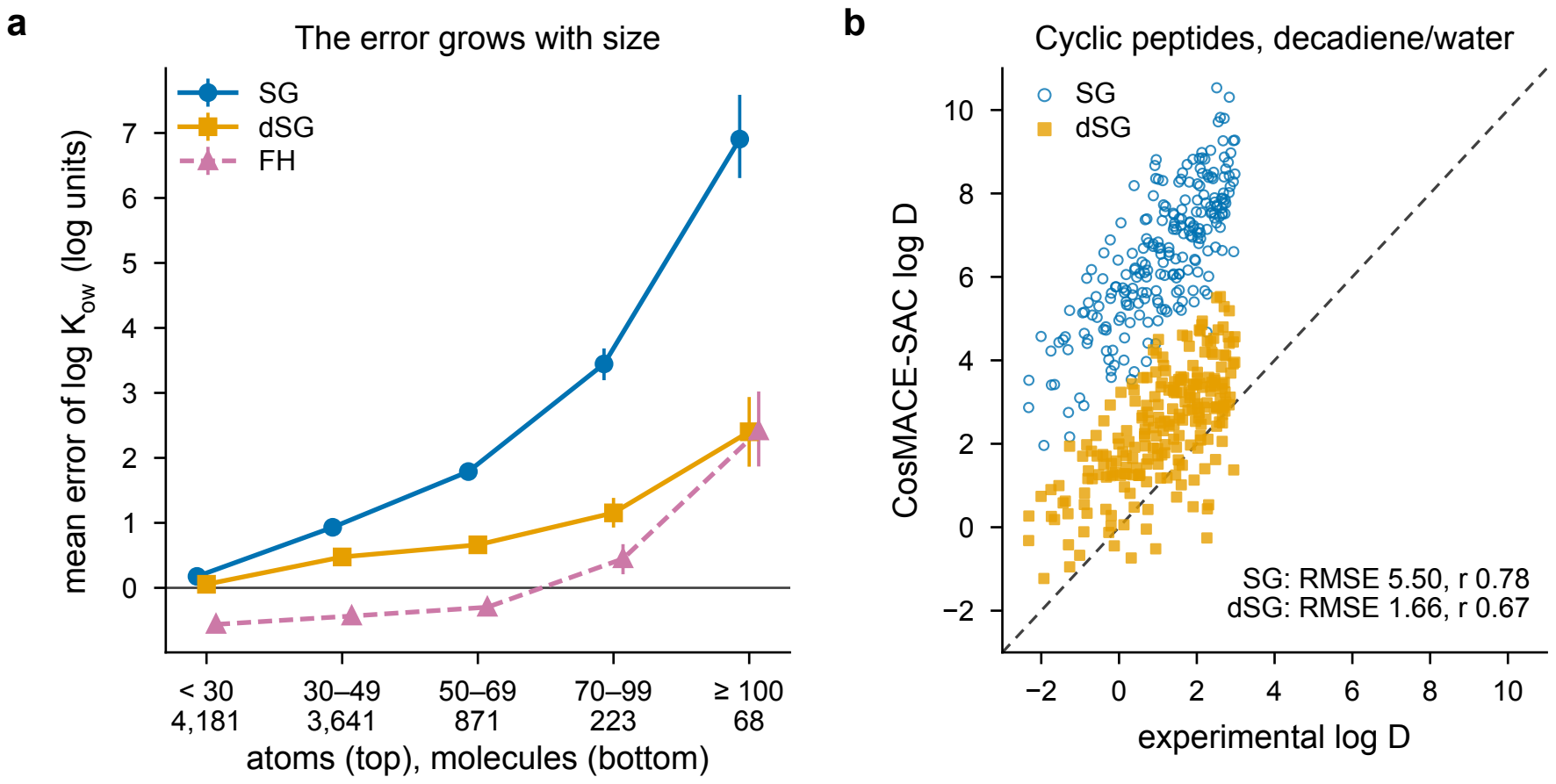

**Extended Data Fig. 8 | Size dependence of the log $K_{ow}$ error, and log D of cyclic peptides.**

**a**, SangsterLogP[38], 8,984 molecules: mean signed error of log $K_{ow}$ per size bin with the Staverman–Guggenheim term (SG), with the damped term (dSG) and with the Flory–Huggins term (FH); positive values are overestimates; bars, 95% bootstrap intervals. **b**, log D of 233 cyclic peptides between decadiene and water against the measurements of Naylor et al.[44], with SG and dSG (Methods).

**Extended Data Table 1 | Data split.**

Entries and groups of the training, validation and test data. A group holds the entries that share their first InChIKey block, across sources, charge states and conformers; entries without an InChIKey are grouped by cluster composition or by hydrated ion and number of waters, or form a group each, as do the 318 highly charged ions added to training after the split (Supplementary Note 4). A group is counted in every row that holds one of its entries; each of the 107 validation groups also in training holds a common compound (Methods). Test lists the 3,492 scored entries, those of the four test sets of Fig. 3; the other 496 entries of the test split (Supplementary Table 3) share a group with a common compound or are ion conformers outside the test sets (Supplementary Note 4). The 7% model was trained on 10% of the weight groups (entries that share one loss weight) of each category of Supplementary Table 3, without highly charged ions, multi-molecule entries or any compound of the VLE set (Methods); its test omits the 338 test structures with a metal, an element absent from its training data. The 139 highly charged ions, the 62 cations and the villin headpiece used as validation data in choosing the released model (Supplementary Note 4) are not counted.

| Model | Split | Entries | Groups | Groups also in training |
| --- | --- | ---: | ---: | ---: |
| Released | Training | 45,098 | 30,501 | — |
| | Validation | 2,256 | 1,547 | 107 |
| | Test | 3,492 | 2,582 | 0 |
| | All | 50,846 | 34,523 | — |
| 7% model | Training | 3,155 | 2,365 | — |
| | Validation | 132 | 113 | 0 |
| | Test | 3,154 | 2,436 | 0 |
| | All | 6,441 | 4,914 | — |

## Extended Data Table 2 | CosMACE and its alternatives.

Distance from $\omega$B97M-V/def2-TZVP surfaces on the 64 molecules of the route test with 12–66 atoms (mean 36), at the same MACE-OMol structures, with COSMO-SAC parameters fitted to $\omega$B97M-V: medians of RMSE, $\sigma$-profile L1, 18-solvent panel per 200 $Å^2$ and absolute difference in the dielectric energy (equation (9)). Refit: out-of-fold mean absolute error in $\ln \gamma$ on the VLE set with COSMO-SAC 2002 refitted to that surface, against experiment. Time: wall-clock seconds for the 104-atom peptides of Fig. 1b, from the geometry to the charges, without relaxation, with 36 cores on one CPU node of the type that ran the DFT reference (four-core times in Supplementary Note 16). Fixed-charge routes take the potential of the charges on the cavity (Methods). n.a., not applicable; n.m., not measured.

| Route | RMSE (V) | L1 (%) | Panel | Dielectric energy (kcal $mol^{-1}$) | Refit, MAE in $\ln \gamma$ | Time (s) |
| --- | --- | --- | --- | --- | --- | --- |
| $\omega$B97M-V/def2-TZVP | reference | reference | reference | reference | 0.106 | 836 |
| CosMACE | 0.014 | 1.5 | 0.016 | 0.069 | n.a. | 9.7 |
| BP86/def2-TZVP | 0.044 | 6.9 | 0.14 | 0.86 | 0.113 | 152 |
| $r^2$SCAN-3c | 0.047 | 7.3 | 0.11 | 0.32 | 0.114 | 97 |
| BP86/def2-SVP | 0.086 | 17 | 0.43 | 2.49 | 0.115 | 68 |
| MMFF94 charges | 0.30 | 36 | 0.64 | 3.31 | 0.151 | n.m. |
| GFN2-xTB charges, ALPB | 0.34 | 59 | 1.25 | 6.27 | n.m. | n.m. |
| GFN2-xTB charges, gas | 0.39 | 73 | 1.88 | 11.02 | 0.256 | n.m. |

# Supplementary Information

## DFT-level continuum solvation from small molecules to proteins with an equivariant neural network

### Contents

**Supplementary Tables**

## Supplementary Note 1: The two terms by length scale and the dipole of the latent multipoles

Written out, the expansion of equation (2) is

$$
\begin{aligned}
\phi_m = k_e \sum_{i=1}^{N} \left[ \frac{q_i}{r_{mi}} + \frac{\mathbf{p}_i \cdot \hat{\mathbf{r}}_{mi}}{r_{mi}^2} + \frac{\hat{\mathbf{r}}_{mi}^{\top} \mathbf{\Theta}_i \, \hat{\mathbf{r}}_{mi}}{r_{mi}^3} \right] \\
+ k_e \sum_{i=1}^{N} \sum_{\ell \geq 3} \sum_{M=-\ell}^{\ell} \frac{4\pi}{2\ell + 1} \frac{Q_{i,\ell M} \, Y_{\ell M}(\hat{\mathbf{r}}_{mi})}{r_{mi}^{\ell+1}} + \phi_m^{\text{pen}},
\end{aligned}
$$

with the higher multipole moments $Q_{i,\ell M}$, the real spherical harmonics $Y_{\ell M}$ and the correction $\phi_m^{\text{pen}}$ for the electron density that reaches beyond the cavity. The long-range term has the form of the first line, with kernels screened near the atoms (equation (7)). The second line and what the screening removes are left to the short-range term. This is the design; how the trained terms divide the potential is measured below.

The long-range term carries 66% of the offset-free DFT potential for neutral molecules at equilibrium and 82–91% for ions. These are Shapley shares in the area-weighted inner product, $s_i = (2\langle \mathbf{y}, \mathbf{x}_i \rangle - \langle \mathbf{x}_i, \mathbf{X} \rangle)/\|\mathbf{y}\|^2$, where $\mathbf{y}$ is the offset-free DFT potential, $\mathbf{x}_i$ the offset-free terms and $\mathbf{X}$ their sum; with the error $\|\mathbf{y} - \mathbf{X}\|^2/\|\mathbf{y}\|^2$ they add up to one. To see how the two terms of equation (3) divide the DFT potential, we split the offset-free potential and each term of a molecule by length scale, using differences of area-weighted Gaussian smoothings over segment distances with widths of 0.5, 1, 2 and 4 Å. In each band, the share of a term is its projection on the DFT potential in that band. For the 1,609 held-out neutral molecules at equilibrium, the median share of the short-range term is 0.21 above 4 Å, 0.24 at 2–4 Å, 0.33 at 1–2 Å, 0.48 at 0.5–1 Å and 0.64 below 0.5 Å. The long-range term therefore draws the overall pattern, and the short-range term adds the fine detail. The molecular dipole of the latent multipoles is the sum of $\tilde{q}_i \mathbf{r}_i$ and $\tilde{\mathbf{p}}_i$; no dipole enters the training. On the Tsai test set (1,563 molecules) it differs from the DFT dipole by a mean absolute error of 0.058 D. On the 1,328 of them with a dipole above 0.5 D, the median relative error is 1.4% and the median cosine between the two vectors 0.9999.

We repeated both analyses with three models of the same architecture trained on the 7% subset (Methods), on the 1,592 neutral molecules they can predict. The short-range share also rises at every step, but from 0.24–0.26 above 4 Å to 0.71–0.74 below 0.5 Å, and the dipoles are too small: the median relative error is 5–12% and the median ratio to DFT 0.88–0.95, with the direction still correct (median cosine 0.9995–0.9997). The 7% models therefore divide the potential by length scale in the same pattern, but with a larger short-range share at every scale. The division between the terms is learned and depends on the training data; the numbers above describe the released model, not the architecture. The 7% subset also lacks multi-molecule entries, so this test does not separate the amount of data from its content.

## Supplementary Note 2: Seed spread

To estimate how much the results of one training run depend on the random seed, the CosMACE architecture was trained three times (seeds 5, 6 and 7) on the 7% subset of the training data (Methods; Supplementary Note 4). Across the three models, the standard deviation relative to the mean is 3.2% for the median RMSE of the off-equilibrium set (5.2% for its 18-solvent panel), 2.0% for the Tsai test set, 1.5% for the clusters and other charged species and 3.0% for the ions (8.2% for their panel). The ratio of the potential gradient to that of DFT along $\text{Ac-(Gly)}_{12}\text{-NHMe}$ varies by 0.018 around 1.039. The VLE-set fidelity varies much more, by 19% (0.0113–0.0164), because it is dominated by a few small, strongly polar compounds that the subset does not contain, such as water. Differences between models below these levels are not resolved by single training runs. The ablations of Extended Data Fig. 2 exceed them, except the model without the long-range term on the panel of the clusters and other charged species. Without that term, the errors pooled over the test sets are 1.19–1.25 times those of the full model, and along the peptide the ratio of the model’s potential gradient to that of DFT is 0.73 instead of 1.04.

**Ablations by test set.** Extended Data Fig. 2a pools the test sets; half of the molecules are in the Tsai test set and 91 are ions of ionic liquids, so the pooled numbers lean toward the Tsai set and the clusters and other charged species (Supplementary Table 9). Another summary is the geometric mean of seven metrics, namely the median RMSE on the four test sets, the mean panel without the division by area of equation (19) on the off-equilibrium set and the ions, and the fidelity on the VLE set. It is 2.77 ± 0.16 with a MACE network trained from scratch, 1.87 ± 0.08 without the short-range term, 1.82 ± 0.12 without angular information and 1.19 ± 0.05 without the long-range term. The fidelity on the VLE set was left out of the figure because it varies strongly between seeds: its ratios are 2.60 ± 1.20, 1.99 ± 0.29, 2.10 ± 0.99 and 1.28 ± 0.23 in the same order.

**Supplementary Table 9 | Ablations by test set.** Median over molecules for each seed; the columns of the variants give the ratio to the mean of the three seeds of the full model, mean ± s.d. over seeds. The full-model column gives that mean. Panel per 200 $\text{Å}^2$, with the nine polar liquids for charged species. Molecules of the four test sets of Fig. 3 without metals.

| Test set | Metric | Full model | MACE from scratch | No short-range term | No angular information | No long-range term |
| --- | --- | --- | --- | --- | --- | --- |
| All four, pooled (3,154) | RMSE (V) | 0.030 | 2.45 ± 0.07 | 1.95 ± 0.02 | 1.98 ± 0.02 | 1.25 ± 0.03 |
| | L1 (%) | 4.2 | 1.97 ± 0.04 | 2.35 ± 0.02 | 1.91 ± 0.05 | 1.24 ± 0.01 |
| | Panel | 0.061 | 2.26 ± 0.09 | 1.75 ± 0.08 | 1.68 ± 0.05 | 1.19 ± 0.06 |
| Tsai test (1,563) | RMSE (V) | 0.014 | 1.72 ± 0.02 | 2.85 ± 0.01 | 2.12 ± 0.02 | 1.27 ± 0.02 |
| | L1 (%) | 2.2 | 1.60 ± 0.04 | 3.81 ± 0.01 | 2.10 ± 0.02 | 1.24 ± 0.02 |
| | Panel | 0.019 | 1.62 ± 0.06 | 2.07 ± 0.06 | 1.90 ± 0.10 | 1.23 ± 0.04 |
| Off-equilibrium (639) | RMSE (V) | 0.058 | 3.45 ± 0.12 | 1.66 ± 0.01 | 1.93 ± 0.04 | 1.20 ± 0.03 |
| | L1 (%) | 6.7 | 2.19 ± 0.03 | 1.68 ± 0.02 | 1.83 ± 0.05 | 1.17 ± 0.02 |
| | Panel | 0.122 | 2.54 ± 0.08 | 1.58 ± 0.03 | 1.69 ± 0.12 | 1.12 ± 0.02 |
| IL ions (91) | RMSE (V) | 0.022 | 2.16 ± 0.30 | 2.34 ± 0.09 | 1.93 ± 0.11 | 1.31 ± 0.03 |
| | L1 (%) | 2.9 | 1.76 ± 0.22 | 2.83 ± 0.10 | 1.85 ± 0.12 | 1.36 ± 0.05 |
| | Panel | 0.087 | 2.03 ± 0.27 | 1.44 ± 0.28 | 1.31 ± 0.17 | 1.12 ± 0.09 |
| Clusters and other charged species (861) | RMSE (V) | 0.083 | 3.63 ± 0.28 | 1.73 ± 0.06 | 1.98 ± 0.01 | 1.17 ± 0.03 |
| | L1 (%) | 9.1 | 2.41 ± 0.33 | 1.68 ± 0.02 | 1.75 ± 0.04 | 1.18 ± 0.05 |
| | Panel | 0.393 | 3.08 ± 0.51 | 1.41 ± 0.09 | 1.47 ± 0.18 | 1.04 ± 0.10 |

**The long-range term on the largest structures.** On Trp-cage, PEG57 and villin, the geometric mean over the three structures of the ratio of RMSE without the long-range term to that with it is 1.45, 1.91 and 1.82 when both models share a seed, and 1.39–2.30 over all nine pairings of seeds.

## Supplementary Note 3: Relaxing the off-equilibrium test structures

The structures of the off-equilibrium set are, all but 15, away from a minimum, and their median potential error is higher than that of the Tsai set. We tested how much of this difference comes from the geometry. From the structures of 7–40 atoms, 150 were drawn at random within four ranges of the maximum MACE-OMol force, relaxed with MACE-OMol to a maximum force of $10^{-3}$ eV $Å^{-1}$ and recomputed with DFT under the protocol of the Methods; 15 further structures were already at a MACE-OMol minimum with their own DFT surface. CosMACE was compared with DFT at the same geometry. Estimates are weighted by the size of each force range, with 95% bootstrap intervals.

Relaxation lowers the error: the weighted geometric mean of the ratio of relaxed to original RMSE is 0.71 (0.65–0.76), and the median falls from 0.0256 V to 0.0177 V. It does not reach the level of the Tsai set, whose median is 0.0067 V: the ratio of the two medians is 2.7 (2.4–3.0). The median falls from 0.0149 to 0.0145 V for forces of 0.1–1 eV $Å^{-1}$, from 0.0248 to 0.0182 V for 1–3 eV $Å^{-1}$, from 0.0262 to 0.0216 V for 3–10 eV $Å^{-1}$ and from 0.0395 to 0.0160 V for 10 eV $Å^{-1}$ or more; the 15 structures near a minimum stay at 0.0225 V. The excess error at large forces therefore comes from the geometry, and relaxed structures in the four force ranges end at 0.014–0.022 V. The test covers 165 of the 667 structures.

## Supplementary Note 4: Training data

**Sources.** The data come from three sources: the Tsai set, OMol25 and structures generated in this work. Supplementary Table 3 divides them into thirteen categories, with their training, validation and test entries and their share of the training weight. Geometries were taken as follows.

- *Tsai set*: BP86/TZP gas-phase minima of organic molecules from the database of Tsai and Lin[1] (elements C, H, N, O, F, Si, P, S, Cl, Br, I; median 26 atoms, maximum 230), used as provided after a structure audit that rejected 10 of 19,387 structures (split into fragments, collapsed atoms or an odd number of electrons).
- *OMol25*: structures of the OMol25 validation split[2] used as provided: neutral closed-shell structures of up to 40 atoms; charged closed-shell structures of up to 40 atoms; and multi-fragment clusters of up to 60 atoms (ions in water, metal cations or anions in organic solvents) with well-separated fragments and clean fragment charges. Most are snapshots rather than minima.
- *Common compounds*: 2,888 ωB97M-V/def2-TZVPD minima, one local minimum per compound.
- *Small molecules*: 885 species of two to eight atoms at BP86/TZP geometries.
- *Ions and zwitterions*: for each species, a conformer search with CREST[3,4] at the GFN2-xTB//GFN-FF level[5,6] (for species of more than 60 atoms, RDKit conformers ranked with GFN-FF and GFN2-xTB), followed by optimization in a conductor at the $r^2$SCAN-3c/C-PCM level[7], keeping up to three conformers within 3 kcal $mol^{-1}$; earlier gas-phase BP86/TZP geometries that kept the bonding of the species were added as further samples.

- *Ion pairs*: metal–ligand pairs and polyhalide or hydrogen-bonded anions at BP86/TZP gas-phase geometries.
- *Water clusters and hydrated ions*: $(H_2O)_n$ with n = 2–20 and anion and metal-cation hydrates with up to 16 waters, taken as snapshots of GFN2-xTB molecular dynamics at 300 K[5] and as their minima, keeping only structures in which every water and the ion stayed intact.
- *Rare motifs*: molecules with hypervalent halogens, boron, S–F, S–S and P–S bonds and small inorganic anions: RDKit conformers pre-optimized with GFN2-xTB and optimized with MACE-OMol to a maximum force of $10^{-3}$ eV $Å^{-1}$.
- *Highly charged species*: 318 ions of 40–766 atoms with total charges from −13 to +29, taken mostly from PubChem in the protonation state of the record and relaxed with MACE-OMol in the gas phase for at most 200 steps from a force-field structure, so that most are not at a minimum. Most were drawn at random within bins of charge and size; 97 cations were added because an earlier CosMACE model gave them extreme potentials or charge densities, a short-range term above 1 V r.m.s. or $|\sigma|$ above 0.05 e $Å^{-2}$ on more than 0.1% of the area. Structures that fragmented or changed a bond on relaxation were left out, except 11 taken on purpose so that such structures are also represented. Of the 318, 102 have surfaces at the reference level; the other 216, all of more than 120 atoms, have surfaces at BP86 with the def2-SVP basis set (cations) or ma-def2-SVP (anions). The anions use ma-def2-SVP, which adds diffuse functions, because their def2-SVP surfaces differ from the reference level by a median L1 of 27% (38 anions of 40–120 atoms); for cations, BP86/def2-SVP differs from it by a median L1 of 11% (31 cations of 40–120 atoms). Of the 318 surfaces, 111 were computed with ORCA’s cavity thresholds at 1.5 instead of five points per $Å^2$. On five highly charged ions of 124–448 atoms, this gives 26–30% of the usual points and changes the potential there by a median of 0.012 V r.m.s. A further 139 ions were drawn in the same way and kept out of training; 39 of them are cations chosen by the same criterion as the 97, and 69 have the coarser cavity. Their scores served as validation data to choose the weight of these data and the released model, together with those of a relaxed villin headpiece at a charge of +6 and of 62 further cations (charges +3 to +20, 454–692 atoms) with BP86 surfaces, which were never trained and have a median L1 of 6.0% and a median RMSE of 0.158 V. The test sets of Fig. 3 also informed the choice of the released model, among candidates whose test-set errors lie within a few percent of one another. For the 48 with surfaces at the reference level (charges −10 to +8, 42–290 atoms), the median $\sigma$-profile L1 is 4.8% and the median RMSE 0.067 V, against an L1 of 4.1% and an RMSE of 0.035 V for the 102 training ions at that level; three of the 48 (charges −8, +7 and +6, 48–113 atoms) have an L1 above 30%. For the other 91, with BP86 surfaces (charges −20 to +29, 124–788 atoms), the median L1 is 6.8% and the median RMSE 0.129 V; these values include the difference between BP86 and the reference level.

**Supplementary Table 3 | Training data by source and category.** Entries in the training, validation and test splits and share of the training weight. Test entries are counted before the exclusion of molecules that share their first InChIKey block with a common compound. The 139 highly charged ions used as validation data (Supplementary Note 4) are not counted. The sixth column names the test set of Fig. 3 to which the test entries of each category belong. Scored are 1,563 of the 1,800 Tsai entries, 91 of the 335 entries of ions of ionic liquids (one conformer per ion), all 667 neutral OMol25 entries and 1,171 of the 1,186 entries of the other seven categories (Supplementary Note 4).

| source | category | training | validation | test | test set of Fig. 3 | share of training weight |
| --- | --- | ---: | ---: | ---: | --- | ---: |
| Tsai set | organic molecules | 16,685 | 884 | 1,800 | Tsai set | 34.5% |
| OMol25 | neutral ($\leq 40$ atoms) | 10,526 | 599 | 667 | off-equilibrium set | 15.5% |
| | charged | 3,174 | 167 | 285 | clusters and other charged species | 11.2% |
| | clusters | 5,100 | 290 | 500 | clusters and other charged species | 12.2% |
| this work | water clusters and hydrated ions | 1,111 | 62 | 264 | clusters and other charged species | 2.0% |
| | ions of ionic liquids | 3,520 | 156 | 335 | IL ions | 11.6% |
| | other ions | 526 | 37 | 81 | clusters and other charged species | 2.3% |
| | ion pairs | 58 | 3 | 7 | clusters and other charged species | 0.6% |
| | zwitterions | 252 | 10 | 31 | clusters and other charged species | 1.2% |
| | rare motifs | 96 | 7 | 18 | clusters and other charged species | 1.2% |
| | small molecules | 844 | 41 | 0 | — | 3.4% |
| | common compounds | 2,888 | 0 | 0 | — | 3.9% |
| | highly charged species | 318 | 0 | 0 | — | 0.2% |
| total | | 45,098 | 2,256 | 3,988 | — | 100% |

**Closed-shell screening.** COSMO-SAC assumes a closed-shell density, so only closed-shell singlets were kept. A MACE-OMol singlet–triplet energy gap, calibrated against 860 ωB97M-V wavefunction-stability labels, flagged suspects; 4,055 entries with a gap below 1 eV were checked with ORCA’s stability analysis at their own geometry. Entries whose restricted solution was unstable were relaxed with MACE-OMol (LBFGS, maximum force $10^{-3}$ eV $\text{Å}^{-1}$) and recomputed: 825 were replaced by their stable relaxed structure, in 254 cases with changed connectivity, which we accepted because the geometry–potential pair remains valid; 59 were dropped. For the common compounds, the ORCA HOMO–LUMO gaps (median 11.8 eV, none below 6 eV) and stability checks of the four with the smallest gaps showed no open-shell case. The highly charged species were computed with the stability analysis and kept only if the restricted solution was stable.

**Split and weights.** Entries with an InChIKey (all but 8,957) were grouped by their first InChIKey block across all sources, charge states and conformers, and every group lies entirely in one split, except that all common compounds were placed in training (Methods) and that one thiocyanate entry was moved from test to training for the released model. The test compounds were drawn at random from each category separately: 10% of the Tsai set within strata of rarest element and size; 10% of the ions of ionic liquids within strata of charge and size and of the other ions, ion pairs and zwitterions within strata of charge; 8% of the charged OMol25 structures within strata of charge and domain and of the OMol25 clusters within strata of subset and metal; 15% of the rare motifs; and 5% of the neutral OMol25 structures. Water clusters and hydrated ions were held out by number of waters (3 and 10 for hydrated ions; 5, 11 and 17 for pure water), so that every hydrated ion remains in training. The test compounds of the Tsai set, the ions of ionic liquids and the neutral OMol25 structures were drawn for the first models and kept for all later ones. The small molecules have no test compounds, and 5% of the remaining compounds went to validation at random. For the cluster and hydrate categories the held-out unit is a composition class (cluster composition; hydrated ion and number of waters), so their fragments can be in training: of the 1,075 scored multi-fragment structures, 915 have a polyatomic fragment in training and 589 have only such fragments. Seventy-three test clusters are pure water, where only the size is held out. Ninety-three scored structures are exact graph twins of a training entry; without them the medians of Fig. 3a barely move (Tsai 0.00668 to 0.00667 V, off-equilibrium set 0.02312 to 0.02325 V, clusters and other charged species 0.02311 to 0.02284 V). The 254 entries whose connectivity changed on relaxation were not regrouped; 16 of them are scored. By molecular graph, 10 of 1,554 Tsai test molecules, 3 of 91 ions, 11 of 354 single-molecule structures of the clusters and other charged species and 35 of 403 of the off-equilibrium set occur in training as fragments of multi-molecule entries or in entries whose InChIKey is missing or differs from the perceived structure; they are still scored. Every training entry has the weight of its category divided by the number of entries in its weight group (the entries of its group from the same category or, for ions, ion pairs and zwitterions, of the same species); a common compound joins a training weight group of its first InChIKey block from the Tsai set, small molecules, rare motifs or OMol25, if there is one. Each highly charged species is a weight group of its own; those with BP86 surfaces have one tenth of the weight of those at the reference level, and a structure with more than 150,000 atom–segment pairs keeps a random subset of its surface points. Charged species carry 39.5% of the training weight. Test molecules that share a block with a common compound are excluded from scoring (237 of the Tsai test set, 5 ions, 15 clusters and other charged species). Of the 335 entries of ions of ionic liquids in the test split, 96 are in the evaluation set, one per ion, its conformer of lowest energy in the conductor. In total, 3,492 of the 3,988 test entries are scored. The 7% subset used for ablations and seed replicates was drawn from the training and validation data without the highly charged ions, in three steps: every entry consisting of more than one molecule (clusters, hydrates, ion pairs, multi-molecule snapshots) and every weight group containing a compound of the VLE set, even as a fragment, were removed; 10% of the remaining weight groups of each category were drawn; and drawn entries that fall apart into fragments when two atoms count as bonded only below 1.10 rather than 1.25 times the sum of their covalent radii (308, mostly compressed snapshots) were dropped. It has 3,155 training and 132 validation entries of 13 elements and no metals; charged species carry 31.6% of its training weight. Pyridinium, the conjugate ion of pyridine, a compound of the VLE set, remains as one entry with 0.15% of the training weight.

**Tails.** In the Tsai test set, 61 of 1,563 molecules have RMSE above 0.02 V, 20 above 0.03 V, 10 above 0.05 V and 2 above 0.1 V. Most of the ten largest are extended $\pi$ systems: a chlorin and a vinyl pheophorbide of 77 atoms (0.208, 0.084 V), a tetrabenzoporphyrin (0.149 V), pyridine-4(1H)-thione (0.069 V), an azo-tetrazole diketone (0.061 V), an o-quinoid ketone (0.059 V), octaethylporphyrin (0.058 V), a nitrosocyclobutane (0.053 V), an arylazo-isoxazolone (0.052 V) and a merocyanine-type dye (0.052 V). Nine of the 667 structures of the off-equilibrium set contain boron, and their reference surfaces use the boron radius of an earlier table (1.792 Å); without them the median RMSE is 0.02299 V instead of 0.02312 V.

**Novelty of the test sets.** The split holds out constitution and does not separate chemical families. Of the 1,554 Tsai test molecules whose graph could be perceived, 604 have no ring, 805 have a Murcko scaffold that occurs in training and 145 have one that does not; 40% of the distinct scaffolds in the test set are absent from training. A training molecule that differs by one $CH_2$ exists for 38.9% of them, and by one $CH_2$ or a methyl replaced by hydrogen for 52.8%. The median nearest-neighbor Tanimoto similarity (Morgan radius 2, 2,048 bits) is 0.67. Each fragment of a multi-molecule training entry counts as a training molecule. The error is higher for molecules with a novel scaffold and for those with no close neighbor in training (Supplementary Table 10).

**Supplementary Table 10 | Error against novelty, Tsai test set.** Medians, with the ratio and its 95% bootstrap interval for the pair in each row.

| comparison | molecules | RMSE (V) | ratio | panel per 200 $Å^2$ | ratio | relative L1 (%) | ratio |
| --- | --- | --- | --- | --- | --- | --- | --- |
| novel / seen scaffold | 145 / 805 | 0.0115 / 0.0073 | 1.58 [1.44, 1.76] | 0.0125 / 0.0089 | 1.41 [1.04, 1.84] | 1.6 / 1.1 | 1.46 [1.22, 1.59] |
| similarity < 0.4 / > 0.7 | 53 / 677 | 0.0130 / 0.0050 | 2.62 [2.18, 3.10] | 0.0162 / 0.0054 | 3.01 [2.19, 4.25] | 1.7 / 0.7 | 2.42 [2.00, 3.00] |

Spearman correlation with similarity is −0.51 for RMSE and −0.38 for the panel. Results for the other test sets are not shown, because they are less certain: their structures are distorted or their graphs less reliably perceived.

## Supplementary Note 5: Functional groups and $\ln \gamma\infty$

This analysis is exploratory. Its groups are not corrected for multiple comparisons. It uses the 1,549 neutral held-out molecules of the Tsai set in Extended Data Fig. 3, with groups assigned as in Extended Data Fig. 3b, and groups with at least 100 atoms in this subset. Changes in $\ln \gamma\infty$ are CosMACE against DFT with COSMO-SAC 2002 at 298.15 K. The non-polar liquids of the 18-solvent panel are n-hexane, benzene, toluene and carbon tetrachloride; the protic ones are water, methanol, ethanol, 1-butanol and ethylene glycol.

The factor in Supplementary Table 11 is $\exp(\beta)$ from a regression of the logarithm of the root-mean-square panel change per 200 $Å^2$ on the logarithm of the number of heavy atoms and the presence of each group, with 95% intervals from a bootstrap over molecules. It compares molecules with and without the group and records presence, not amount. Across the 15 groups, the Spearman correlation of the potential error with the factor is 0.17 ($p = 0.55$) in non-polar and 0.37 ($p = 0.18$) in protic liquids. The other columns use molecules whose only non-carbon group is the one named (at least 10 molecules) and give medians, as a solute in these liquids, not scaled by area. Relative values are inflated where $\ln \gamma\infty$ is small, as for C–Br.

**Supplementary Table 11 | Functional groups and $\ln \gamma\infty$, Tsai set.** Potential error, median absolute error per atom of the group. Change, mean $|\Delta \ln \gamma\infty|$; $\ln \gamma\infty$, mean $|\ln \gamma\infty|$ from DFT; relative, per-molecule ratio of the two.

| group | potential error (V) | factor, non-polar | factor, protic | single-group molecules | non-polar: change | non-polar: $\ln \gamma\infty$ | non-polar: relative (%) | protic: relative (%) |
|---|---|---|---|---|---|---|---|---|
| carboxylic acid | 0.0042 | 7.22 [5.51, 9.42] | 2.19 [1.82, 2.62] | 30 | 0.0246 | 3.784 | 0.59 | 0.56 |
| amide | 0.0046 | 5.99 [4.64, 7.83] | 2.12 [1.77, 2.58] | 41 | 0.0170 | 2.722 | 0.57 | 1.23 |
| alcohol | 0.0033 | 4.24 [3.54, 5.16] | 1.03 [0.88, 1.22] | 101 | 0.0114 | 1.500 | 0.72 | 0.20 |
| nitro | 0.0069 | 3.02 [2.30, 4.02] | 2.05 [1.62, 2.64] | 10 | 0.0101 | 0.579 | 1.21 | 0.39 |
| pyrrole-type N | 0.0089 | 2.92 [2.12, 4.02] | 1.72 [1.26, 2.36] | 11 | 0.0038 | 0.460 | 0.72 | 0.22 |
| phenol | 0.0039 | 2.82 [2.17, 3.74] | 1.91 [1.45, 2.51] | 20 | 0.0077 | 1.314 | 0.64 | 0.21 |
| ketone, aldehyde | 0.0061 | 2.76 [2.28, 3.34] | 2.65 [2.21, 3.14] | 60 | 0.0037 | 0.522 | 0.76 | 0.58 |
| nitrile | 0.0039 | 2.49 [1.86, 3.52] | 1.85 [1.41, 2.45] | 21 | 0.0050 | 0.681 | 0.83 | 0.47 |
| ester | 0.0035 | 2.12 [1.73, 2.54] | 2.14 [1.84, 2.50] | 128 | 0.0030 | 0.743 | 0.53 | 0.28 |
| pyridine-type N | 0.0078 | 1.95 [1.53, 2.57] | 1.93 [1.52, 2.50] | 14 | 0.0039 | 0.519 | 0.72 | 0.89 |
| amine | 0.0060 | 1.87 [1.48, 2.42] | 2.37 [1.97, 2.87] | 35 | 0.0064 | 0.413 | 1.14 | 0.65 |
| ether | 0.0053 | 1.51 [1.29, 1.77] | 1.73 [1.52, 1.99] | 69 | 0.0019 | 0.335 | 0.61 | 0.20 |
| C–F | 0.0029 | 1.31 [1.04, 1.65] | 1.50 [1.20, 1.88] | 26 | 0.0018 | 0.214 | 0.73 | 0.09 |
| C–Br | 0.0044 | 1.12 [0.88, 1.42] | 1.02 [0.83, 1.26] | 38 | 0.0027 | 0.194 | 1.39 | 0.16 |
| C–Cl | 0.0036 | 0.86 [0.69, 1.05] | 0.97 [0.82, 1.13] | 42 | 0.0019 | 0.268 | 1.07 | 0.11 |
| hydrocarbons (no group) | – | – | – | 306 | 0.0012 | 0.281 | 0.48 | 0.07 |

## Supplementary Note 6: Other dielectric constants

Without retraining, the potential learned at the conductor limit gives the dielectric energy at other dielectric constants about as well as the conductor-limit DFT surface scaled in the same way, and at low $\varepsilon$ the error comes from that scaling.

**Design.** Twenty molecules below 30 atoms, drawn at random from the Tsai test set, and five ions, at the structures of Fig. 3; one of the ions, thiocyanate, is in the training data. ORCA follows the protocol of Supplementary Note 9 except for $\varepsilon = 78.4$ and $\varepsilon = 4.8$. Route: the conductor-limit potential of the model, the exact solve of equation (1), and the charges scaled by $f(\varepsilon) = (\varepsilon - 1)/\varepsilon$, the scaling ORCA uses. Baseline: the same from the stored conductor-limit DFT surface, which measures the scaling alone. As a check, the code reproduces ORCA’s printed energies at $\varepsilon = 10^6$ on all 20 stored jobs to $7.5 \times 10^{-4}$ kcal $mol^{-1}$.

**Supplementary Table 12 | The conductor-limit potential at finite dielectric constants, neutral molecules.** Error in the dielectric energy against ORCA’s corrected energy at that $\varepsilon$ (kcal $mol^{-1}$), and median relative L1 of the $\sigma$-profile.

| $\varepsilon$ | n | Route, median | Route, 90th percentile | Baseline, median | Baseline, 90th percentile | Route minus baseline, median | L1 route (%) | L1 baseline (%) |
|---|---|---|---|---|---|---|---|---|
| 78.4 | 20 | 0.057 | 0.127 | 0.054 | 0.090 | 0.027 | 1.7 | 0.5 |
| 4.8 | 20 | 0.635 | 1.042 | 0.642 | 1.074 | 0.022 | 6.7 | 6.8 |

The model adds little to the error (Supplementary Table 12). Route and baseline differ by a median of 0.027 kcal $mol^{-1}$ at $\varepsilon = 78.4$ and 0.022 at $\varepsilon = 4.8$, and by at most 0.13 and 0.11. At $\varepsilon = 4.8$ almost all of the error comes from the scaling, which ignores the response of the solute to a weaker dielectric. There the error has the same sign for all 20 molecules, grows with polarity (Spearman 0.92 against the magnitude of the dielectric energy), is 9% of the dielectric energy in the median and exceeds 1 kcal $mol^{-1}$ for 4 of the 20.

**Ions, descriptive.** Five anions of 3–7 atoms, compared on the energy that does not depend on the free constant of the potential, whose magnitude is 50–80 kcal $mol^{-1}$. The route differs from ORCA by 0.01–0.22 kcal $mol^{-1}$ at $\varepsilon = 78.4$ and by 0.001–1.41 at $\varepsilon = 4.8$, and from the baseline by up to 0.113 kcal $mol^{-1}$.

## Supplementary Note 7: Mixtures of held-out molecules

**Design.** The compounds of the VLE set are in the training data of CosMACE, so its difference from DFT surfaces on the 360 systems of the set (0.0025 in $\ln \gamma$, against 0.0045 for rotation; Supplementary Note 15) is not a held-out number. We therefore computed 1,000 random binary mixtures of the 1,563 molecules of the Tsai set at 298.15 K and eleven compositions, with COSMO-SAC 2002 on CosMACE and DFT surfaces. Both components are outside the training data. The metric is the mean absolute difference in $\ln \gamma$ over both components and all compositions, including the two pure-component values, which are zero by construction. Rotation noise was measured on 1,000 pairs drawn among 100 random molecules of the set, each in ten random orientations with its cavity rebuilt, against the original orientation.

**Result.** In every group of mixtures CosMACE differs from DFT surfaces by less than the rotation noise (Supplementary Table 13). Over the 1,000 Tsai mixtures the difference is 0.0060, and rotating the molecules changes $\ln \gamma$ by 0.0076. Polar mixtures, in which a component has $|\ln \gamma\infty|$ of at least 2 under DFT, and mixtures with water have both larger differences and larger rotation noise. The mean is carried by a tail, with 46% of the sum in the top 10% of the pairs. At infinite dilution the mean difference is 0.020, and the largest is 1.09, for a solute of 12 atoms with RMSE 0.069 V. Size does not explain the tail; the mean per pair is 0.0074, 0.0054 and 0.0051 when the larger component has fewer than 30, 30–49 and at least 50 atoms.

**Supplementary Table 13 | Difference from DFT surfaces in binary mixtures.** Mean absolute difference in $\ln \gamma$, with COSMO-SAC 2002. Liquid–liquid columns: number of mixtures with a gap on at least one surface, number in which the surfaces disagree, and mean difference in coexisting composition where both find a gap.

| Mixtures | n | CosMACE | Rotation noise | 7% models (three seeds) | Gap | Disagree | Mean abs. $\Delta x$ |
| --- | --- | --- | --- | --- | --- | --- | --- |
| Tsai set | 1,000 | 0.0060 | 0.0076 | 0.0157, 0.0141, 0.0154 | 120 | 1 | 0.0047 |
| Tsai set, polar | 251 | 0.0108 | 0.0134 | 0.0317, 0.0263, 0.0305 | | | |
| Water + Tsai molecule | 300 | 0.0084 | 0.0157 | 0.194, 0.221, 0.115 | 282 | 0 | 0.0013 |

Water is in the training data of CosMACE and not of the 7% models. With water’s DFT surface and CosMACE only for the other molecule, the difference is 0.0077. The gaps tested are mostly wide (median width 0.85 in $x_1$), so these numbers say little about near-critical mixtures.

**At route structures.** All numbers above use the source structures of each set, whereas the route test of Supplementary Note 8 found twice the error in the potential at MACE-OMol structures. All 1,128 binary pairs of its 48 molecules below 50 atoms give a mean of 0.0117 (95% interval over molecules 0.0088–0.0152), 2.0 times the value for the Tsai set. Rotating these molecules into ten random orientations changes $\ln \gamma$ in the same pairs by 0.0114, so the difference from DFT surfaces is 1.03 times the rotation noise (95% interval over molecules 0.81–1.27). At infinite dilution the mean difference is 0.036, against 0.020 for the Tsai set, and the two surfaces disagree on a gap in 5 of 78 cases, against 1 of 120, with a mean difference in coexisting compositions of 0.0078. Rotation alone changes the gap status in 2.3 pairs per rotation on average (range 1–5), and three of the five pairs on which the surfaces disagree are among those whose status changes under rotation. Without the molecule that contributes most, the mean is 0.0109.

**The 7% models.** On the VLE set, with the weights of the fit, the difference from DFT surfaces is 0.0153, 0.0164 and 0.0113, of which water contributes about half or more: 0.147, 0.168 and 0.098 for the 24 systems with water (6.7% of the weight) and 0.0059, 0.0055 and 0.0052 for the others. Water’s own $\sigma$-profile differs from DFT by 18–24% in these models, against 1% in CosMACE.

**Against experiment.** On compounds they have not seen, the 7% models agree with experiment about as well as DFT surfaces on the VLE set and have slightly larger errors on the liquid–liquid set (Supplementary Table 8). The liquid–liquid test uses the 243 systems of the Chang 2018 set in which neither compound shares its first InChIKey block with the 7% training data. On the VLE set, the per-system difference in AARD-P from DFT surfaces (Hodges–Lehmann estimate) is at most 0.05 percentage points for every seed, with every interval within 0.08 of zero. On the liquid–liquid set, the per-system difference in the RMS error in mole fraction is +0.0028 and +0.0030 for seeds 5 and 6, whose intervals just exclude zero, and 0.0000 for seed 7. Seed 6 loses gaps at 236 experimental temperatures while gaining them at 15. Per-system differences that do not cancel are larger, with a root-mean-square pressure difference from DFT of 6–9% at the 95th percentile, against 0.7% for CosMACE. Removing the compound whose conjugate ion is in the 7% training data changes nothing.

**Supplementary Table 8 | The 7% models against experiment.** Differences from DFT surfaces with 95% bootstrap intervals over systems: the Hodges–Lehmann estimate of the per-system difference, for AARD-P and for the liquid–liquid error. Gap found, fraction of measured points with a predicted gap. The row of CosMACE is in-sample and only for context.

| Surfaces | Median AARD-P (%), VLE set | Δ from DFT | RMS in $x$, median | Δ from DFT | Gap found |
|---|---|---|---|---|---|
| DFT | 4.639 | | 0.1298 | | 0.739 |
| Seed 5 | 4.659 | −0.0139 [−0.0490, +0.0085] | 0.1407 | +0.0028 [+0.00004, +0.0073] | 0.713 |
| Seed 6 | 4.615 | +0.0480 [+0.0191, +0.0791] | 0.1444 | +0.0030 [+0.0002, +0.0096] | 0.705 |
| Seed 7 | 4.570 | −0.0410 [−0.0744, −0.0117] | 0.1408 | 0.0000 [−0.0003, +0.0010] | 0.725 |
| CosMACE (in training) | 4.708 | +0.0105 [−0.0002, +0.0219] | 0.1279 | 0.0000 [−0.000002, +0.0004] | 0.736 |

## Supplementary Note 8: The route on a sample outside our data

**Design.** All held-out sets of Fig. 3 were used to evaluate model candidates, and all use the geometry given by their source. The population of this test is the 7,618 molecules of the 8,984 of Fig. 6 whose first InChIKey block occurs in no entry of our data, in training, validation or test. Sampling used the seed 20261106, uniform within size strata: 24 of 3,007 below 30 atoms, 24 of 3,475 at 30–49, 16 of 850 at 50–69, 20 of 218 at 70–99 and 20 of 68 at 100 or more. One structure per molecule was used, the conformer of lowest MACE-OMol energy, relaxed with MACE-OMol. No structure was replaced afterwards, and none of the 104 has the bonding graph of a training molecule or of a component of a multi-component training entry. The reference is the protocol of Supplementary Note 9 without stability analysis.

**Supplementary Table 14 | CosMACE against DFT along the route.** Medians, with the rotation noise of the panel, measured with CosMACE over four random orientations, and root-mean-square difference in $\log K_{ow}$ at one structure in both phases.

| Atoms | n | RMSE (V) | L1 (%) | panel per 200 $Å^2$ | noise | $\Delta \log K_{ow}$ |
|---|---|---|---|---|---|---|
| below 30 | 24 of 24 | 0.0145 | 2.1 | 0.0177 | 0.0285 | 0.026 [0.017, 0.035] |
| 30–49 | 24 of 24 | 0.0109 | 1.3 | 0.0155 | 0.0194 | 0.039 [0.027, 0.051] |
| 50–69 | 16 of 16 | 0.0149 | 1.4 | 0.0146 | 0.0138 | 0.031 [0.017, 0.043] |
| 70–99 | 20 of 20 | 0.0147 | 1.2 | 0.0112 | 0.0124 | 0.043 [0.030, 0.055] |
| 100 or more | 20 of 20 | 0.0227 | 1.4 | 0.0102 | 0.0087 | 0.067 [0.034, 0.102] |
| below 70, all | 64 of 64 | 0.0140 | 1.5 | 0.0161 | 0.0178 | 0.033 [0.026, 0.039] |
| 70 or more, all | 40 of 40 | 0.0182 | 1.3 | 0.0102 | 0.0103 | 0.056 [0.036, 0.079] |
| all | 104 of 104 | 0.0150 | 1.4 | 0.0142 | 0.0150 | 0.043 [0.033, 0.056] |

Below 70 atoms, the median RMSE of 0.0140 V (Supplementary Table 14) is 2.10 [1.74, 2.31] times that of the Tsai set, so the error along the route is higher. The slope of log RMSE on log atoms over all 104 is 0.35 [0.21, 0.49]; without the 20 at 100 atoms or more it is 0.24 [0.07, 0.43]. Against the quantum-chemical levels on the 64 molecules, CosMACE is closer by 3.3–6.4 times in RMSE and 6.4–26 times on the panel, with no interval reaching 1. At 70–99 atoms the factors are 2.3–5.1 and 6.0–37. Fixed charges are further away by 31–99 times on the panel at 50–69 atoms and by 51–134 times at 100 atoms or more. RDKit’s

MMFF94 charges of three neutral porphyrins, one of 82 atoms and two of 126, sum to −2, so MMFF94 has 19 molecules at 70–99 atoms and 18 at 100 or more.

Whether DFT shares the bias of Fig. 6 is seen from the mean paired signed difference in log $K_{ow}$, compared with the bias of the stratum. Below 70 atoms, the difference is +0.006 [−0.002, +0.014], and the bias of the reference surface is +0.99 with SG and +0.53 with dSG, so the bias is shared. At 70 atoms or more, the difference is +0.019 [+0.004, +0.036] against +5.67 and +2.23, so the bias is shared there as well. With SG at the one structure, the bias of the reference surface rises from +0.10 below 30 atoms and +0.90 at 30–49 to +2.46 at 50–69, +3.73 at 70–99 and +7.62 at 100 or more, and CosMACE lies within 0.03 of it in each stratum. Against experiment at the one structure, the RMSE in log $K_{ow}$ with SG is the same on DFT and CosMACE surfaces within 0.03 in every stratum, rising from 0.709 and 0.712 below 30 atoms to 8.326 and 8.352 at 100 or more.

**Cheaper levels at 100 atoms or more.** The factors of the cheaper DFT levels above come from molecules below 100 atoms. BP86/def2-SVP, BP86/def2-TZVP and $r^2$SCAN-3c were therefore run, at the same structures and cavities as the reference, on three populations not picked by hand: the 20 route molecules of 100–232 atoms; 20 cyclic hexapeptides of 104 atoms, with 60 conformers resampled by peptide, none of them in the training data; and the 14 neutral molecules of the Tsai test set at 100–176 atoms, at their source structures, which are BP86 minima. In all three populations CosMACE is closer to the reference than each cheaper level, with the 95% interval of every ratio below 1 (Supplementary Table 15).

**Supplementary Table 15 | CosMACE against cheaper levels at 100 atoms or more.** Geometric mean of the ratio CosMACE / level, with 95% bootstrap interval; below 1 means CosMACE is closer to ωB97M-V/def2-TZVP. Panel per 200 $Å^2$.

| Molecules | Level | RMSE | L1 | Panel |
| --- | --- | --- | --- | --- |
| Route, 100–232 atoms (20) | BP86/def2-SVP | 0.264 [0.216, 0.328] | 0.087 [0.077, 0.098] | 0.027 [0.018, 0.038] |
| | BP86/def2-TZVP | 0.534 [0.416, 0.666] | 0.325 [0.275, 0.386] | 0.083 [0.056, 0.118] |
| | $r^2$SCAN-3c | 0.431 [0.346, 0.531] | 0.291 [0.249, 0.340] | 0.178 [0.112, 0.265] |
| Cyclic hexapeptides, 104 atoms (20) | BP86/def2-SVP | 0.227 [0.216, 0.238] | 0.066 [0.063, 0.068] | 0.020 [0.018, 0.024] |
| | BP86/def2-TZVP | 0.719 [0.690, 0.747] | 0.355 [0.343, 0.368] | 0.069 [0.059, 0.080] |
| | $r^2$SCAN-3c | 0.364 [0.344, 0.384] | 0.279 [0.266, 0.294] | 0.128 [0.111, 0.148] |
| Tsai test, 100–176 atoms (14) | BP86/def2-SVP | 0.055 [0.039, 0.077] | 0.011 [0.009, 0.014] | 0.008 [0.005, 0.012] |
| | BP86/def2-TZVP | 0.281 [0.214, 0.381] | 0.219 [0.179, 0.276] | 0.180 [0.079, 0.403] |
| | $r^2$SCAN-3c | 0.122 [0.088, 0.165] | 0.042 [0.033, 0.054] | 0.033 [0.020, 0.058] |

The factors are similar on the route and in the peptides but differ on the Tsai molecules, so they do not carry over to every population. At 100–149 atoms the median RMSE of CosMACE is 0.020 V on the route (n = 17), 0.017 V on the peptide conformers (n = 60) and 0.0037 V on the Tsai molecules (n = 13). The Tsai molecules are nearly hydrocarbons, with a median of 5% heteroatoms among heavy atoms, against 20–31% on the route and 25% in the peptides; their large factors do not apply to polar molecules at relaxed structures. On the route at 100 atoms or more, the panel of CosMACE is 0.0102, above the rotation noise of 0.0087 but well below the panels of the cheaper levels.

Trp-cage (303 atoms), PEG57 (402) and villin (580) are hand-picked and are not pooled. Villin at a charge of +6, with a BP86 surface, served in choosing the released model (Supplementary Note 4). Their RMSE is 0.028, 0.030 and 0.043 V, 4–6 times the median of the Tsai set. Their σ-profiles differ from DFT by 0.8%, 1.6% and 0.8%, and replacing the DFT surface by the CosMACE surface moves ln $\gamma\infty$ in water by 0.15, 1.69 and 0.32 and log $K_{\mathrm{ow}}$ by 0.05, 0.63 and 0.12. All their ratios are below 1 except the panel of PEG57 against $r^2$SCAN-3c (1.64) and the RMSE of villin against BP86/def2-TZVP (1.23).

**Fixed charges for the proteins of Fig. 1e.** The fixed charges are those of CHARMM36[8] for the protonation state of each structure, with the cavity and charge solve of CosMACE. On villin, the σ-profile differs from DFT by 0.8% with CosMACE and by 21.7% with the fixed charges. The fixed charges differ from CosMACE by 21.7% on villin and 20.6% on transferrin, and in the same way: the main peak is higher and lies at −0.001 instead of −0.002 e $Å^{-2}$, and the maximum at +0.015 e $Å^{-2}$ is missing, with more area near +0.011 e $Å^{-2}$ instead. Villin has one ion pair and transferrin 171 charged side chains, so this comparison does not test the ends of the transferrin profile (below −0.0165 and above +0.0175 e $Å^{-2}$, 4.9% of its area).

**Charged species.** The population above excludes ionizable molecules, so a separate sample tests the charged part of the route. We drew 12 of the 86 ion entries and 8 of the 28 zwitterion entries of Fig. 3 at or below 60 atoms, one conformer per species, with the seed 20261106, relaxed them with MACE-OMol in the gas phase at the total charge of the entry (LBFGS, 0.05 eV $Å^{-1}$, all 20 converged), and computed DFT at the relaxed structures. The bond graph changed in none of the 12 ions and in 4 of the 8 zwitterions, each by one proton transfer between N or S and O, and no heavy-atom bond changed. These four DFT surfaces move strongly (σ-profile L1 45–65%), so a relaxation in the gas phase turns these species into other molecules. CosMACE keeps following DFT at the structures it is given (Supplementary Table 16).

**Supplementary Table 16 | Charged species before and after gas-phase relaxation.** Medians. CosMACE against DFT at the same structure, at the source and the relaxed structure. Panel per 200 $Å^2$, with the nine polar liquids of Fig. 3c for ions. DFT moved: DFT at the relaxed structure against DFT at the source structure, each with its own area and volume.

| Group | n | RMSE source (V) | relaxed | L1 source (%) | relaxed | panel source | relaxed | DFT moved, L1 (%) | DFT moved, panel |
|---|---|---|---|---|---|---|---|---|---|
| Ions | 12 | 0.0075 | 0.0075 | 1.1 | 1.0 | 0.027 | 0.027 | 3.1 | 0.18 |
| Zwitterions | 8 | 0.0218 | 0.0227 | 2.6 | 2.4 | 0.083 | 0.049 | 30 | 5.2 |
| Zwitterions, graph unchanged | 4 | 0.0258 | 0.0254 | 3.1 | 2.8 | 0.055 | 0.049 | 6.2 | 0.27 |
| Zwitterions, proton transferred | 4 | 0.0142 | 0.0162 | 2.5 | 2.4 | 0.106 | 0.049 | 48 | 14.6 |

## Supplementary Note 9: Reference protocol

**Settings.** ORCA 6.1.1 single points with the def2/J auxiliary basis and RIJCOSX, TightSCF convergence and DefGrid3 integration grids; C-PCM with $\varepsilon = 10^6$ (the conductor limit) on ORCA’s default Gaussian van der Waals cavity with five points per $Å^2$ (1.5 for 180 surfaces of highly charged ions) and the radii of Supplementary Table 2; restricted closed-shell wavefunctions. The BP86 surfaces of highly charged ions (Supplementary Note 4) use RI-J with ORCA’s default SCF convergence and integration grid. Each atom uses the Lebedev grid of $N$ = 50, 110, 194, 302, 434 or 590 points nearest to five points per $Å^2$ of its sphere, with $\zeta_N$ = 4.893, 4.901, 4.903, 4.905, 4.906 and 4.905 in atomic units (Methods).

**Level of theory and basis set.** Single points use ωB97M-V/def2-TZVP, the functional of the OMol25 data set on which MACE-OMol was trained, without diffuse functions. The BP86 surfaces of highly charged ions are the exception (Supplementary Note 4). A conductor model assumes that the electron density lies inside the cavity; diffuse functions place density beyond the cavity boundary, which COSMO treats as outlying charge and which distorts σ. Removing them lowered the COSMO-SAC 2002 fit objective on the VLE set from 0.01544 to 0.01360 (refitted in the same way on ADF DFT surfaces: 0.01337). Self-consistent instead of post-SCF VV10 changed the objective by −0.3%, and doubling the surface point density from 5 to 10 $Å^{-2}$ by −0.9%, so both were left at their defaults.

**Cavity radii.** Replacing scaled Bondi radii by the COSMO-RS radii of Klamt[9] was tested by five-fold cross-validation of the 2002 fit, with folds formed by compound pairs and stratified by hydrogen-bonding class and with both parameters refitted in every fold. The out-of-fold mean absolute error in ln γ was 0.106 with Klamt radii, 0.117 with ADF DFT surfaces and 0.118 with the Bondi radii; the Klamt radii were best in all five folds, and the fitted parameters varied little between folds ($a_{\text{eff}}$ 5.81–6.06 $Å^2$, $a_{\text{hb}}$ 18.7–19.6 $Å^2$). The final table adds the boron radius of the same set (2.048 Å) and the rule-3 elements of Supplementary Table 2.

**Reproducibility.** The same inputs on two computers (20 molecules of 2–33 atoms) gave identical segment counts, total energies within $4.6 \times 10^{-9}$ Eh and potentials within $5 \times 10^{-9}$ a.u.

**Geometries of the compounds of the VLE set.** Their geometries are MACE-OMol minima. Reoptimized at the OMol25 level of DFT (ωB97M-V/def2-TZVPD, tight convergence), all 121 converged within a few cycles with a median maximum atomic displacement of 0.0006 Å (largest 0.041 Å, along flat torsions) and energy changes below 0.01 kcal $mol^{-1}$, so MACE-OMol minima are DFT minima for this set.

**Geometries of the compounds of the liquid–liquid test.** Their surfaces were computed at MACE-OMol minima, relaxed from ωB97M-V/def2-TZVPD minima (LBFGS, maximum force $10^{-3}$ eV $Å^{-1}$). The relaxation moved these 221 structures very little: the largest atomic displacement per molecule has a median of 0.0003 Å, no bond changed, and the median energy change is below 0.001 kcal $mol^{-1}$. The one large move is cyclooctane, 0.42 Å along its ring torsions, with an energy change of −0.07 kcal $mol^{-1}$. The parameters of COSMO-SAC 2010 and DHB(VSEPR) were fitted to the DFT surfaces of these compounds at the ωB97M-V/def2-TZVPD minima and were not refitted. At the MACE-OMol minima of both sets, the four COSMO-SAC models give nearly the same errors on CosMACE as on DFT surfaces (Supplementary Table 1).

**Original data of Fig. 4.** The vapor–liquid examples come from the VLE set[10], with the original data of Griswold and Wong (**a**)[11], Triday and Veas (**b**)[12], Dohnal et al. (**c**)[13], and Werner and Schuberth (**d**)[14]. The liquid–liquid examples (**e–h**) come from the Chang 2018 set[15], with data from the DECHEMA collection[16].

**Supplementary Table 1 | CosMACE surfaces in four COSMO-SAC models.** The parameters of every model were fitted to ORCA DFT surfaces and are used unchanged with CosMACE surfaces. VLE set: median over systems of the average absolute relative deviation in pressure (AARD-P; 358 systems) and of the mean absolute error in $\ln \gamma$ (360 systems, 62,110 values). LLE: Chang 2018 set; median over systems of the per-system root-mean-square deviation of the calculated from the experimental mole fraction over all measured points (Methods; 189 type II + III and 70 type I systems); gap found, mean per-system fraction of data points with a predicted gap; same gap status, fraction of flash calculations in which both surfaces agree on whether a gap exists. All tests are in-sample (main text).

| test | quantity | surface | 2002 | 2010 | DHB(VSEPR) | COSMO-tSAC |
|---|---|---|---|---|---|---|
| VLE set | AARD-P (%) | DFT | 4.64 | 3.52 | 4.04 | 2.85 |
| | | CosMACE | 4.71 | 3.60 | 4.06 | 2.84 |
| | $\ln \gamma$ MAE | DFT | 0.083 | 0.069 | 0.073 | 0.055 |
| | | CosMACE | 0.084 | 0.069 | 0.073 | 0.056 |
| LLE, type II + III (189) | RMS in x, median | DFT | 0.0658 | 0.0719 | 0.0798 | 0.0774 |
| | | CosMACE | 0.0707 | 0.0682 | 0.0769 | 0.0787 |
| | gap found | DFT | 0.804 | 0.884 | 0.852 | 0.880 |
| | | CosMACE | 0.802 | 0.883 | 0.853 | 0.882 |
| | same gap status | | 0.994 | 0.995 | 0.995 | 0.994 |
| LLE, type I (70) | RMS in x, median | DFT | 0.2107 | 0.1701 | 0.1701 | 0.1952 |
| | | CosMACE | 0.2204 | 0.1766 | 0.1766 | 0.2068 |
| | gap found | DFT | 0.597 | 0.592 | 0.592 | 0.740 |
| | | CosMACE | 0.592 | 0.592 | 0.592 | 0.745 |
| | same gap status | | 0.977 | 0.980 | 0.980 | 0.986 |

**Supplementary Table 2 | Cavity radii (Å).** Rule 1: cation radius, Shannon six-coordinate ionic radius[17] + 0.8 Å. Rule 2: COSMO-RS radius of Klamt and co-workers[9]. Rule 3: 1.17 × the consistent van der Waals radius of Mantina et al.[18]. Transition metals, lanthanides, Po, Rn and the seventh period are not covered.

| rule | element: radius |
|---|---|
| 1 | Li 1.56, Be 1.25, Na 1.82, Mg 1.52, Al 1.34, K 2.18, Ca 1.80, Rb 2.32, Sr 1.98, Cs 2.47, Ba 2.15 |
| 2 | H 1.30, B 2.048, C 2.00, N 1.83, O 1.72, F 1.72, Si 2.48, P 2.13, S 2.16, Cl 2.05, Br 2.16, I 2.32 |
| 3 | Ga 2.19, Ge 2.47, As 2.16, Se 2.22, In 2.26, Sn 2.54, Sb 2.41, Te 2.41, Tl 2.29, Pb 2.36, Bi 2.42, At 2.36, He 1.64, Ne 1.80, Ar 2.20, Kr 2.36, Xe 2.53 |

## Supplementary Note 10: Applications

**Ionic liquids.** From the compilation of Brouwer et al.[19] we use 30,936 de-duplicated values of $\ln \gamma\infty$, of 134 organic solutes in 127 ionic liquids from 251 sources, leaving out ions our mapping lacks and the 11 liquids of chloride and bromide, single-atom ions that CosMACE does not predict. Each ionic liquid is one electroneutral component whose $\sigma$-profile and area are the sums over its ions. We compare two calculations that differ only in the surfaces of the ions, CosMACE or DFT; the solutes have CosMACE surfaces in both. Mean $|\Delta \ln \gamma\infty|$ between the two is 0.0050, 0.0036 and 0.0042 with COSMO-SAC 2002, COSMO-SAC 2010 and COSMO-SAC DHB(VSEPR), with 95% intervals over ionic liquids of 0.0044–0.0057, 0.0031–0.0041 and 0.0037–0.0048. Three ions are outside the training data, tetrabutylphosphonium, 1-hexyl-1-methylpyrrolidinium and 4,5-dicyano-2-(trifluoromethyl)imidazolide; in the four liquids (928 values) that contain one of them, the mean $|\Delta \ln \gamma\infty|$ with COSMO-SAC 2002 is 0.0023. Against experiment, the two give an RMSE of 0.865 and 0.865 with COSMO-SAC 2002, 0.914 and 0.914 with COSMO-SAC 2010, and 0.933 and 0.932 with DHB(VSEPR), with $\ln \gamma\infty$ too low by about 0.5 on average. These parameters were fitted to neutral molecules only. In the 1,878 values of the eight ionic liquids that contain thiocyanate (six liquids), tetrabutylphosphonium or 1-hexyl-1-methylpyrrolidinium, the mean $|\Delta \ln \gamma\infty|$ is 0.005 with each model and the RMSE with COSMO-SAC 2002 is 0.813 with either surface. Thiocyanate has a $\sigma$-profile difference of 6.6% (L1) and a per-liquid mean $|\Delta \ln \gamma\infty|$ of 0.002–0.019; the two cations differ by 0.5% and 0.7%. Water in ionic liquids is the largest failure of COSMO-SAC 2010 and DHB(VSEPR), with RMSEs of 2.0 and 1.9.

**Tautomers.** From the NCI Tautomer Database[20] we scored 305 tautomers in 159 solvent series, 297 of them absent from the training data. One structure per species was chosen by its energy in a conductor, and CosMACE and DFT surfaces were computed at that structure. CosMACE and DFT surfaces give the same solvent shifts of $\ln K_{\mathrm{T}}$: the RMS difference is 0.113, 0.086 and 0.107 for COSMO-SAC 2002, 2010 and DHB(VSEPR), against experimental shifts of RMS 1.41, with the same sign on more than 98.5% of the weight. Agreement with experiment is partial, and DFT surfaces show the same limit. The sign agrees on 81–84% of the pairs and the rank correlation is 0.58–0.64, but for no model is the RMSE clearly below the 1.41 of a zero-shift null (1.32 at best, for COSMO-SAC 2010). Computed shifts are too large; the best single scale factor is 0.47–0.57 with either surface. We therefore report this set as a test of fidelity and not as an application.

**Cyclic peptides, one conformer at a time.** The 20 peptides of Fig. 6 are N-methylated cyclic hexapeptides of one series in CycPeptMPDB[21], all of 104 atoms. They are evenly spaced in the rank of measured permeability. For each we took three conformers from a pool of 40: the lowest in gas-phase energy, and the most polar and the least polar within 5 kcal $mol^{-1}$ of it, or the next lowest in gas-phase energy where that window holds fewer than three (five of the 60, up to 8.0 kcal $mol^{-1}$). DFT surfaces of these 60 conformers give the reference. The median $\sigma$-profile difference is 1.3%. The free energy of transfer from water to cyclohexane has an RMSE of 0.090 kcal $mol^{-1}$ against DFT surfaces, with a bias of +0.006 kcal $mol^{-1}$. On DFT surfaces, the free energies of transfer of two conformers of one peptide differ by a median of 2.25 kcal $mol^{-1}$ (60 pairs). The differences between conformers of one peptide agree to 0.140 kcal $mol^{-1}$ RMS in the free energy of transfer and to 0.20 kcal $mol^{-1}$ RMS in the dielectric energy.

**Conformer populations in water and in octanol.** For the 233 cyclic peptides of the log D test (Methods), equation (22) gives the population of each conformer in water and in water-saturated octanol (Supplementary Fig. 2). The population-weighted polar area, the part of the surface with $|\sigma| > 0.0084$ e $Å^{-2}$, is larger in water for 224 of the 233 peptides, by a median of 1.18 $Å^2$, and 56 peptides have a different most populated conformer in the two solvents. The peptide of Supplementary Fig. 2a was chosen as a clear case, not a typical one. These populations come from CosMACE surfaces alone and are compared neither with DFT for the whole ensembles nor with experiment. The quantities that set them, the differences between conformers in dielectric energy and in free energy of transfer, agree with DFT surfaces to 0.20 and 0.140 kcal $mol^{-1}$ RMS on the 60 conformers of the previous paragraph.

**Conformer ensembles against experiment.** None of the following tests shows that conformer-resolved surfaces improve a prediction against experiment.

- Permeability of stereoisomeric cyclic peptides in the parallel artificial membrane permeability assay (PAMPA), within groups: combined Spearman $\rho = +0.06$ (95% interval −0.14 to +0.26), which includes zero.
- log D within 19 groups of stereoisomers: $\rho = +0.43$, but a baseline of GFN2-xTB with ALPB solvation gives +0.23 and the difference, +0.20, has an interval from −0.01 to +0.40.
- Vibrational free energies in the conformer weights: no detectable effect.
- Eight diastereomers against explicit-solvent multicanonical simulations[22]: for log D between decadiene and water, $R^2$ 0.439 with CosMACE against 0.765 with the simulations, which is uninformative at this sample size.
- Solubilities of 18 plastic additives, with an earlier CosMACE model: the lowest-free-energy conformer against the Boltzmann ensemble, RMSE difference −0.020 $\log_{10} x$ (95% interval −0.070 to +0.011), so the ensemble is not better.

On FlexiSol[23], a Boltzmann average over 8,512 conformers gives an RMSE of 2.061 against 2.067 for the conformer of lowest free energy. We read these results as limits of the conformer weights and of the thermodynamic model, not of the surface: CosMACE follows the DFT surfaces conformer by conformer (Fig. 6c), although DFT surfaces were not run on these ensembles.

## Supplementary Note 11: The size dependence of the error in log $K_{ow}$

**Compositions of the phases.** At 298.15 K, the octanol phase saturated with water has a water mole fraction of 0.274 and a molar volume of 120.0 $cm^3\ mol^{-1}$, both from one study[24]. For toluene, benzene and chloroform, the water mole fractions are 0.00280, 0.00309 and 0.00574, from critical evaluations[25,26], and the molar volumes of 106.6, 89.2 and 80.4 $cm^3\ mol^{-1}$ follow from these compositions and from densities measured at or near saturation[27–29]. The water phase is taken as pure water. 1,9-Decadiene is taken as pure, because we found no measurement of its mutual solubility with water.

In log $K_{ow}$ against experiment, the error grows with molecular size for every combinatorial term and for Crippen[30], which uses no surface (Supplementary Table 17).

**Supplementary Table 17 | log $K_{ow}$ of the SangsterLogP molecules against experiment.** RMSE, with the mean error in parentheses. CosMACE-SAC with COSMO-SAC 2002; Crippen, the atom-contribution method of RDKit, which uses no surface.

| Atoms | n | SG | FH | dSG | Crippen |
| --- | --- | --- | --- | --- | --- |
| all | 8,984 | 1.50 (+0.77) | 1.11 (−0.44) | 1.05 (+0.33) | 1.03 (+0.21) |
| below 30 | 4,181 | 0.66 (+0.18) | 0.91 (−0.56) | 0.65 (+0.05) | 0.64 (+0.05) |
| 70 or more | 291 | 4.97 (+4.25) | 2.29 (+0.91) | 2.41 (+1.45) | 2.37 (+1.26) |
| 100 or more | 68 | 7.41 (+6.91) | 3.34 (+2.42) | 3.30 (+2.40) | 2.94 (+1.97) |

The difference between dSG and Crippen over all molecules is +0.013 [−0.009, +0.036]. The labels of SangsterLogP below 700 Da were cleaned against a machine-learning consensus[31] and may overlap the data behind Crippen’s parameters. On the 249 octanol/water points of FlexiSol, where dSG is in-sample, the RMSE is 2.03 for SG, 1.72 for FH, 1.34 for dSG, 1.51 for COSMO-RS and 1.12 for Crippen (dSG − Crippen +0.221 [0.006, 0.427]). In 10-fold cross-validation over the 294 partition ratios of FlexiSol, where the parameter of dSG is fitted on nine tenths of the points and tested on the remaining tenth, the mean absolute error over all points is 1.10, as in-sample, and the RMSE is 1.51 over all points and 2.02 at 70 atoms or more. FlexiSol has only 30 points at 70 atoms or more, and the 95% bootstrap interval of $c$ in dSG is 11.7–14.6. On these 30 points, with SG, the RMSE against experiment is 4.47 with CosMACE surfaces and 4.42 with DFT surfaces. For the 233 cyclic peptides, the RMSE in log D is 5.50 for SG, 1.66 for dSG, 1.37 for FH, 1.63 for Crippen and 1.26 for a constant predictor (dSG − constant +0.401 [0.269, 0.544]); the Pearson and Spearman correlations are 0.78 and 0.77 for SG, 0.67 and 0.65 for dSG, and 0.88 and 0.87 for Crippen.

**Other methods.** On FlexiSol, the mean error of openCOSMO-RS[32] rises from +0.31 below 30 atoms (54 points) to +5.71 at 70 atoms or more (28 points), and that of COSMO-RS (COSMOtherm) from +0.24 to +1.60 (30 points), computed from FlexiSol’s per-point result files[33].

**Explanations we could test.** Conformers: rules for choosing or weighting them give biases of +6.74 to +7.13 at 100 atoms or more, and even the best conformer per molecule, chosen with knowledge of the experiment, leaves SG at +5.74 (+3.48 at 70 atoms or more, against +4.25). The octanol phase: with pure octanol instead of the water-saturated phase (molar volume 158.4 $cm^3$ $mol^{-1}$) the SG bias at 100 atoms or more is +6.47 instead of +6.91. The dielectric energy: moving its weight from 0 to 1 changes the bias at 70 atoms or more from +4.49 to +4.17. The cavity: it has more area than the solvent-excluded surface of the same structure, 2.7% more below 30 atoms, 13% at 70 atoms or more and 16% at 100 atoms or more. Estimates from the geometry alone, which recompute the combinatorial term with solvent-excluded areas or credit the cavity with all the error that goes with the extra area, put the SG bias at 100 atoms or more between +3.7 and +8.5, against +6.91, and at 70 atoms or more between +2.2 and +5.3, against +4.27 for the same structures. The crevice area therefore does not explain the bias, although it may contribute. Measurement limits: the experimental values level off at a mean of 2.2–3.2 from about 50 atoms upward whereas the predictions keep rising, which could reflect saturation in the shake-flask experiment[34,35]. Two filters on the experimental value do not reduce the bias, although filters on the response are weak by construction. A filter on the Crippen estimate (at most 4, below 4.5 or at most 5) leaves 84–88% of the SG bias and 71–76% of the dSG bias at 70 atoms or more. Crippen, FH and dSG share a bias of about +2 at 100 atoms or more, which we cannot explain.

**Why the error is not assigned to the combinatorial term.** Within size bins from 30 atoms up, the second bracket of equation (14) adds at most 0.02 to the variance of the error explained by area and polar area (0.05 below 30 atoms), because it correlates with area (Pearson r 0.976 pooled, 0.65–0.94 within bins). With free coefficients, its coefficient is 0.99 pooled and 0.82 at 70 atoms or more, while that of the non-polar residual falls to 0.42–0.65, so the data cannot separate them. In oligomer solutions in solvents without O or N, at an area ratio of at least 6, SG beats FH (SG − FH −0.065 [−0.115, −0.014]; bias −0.089). A refit of the residual parameters to half of the SangsterLogP molecules does not compete with dSG on the other half (+1.011 [0.813, 1.205] at 70 atoms or more), so it neither licenses nor rules out attribution. By phase on FlexiSol, the error in the solvation free energy grows by 1.30 [0.88, 1.70] kcal $mol^{-1}$ per 10 atoms in water and −0.14 in octanol, but these are different mole-cules: on the 38 shared by both phases the difference is +0.32 [−0.24, +0.85]. In hexadecane (24 points), where the second bracket of equation (14) is negligible, it grows by 2.09 [0.66, 3.36]. We conclude that the error is carried by a term proportional to area and cannot be assigned to the combinatorial or the residual part.

**Other one-parameter forms.** Fitted on FlexiSol and scored unchanged on SangsterLogP, the following alternatives all lose to dSG: SG with a modified reference area +0.044 [0.029, 0.061], SG with a water-phase area term +0.063 [0.044, 0.084], a power of the FH volume fraction +0.061, and FH with an offset +0.130. The forms of Kikic[36] and of Weidlich and Gmehling[37] are far worse here. Two forms chosen after seeing these results do at least as well: SG plus a term in the square of the area in water gives 0.980 against 1.047 for dSG, a lead that stays when both parameters are refitted in FlexiSol bootstrap draws ([−0.086, −0.042]), and a cubic term ties. Scaling the residual in both phases by 0.860 gives 1.080. Below about 70 atoms, dSG is numerically a cubic area term in water. We therefore do not read the form of dSG as physical.

**Form and parameter of dSG.** In SG, $\sum_i x_i q_i B_i = \sum_i x_i q_i \ln y_i$ (equation (16)), but once $q_i$ is weighted these are different models: weighting $\ln y_i$ instead of $B_i$ also satisfies Gibbs–Duhem, yet adds an undamped term from the solvent that makes large solutes worse. Replacing $q_i$ by $q_i'$ in equation (14), without $D$ and $E$ of equation (17), is correct only at infinite dilution in a pure solvent. Other data do not give the value of $c$. Solvent activities of 38 oligomers in 13 solvents (2,206 points; one conformation each), with or without the VLE set, drive $c$ to the FH limit, because of the aqueous solutions; the 297 points in solvents without oxygen or nitrogen drive it to the SG limit; and the VLE set alone gives 2.47. The value that would fit best in-sample is near 8.7 for SangsterLogP (RMSE 0.98 against 1.05) and 6.9 for the cyclic peptides (1.19 against 1.66).

**Effect on the other results.** With COSMO-SAC 2002, dSG leaves the liquid–liquid error and the median pressure error on the VLE set essentially unchanged, changes the predicted miscibility gap at two of the 2,631 experimental temperatures of the type II and III systems, and ln $\gamma\infty$ in ionic liquids barely moves, whereas with FH the gap disappears at 336 of 2,631 experimental temperatures in the 189 type II and III systems and at 15 of 922 in the 70 type I systems. For the 233 cyclic peptides, the correlation with log D falls from 0.78 to 0.67 with dSG. For the 60 conformers of the 20 cyclic peptides in Fig. 6c, dSG raises the free energy of transfer from water to cyclohexane by 4.94 kcal $mol^{-1}$ on average (range 4.70–5.25), by the same amount on CosMACE and DFT surfaces, and changes the order of the three conformers in one of the 20 peptides on CosMACE surfaces and in none on DFT surfaces, where the two conformers that change places differ by 0.012 kcal $mol^{-1}$ with dSG and by 0.234 with SG. At 100 atoms or more, the second bracket of equation (14) raises log $\gamma\infty$ by 4.9 in water and 0.65 in the octanol phase.

## Supplementary Note 12: Checks of the σ chain against ORCA

For the 121 compounds of the VLE set, the cavity rebuilt from the coordinates and radii has the same segments as ORCA’s, with positions that agree to $10^{-6}$ bohr. From ORCA’s potential on this cavity, equation (1) with its correction $\kappa$ gives ORCA’s corrected screening charges to $10^{-9}$ e, and the σ-profiles differ from ORCA’s by a median relative L1 distance of $2.3 \times 10^{-5}$% (at most $4.2 \times 10^{-5}$%).

Equation (9) multiplied by ORCA’s dielectric scaling factor reproduces ORCA’s corrected dielectric energy to $4.8 \times 10^{-10}$ Eh. It exceeds the dielectric energy of the uncorrected charges by 0.042 kcal $mol^{-1}$ on average over the VLE set, and this difference cancels between geometries of the same molecule to within 0.023 kcal $mol^{-1}$ (20,994 pairs of geometries of 1,290 OMol25 molecules), so conformer weights are unaffected.

## Supplementary Note 13: COSMO-SAC models

The σ-profile, the activity coefficients (equation (13)) and COSMO-SAC 2002 are given in the Methods. The other models differ in the exchange energy $\Delta W(\sigma_m, \sigma_n)$ between two surface segments. Models with hydrogen-bonding levels keep one profile per level, and the sums in those equations run over all bins of all levels.

**COSMO-SAC 2010**[38] divides the σ-profile into $p_i^{\text{nhb}}$ for non-hydrogen-bonding atoms, $p_i^{\text{OH}}$ for OH-type atoms (oxygen bonded to hydrogen, hydrogen bonded to oxygen, and HF) and $p_i^{\text{OT}}$ for OT-type atoms (all other N, O and F atoms and hydrogens bonded to N), with the hydrogen-bonding parts damped by $P^{\text{HB}}(\sigma) = 1 - \exp(-\sigma^2/2\sigma_0^2)$, $\sigma_0 = 0.007$ e $Å^{-2}$, and the removed area moved to $p_i^{\text{nhb}}$. The exchange energy between segments of types $t$ and $s$ is

$$\Delta W(\sigma_m^t, \sigma_n^s) = c_{\text{ES}}(\sigma_m^t + \sigma_n^s)^2 - c_{\text{hb}}(\sigma_m^t, \sigma_n^s)(\sigma_m^t - \sigma_n^s)^2, \qquad c_{\text{ES}} = A_{\text{ES}} + \frac{B_{\text{ES}}}{T^2},$$

where $c_{\text{hb}}(\sigma_m^t, \sigma_n^s)$ is $c_{\text{OH-OH}}$, $c_{\text{OT-OT}}$ or $c_{\text{OH-OT}}$ for hydrogen-bonding types with $\sigma_m^t \sigma_n^s < 0$, and zero otherwise.

**COSMO-SAC DHB(VSEPR)**[39] uses two profiles. A segment is hydrogen-bonding when its atom is typed as a donor or acceptor, its σ has the sign of that type (acceptors positive, donors negative), and it lies within $R_{\text{cut}}^{\text{HB}}$ of a hydrogen-bond center placed on its atom by VSEPR geometry (lone pairs of O and N, hydrogens bonded to N, O or F). For F and for terminal O, the condition is reversed: the segment must lie farther than $R_{\text{cut}}^{\text{HB}}$ from the single point toward the bonded neighbor. $\Delta W$ contains the same electrostatic term $c_{\text{ES}}(\sigma_m + \sigma_n)^2$ and, between two hydrogen-bonding segments, $c_{\text{hb}} \max[0, \sigma_{\text{acc}} - \sigma_{\text{hb}}] \min[0, \sigma_{\text{don}} + \sigma_{\text{hb}}]$.

**COSMO-tSAC**[10] predicts the segment activity coefficients of each liquid from its σ-profile, cavity area and volume with a neural network; the residual part of ln γ then follows from equation (13). Only its final network (41,217 parameters) was fitted to ORCA σ-profiles, by ten models with different seeds and compound-pair splits.

**Supplementary Table 4 | COSMO-SAC parameters fitted to the ORCA DFT surfaces.** Units: σ in e $Å^{-2}$; $A_{\text{ES}}$ and $c_{\text{hb}}$ in kcal $mol^{-1}$ $Å^4$ $e^{-2}$; $B_{\text{ES}}$ in kcal $mol^{-1}$ $Å^4$ $K^2$ $e^{-2}$. COSMO-SAC 2010 and DHB(VSEPR) share $a_{\text{eff}}$, $A_{\text{ES}}$ and $B_{\text{ES}}$; $B_{\text{ES}}/A_{\text{ES}}$ was fixed at 23,561 $K^2$.

| model | parameter | value | origin |
| --- | --- | --- | --- |
| all | $f_{\text{decay}}$; $z/2$; $q_0$ | 3.571064; 5; 79.531954 $Å^2$ | fixed |
| COSMO-SAC 2002 | $f_{\text{pol}}$ | 0.6932 | from the DFT dielectric energies |
| | $a_{\text{eff}}$ | 5.962593 $Å^2$ | fitted to the VLE set |
| | $a_{\text{hb}}$ | 19.086278 $Å^2$ | fitted to the VLE set |
| | $\sigma_{\text{hb}}$ | 0.0084 | fixed |

| model | parameter | value | origin |
| --- | --- | --- | --- |
| COSMO-SAC 2010 and DHB(VSEPR) | $a_{\text{eff}}$ | 5.962593 $Å^2$ | from COSMO-SAC 2002 |
| | $A_{\text{ES}}$ | 5,070.54 | fitted |
| | $B_{\text{ES}}$ | $1.19467 \times 10^8$ | $23{,}561 A_{\text{ES}}$ |
| COSMO-SAC 2010 | $c_{\text{OH-OH}}$; $c_{\text{OT-OT}}$; $c_{\text{OH-OT}}$ | 2,969.0; 1,045.1; 2,436.1 | fitted |
| | $\sigma_0$ | 0.007 | fixed |
| COSMO-SAC DHB(VSEPR) | $c_{\text{hb}}$ | 43,782.1 | fitted |
| | $\sigma_{\text{hb}}$ | 0.007553 | fitted |
| | $R_{\text{cut}}^{\text{HB}}$ | 1.61 Å | scanned |
| COSMO-tSAC | final network | 41,217 parameters × 10 models | fitted |

## Supplementary Note 14: ORCA and ADF DFT surfaces

Published parameters of COSMO-SAC 2002, 2010 and DHB(VSEPR) exist for ADF DFT surfaces (BP86/TZP, Delley cavity)[39,40]. To place the CosMACE–DFT differences of the main text in context, we compared the ORCA DFT surfaces used throughout this work with ADF DFT surfaces.

On the VLE set (Supplementary Table 5), COSMO-SAC 2002 refitted on each surface gives the lower errors on the ORCA DFT surfaces. For COSMO-SAC 2010 and DHB(VSEPR), the published parameters on ADF DFT surfaces give slightly lower errors than our parameters on ORCA DFT surfaces, which were fitted to vapor–liquid and liquid–liquid data together (Methods). The difference comes from the fit objective. Parameters fitted on ORCA DFT surfaces to the vapor–liquid data alone match the pressure errors of the ADF DFT surfaces, with a paired difference per system of −0.01 [−0.14, +0.09] percentage points for COSMO-SAC 2010 and −0.12 [−0.28, +0.01] for DHB(VSEPR) on the 354 systems of Supplementary Table 5.

On the liquid–liquid data of the Chang 2018 set, we use the systems whose data are identical in the ADF files and in our table (166 of the 189 type II and III systems, and 70 type I systems) and count every data point. The ORCA DFT surfaces give lower errors than the ADF DFT surfaces on the 166 type II and III systems and find more of their miscibility gaps: mean per-system RMS deviation in mole fraction 0.101 against 0.114 for COSMO-SAC 2010 and 0.106 against 0.117 for DHB(VSEPR), gaps found for 0.87 and 0.84 against 0.81 and 0.79 of the data points. Our parameters were fitted partly to these data, but the ordering is the same for parameters fitted without any liquid–liquid data (paired difference per system −0.0008 to −0.0015, with confidence intervals that reach zero). On the 70 type I systems, where no hydrogen-bonding terms apply and the two models coincide, the ORCA DFT surfaces find fewer gaps (0.59 against 0.76) and give larger errors (0.215 against 0.180). Over all 236 systems, the mean errors are equal (0.135 against 0.133 for COSMO-SAC 2010, 0.139 against 0.136 for DHB(VSEPR)).

The ORCA DFT surfaces are therefore not worse than the ADF DFT surfaces, with the exception of the liquid–liquid equilibria of type I systems. In every vapor–liquid comparison, the per-system difference between the two DFT protocols (0.24–0.48 percentage points in pressure error) is more than ten times that between CosMACE and ORCA DFT surfaces (at most 0.0232 points).

**Supplementary Table 5 | ORCA and ADF DFT surfaces on the VLE set.** Median over systems [bootstrap 95% CI] and paired ORCA − ADF difference per system (Hodges–Lehmann estimate [95% CI]). COSMO-SAC 2002: refitted on each surface (pressure errors on 358 systems, $\ln \gamma$ on 360). COSMO-SAC 2010 and DHB(VSEPR): refitted on ORCA DFT surfaces, published parameters on ADF DFT surfaces; 354 and 356 systems, because two compounds are missing from the ADF database used with these parameters. COSMO-tSAC has no ADF variant.

| model | AARD-P (%) ORCA | AARD-P (%) ADF | paired difference | $\ln \gamma$ MAE ORCA | $\ln \gamma$ MAE ADF | paired difference |
|---|---|---|---|---|---|---|
| COSMO-SAC 2002 | 4.64 [3.89, 5.24] | 5.37 [4.46, 5.98] | −0.48 [−0.73, −0.28] | 0.083 [0.072, 0.090] | 0.092 [0.083, 0.107] | −0.008 [−0.012, −0.005] |
| COSMO-SAC 2010 | 3.52 [3.37, 4.03] | 3.47 [3.18, 3.77] | +0.31 [+0.11, +0.52] | 0.069 [0.062, 0.075] | 0.063 [0.058, 0.069] | +0.004 [+0.001, +0.007] |
| DHB(VSEPR) | 4.04 [3.64, 4.68] | 3.63 [3.31, 3.92] | +0.24 [+0.03, +0.43] | 0.073 [0.066, 0.082] | 0.066 [0.059, 0.072] | +0.003 [+0.000, +0.006] |

## Supplementary Note 15: Orientation dependence of the screening-charge surface

ORCA’s C-PCM cavity, and our rebuild of it, places the surface points of every atomic sphere on a grid fixed in the laboratory frame[41]. Rotating a molecule before its cavity is built therefore changes the positions, number and areas of the segments and, with them, the $\sigma$-profile and the activity coefficients of the same molecule. This is a property of the COSMO discretization, shared by every surface in this work, and we use its size only as a yardstick for the agreement between CosMACE and DFT.

**DFT.** Five molecules were recomputed with ORCA in six random orientations in addition to the original one (Supplementary Table 18). Between orientations, the $\sigma$-profile changes by a median L1 distance of 10.6% and the 18-solvent panel by 0.023. CosMACE on the same rotated cavities changes by 10.8% and 0.024, whereas CosMACE and ORCA in the same orientation differ by 1.3% and 0.012. On 11 molecules of the route test of Supplementary Note 8 (16–102 atoms), recomputed with ORCA in three random orientations (two for the largest), the DFT surfaces change between orientations as much as CosMACE does. The ratio of the DFT to the CosMACE change is 1.03 (0.97–1.19) for the $\sigma$-profile and 1.00 (0.94–1.10) for the panel, as geometric mean and range over molecules. ADF DFT surfaces are orientation dependent as well. Over nine orientations, the mean L1 distance of a single-orientation $\sigma$-profile from the nine-orientation average is 0.67 times as large with ADF as with ORCA for water and 0.87 times as large for n-hexane.

**CosMACE.** For the 121 compounds of the VLE set and 38 molecules of the Tsai test set, each in ten random orientations, Supplementary Table 19 compares the error of CosMACE against DFT in the original orientation with the change of CosMACE’s own prediction between orientations. On the VLE set, CosMACE-SAC reproduces the DFT-based $\ln \gamma$ to a mean absolute difference of 0.0025, while rotating the molecules changes $\ln \gamma$ by 0.0045. The difference between two averages over N disjoint random orientations falls as $1/\sqrt{N}$ (0.0049, 0.0035, 0.0024 and 0.0022 for $N = 1, 2, 4$ and 5). Rotating the original cavity rigidly together with the molecule, which tests the exact rotational invariance of the model, changes $\ln \gamma$ by $1.7 \times 10^{-7}$. Where precision matters, results can be averaged over a few random orientations. For regular chains this is necessary, because every repeat unit has the same orientation and the error does not average out over the units: for the difference between the central units of a

poly(vinyl acetate) trimer and 7-mer in water, one orientation scatters by 0.089 with ORCA and 0.228 with ADF.

**Supplementary Table 18 | ORCA and CosMACE in seven orientations.** Medians over six rotations against the original orientation ($_0$), and CosMACE against ORCA in the same orientation (all seven).

| molecule | segments | ORCA vs $ORCA_0$: σ-profile L1 (%) / panel | CosMACE vs $CosMACE_0$ | CosMACE vs ORCA |
| --- | --- | --- | --- | --- |
| water | 312 | 27.1 / 0.043 | 26.8 / 0.043 | 1.3 / 0.017 |
| ethanol | 848 | 11.7 / 0.015 | 11.8 / 0.015 | 1.4 / 0.011 |
| acetic acid | 829 | 11.7 / 0.058 | 11.2 / 0.061 | 1.8 / 0.030 |
| aniline | 1,363 | 9.3 / 0.023 | 9.3 / 0.023 | 1.0 / 0.012 |
| perfluorohexane | 1,763 | 1.8 / 0.007 | 1.8 / 0.007 | 0.4 / 0.001 |
| median, all | — | 10.6 / 0.023 | 10.8 / 0.024 | 1.3 / 0.012 |

**Supplementary Table 19 | Error of CosMACE against DFT and change between orientations.** Medians over molecules (error, original orientation) and over molecule × rotation pairs (change, rebuilt cavity, against the original orientation of the same model). The VLE set is in the training data; the 38 Tsai molecules are not.

| quantity | set | error vs DFT | change between orientations |
| --- | --- | --- | --- |
| σ-profile L1 (%) | VLE set | 1.1 | 5.5 |
| | Tsai, held out (38) | 1.1 | 3.9 |
| 18-solvent panel, ln γ∞ RMS | VLE set | 0.0071 | 0.0135 |
| | Tsai, held out (38) | 0.0134 | 0.0250 |
| VLE set ln γ, weighted MAE | 62,110 values | 0.0025 | 0.0045 |

## Supplementary Note 16: Level of theory

Refitted to each surface, COSMO-SAC 2002 has its lowest mean error on ωB97M-V surfaces, by 6–8%, and its lowest median pressure error, by 0.3–0.4 points, but with compounds resampled the difference in mean error excludes zero only for $r^2$SCAN-3c (Supplementary Table 20).

**Design.** The refits use the VLE set, with $a_{\text{eff}}$ and $a_{\text{hb}}$ free and the folds and search of the 2002 fit (Methods; Supplementary Note 9). Each quantum-chemical level has its own $f_{\text{pol}}$ from its gas-phase and conductor energies; fixed-charge surfaces keep 0.6932, because they have no response to the conductor. Each level is compared with ωB97M-V by the difference in out-of-fold mean absolute error in ln γ. The 360 pairs contain 121 compounds, which recur across systems, so the intervals come from resampling the compounds with replacement, each pair weighted by the product of the multiplicities of its two compounds (10,000 draws).

**Supplementary Table 20 | COSMO-SAC 2002 refitted to each surface.** Out-of-fold errors in $\ln \gamma$ on the VLE set (360 compound pairs). Pressure error: median AARD-P at the all-data refit. Liquid–liquid: Chang 2018 set, types II and III, 189 systems, at the all-data refit, not part of the fit; gap, fraction of measured points with a predicted gap; median, median over systems of the per-system root-mean-square deviation in mole fraction over all measured points. The liquid–liquid columns use surfaces at the ωB97M-V/def2-TZVPD minima at every level.

| Surface | MAE | Difference from ωB97M-V [95%] | RMSE | Pressure error (%) | Gap | Median | $f_{\text{pol}}$ |
|---|---|---|---|---|---|---|---|
| ωB97M-V/def2-TZVP | 0.1064 | | 0.2343 | 4.64 | 0.804 | 0.0658 | 0.6932 |
| BP86/def2-TZVP | 0.1126 | +0.0062 [−0.0007, +0.0126] | 0.2355 | 4.96 | 0.735 | 0.0968 | 0.6804 |
| $r^2$SCAN-3c | 0.1135 | +0.0071 [+0.0009, +0.0135] | 0.2359 | 4.98 | 0.782 | 0.0751 | 0.6814 |
| BP86/def2-SVP | 0.1151 | +0.0086 [−0.0031, +0.0204] | 0.2341 | 5.02 | 0.697 | 0.0856 | 0.7181 |

The root-mean-square error shows no difference at any level. By the number of hydrogen-bond donors in the pair (0, 1, 2), the mean absolute error is 0.082, 0.139, 0.109 for ωB97M-V, 0.086, 0.151, 0.102 for BP86/def2-TZVP and 0.091, 0.148, 0.097 for $r^2$SCAN-3c, so the cheaper levels are ahead for two-donor pairs. No fit reaches a bound of the search at these levels.

**Cost.** On one node with one rank (12 molecules of 2–23 atoms), ωB97M-V takes 13.1 times as long as BP86/def2-TZVP, 16.2 times as long as $r^2$SCAN-3c and 30.1 times as long as BP86/def2-SVP, by the sum of the times. On the 48 molecules of the route test below 50 atoms, on one node and one rank, the ratios are 15.1, 21.8 and 41.6. Measured on one machine at the same core count (Xeon E5-2686 v4, shared with other jobs throughout, load 36–57), on the three 104-atom conformers of Fig. 1b, from the geometry to the charges, an earlier CosMACE model takes 14.5 s at four threads, of which about 9.3 s is the dense solve, $r^2$SCAN-3c 401 s (range 377–427) and BP86/def2-TZVP 599 s (range 581–608) at four ranks, factors of about 28 and 41. ωB97M-V and BP86/def2-SVP were not run at four ranks. At 36 ranks, on a node of the type that ran the ωB97M-V calculations of Fig. 1b and with no other jobs on it, the same inputs take 97.4 s with $r^2$SCAN-3c, 152.2 s with BP86/def2-TZVP and 68.3 s with BP86/def2-SVP (means over the three conformers of the median of three runs). These runs keep the settings of the four-core runs, ORCA’s default SCF convergence and integration grid, whereas the ωB97M-V calculations use TightSCF and DefGrid3. Against 9.7 s for CosMACE at 36 threads, these are factors of 10.0, 15.7 and 7.0, and 86 for ωB97M-V (836 s); for chignolin (168 atoms), they are 11.7, 20.4 and 7.4, and 105.

**Relaxation.** With MACE-OMol, on the same machine, from conformer-generator starts without a force field, to a largest force of 0.05 eV $Å^{-1}$, the three peptides take 31 s and 128 steps on average on one GTX 1080 Ti. On the CPU at four threads, one relaxation finished, 123 steps in 487 s, a second stopped at the 15 min limit and the third did not start. That one relaxation takes longer than the $r^2$SCAN-3c single point on the same conformer, 377 s, and less than BP86/def2-TZVP, 608 s. The factors above do not include it, and no other geometry optimizer was timed. Added to both routes, a relaxation of that length would leave a gain over ωB97M-V of about 2.7, with the relaxation at four threads and the single points at 36 cores. The roughly 30 s on an H200 of Fig. 1a is a different measurement, 646 steps from a force-field start to a largest force of $10^{-3}$ eV $Å^{-1}$.

**Fixed-charge surfaces.** Refitted in the same way, both have much larger errors. The mean absolute error is 0.1509 with MMFF94 charges and 0.2557 with GFN2-xTB charges, 42% and 140% above that of ωB97M-V on the same pairs, and the median pressure error is 7.03% and 11.71%. With GFN2-xTB charges both parameters are at the upper bounds of the search in every fit, so a wider range could lower its error. MMFF94 has no charges for $CS_2$, whose six systems leave the comparison, and exactly zero charges on 16 compounds of the VLE set.

**Sensitivity to $f_{pol}$.** Refitting the quantum-chemical levels at 0.6932 instead of their own values moves their differences from ωB97M-V by at most 0.003, to +0.0119 for BP86/def2-SVP, +0.0050 for BP86/def2-TZVP and +0.0058 for $r^2$SCAN-3c.

**Against experiment at each level’s own parameters.** Log $K_{ow}$ of the 48 molecules of the route test below 50 atoms was computed with all levels, with one structure in both phases and profiles averaged at each level’s own $a_{eff}$ (Supplementary Table 21). With SG and dSG the intervals place no cheaper level behind ωB97M-V; with SG, BP86/def2-TZVP and $r^2$SCAN-3c have the lower RMSE, by 0.097 [0.049, 0.142] and 0.035 [0.002, 0.068]. Only FH separates the levels. This says nothing about large molecules.

**Supplementary Table 21 | Log $K_{ow}$ against experiment at each level’s own parameters.** RMSE, with bias in parentheses.

| Surface | SG | dSG | FH |
| --- | --- | --- | --- |
| ωB97M-V/def2-TZVP | 1.003 (+0.50) | 0.851 (+0.23) | 0.987 (−0.54) |
| BP86/def2-TZVP | 0.907 (+0.33) | 0.801 (+0.06) | 1.077 (−0.71) |
| $r^2$SCAN-3c | 0.969 (+0.43) | 0.837 (+0.15) | 1.032 (−0.61) |
| BP86/def2-SVP | 0.866 (−0.07) | 0.914 (−0.35) | 1.419 (−1.12) |

## Supplementary Note 17: Timing

The 26 stable structures timed on both devices (Methods) were chosen evenly in the logarithm of size from the VLE set, the common compounds, the Tsai set, three cyclic-peptide conformers (104 atoms), poly(ethylene glycol) oligomers $HO–(CH_2CH_2O)_n–H$ and the proteins chignolin (PDB 5AWL), Trp-cage (1L2Y), the villin headpiece HP35 (1YRF), crambin (1CRN) and lysozyme (193L, all residues neutral, water and ions removed). The three larger proteins are model structures of the Fab fragments of omalizumab (6,526 atoms, +2) and trastuzumab (6,478 atoms, +7) and human serum transferrin (3QYT, 10,357 atoms, −3; iron, carbonate, glycans and water removed). The proteins up to lysozyme were relaxed with MACE-OMol; the hydrogens of the three larger proteins were placed and minimized with the CHARMM36m force field, heavy atoms fixed. Geometry optimization is not part of the reported times. On the GPU, equation (1) was solved by conjugate gradients; on the CPU, by LU decomposition, except for lysozyme, whose dense matrix (156 GB) exceeds the node’s memory and which was solved by matrix-free conjugate gradients. The three cheaper levels of the route test were timed like the DFT reference (Methods), on the same node type with 36 ranks, but with ORCA’s default SCF convergence and integration grid instead of TightSCF and DefGrid3 (Supplementary Note 16).

The times of Fig. 1c were measured in the same way on the 64 molecules of the route test with 12–66 atoms (mean 36), at their MACE-OMol structures, one job at a time on another machine with two Intel Xeon E5-2686 v4 processors (36 cores). ORCA ran once per molecule and level, $\omega$B97M-V included, with four MPI ranks and otherwise the settings of the 36-rank runs. CosMACE ran on the CPU with four threads and on one NVIDIA GTX 1080 Ti of the same machine, and its times are medians of three runs. The MMFF94 route was timed as the computation of the charges plus the cavity construction and charge solve of a CosMACE run on the CPU.

## Supplementary Note 18: Models that learn the σ-profile directly

Learning the potential and solving exactly gives surfaces much closer to DFT than learning the σ-profile directly (Supplementary Table 6), but neither approach is consistently closer to experiment on the sets tested here.

**Models.** S1 is a graph network on the SMILES (GINE-type message passing, 4.6 million parameters). S2 is a residual multilayer perceptron on frozen MACE-OMol invariants at the geometry (32.7 million parameters), with no cavity and no solve. Both give each atom a nonnegative area, a volume and a distribution over the 101 bins of the σ-profile, summed over atoms. Both were trained on the 16,685 Tsai-set entries of our training split (884 for validation) with relative L1, area, volume and panel terms, for 60 epochs, seed 1. CosMACE has 45,098 entries in all, so this comparison favors it. The configuration was selected on the panel of 200 validation molecules among 25 runs.

**Selection.** The selection used a threshold that sets very small far-tail bins to zero, because a softmax cannot output zero and the panel is sensitive to those bins. The threshold favors the surrogates, and it halves the panel of S2. Training was limited to 60 epochs by time, which leans against them: for S2, 120 epochs lower the validation panel by 12%.

**Supplementary Table 6 | Direct models against CosMACE, on the panel and the σ-profile.** Medians; paired ratio CosMACE / direct model, geometric mean with 95% bootstrap interval; below 1 means CosMACE is closer. Direct models use their predicted area and volume. Seed 1; on the Tsai test set, further seeds give panel ratios of 0.122 for S1 and 0.272–0.278 for S2.

| Set | Model | Panel | L1 (%) | Panel ratio | L1 ratio | Area, volume error |
| --- | --- | --- | --- | --- | --- | --- |
| Tsai test (1,563) | CosMACE | 0.0080 | 1.0 | | | exact cavity |
| | S1 | 0.0613 | 7.6 | 0.118 [0.112, 0.125] | 0.140 [0.137, 0.143] | 0.43%, 0.22% |
| | S2 | 0.0262 | 5.3 | 0.276 [0.263, 0.290] | 0.201 [0.196, 0.205] | 0.22%, 0.18% |
| Route (104) | CosMACE | 0.0142 | 1.4 | | | exact cavity |
| | S1 | 0.309 | 13.9 | 0.044 [0.038, 0.052] | 0.102 [0.095, 0.109] | 1.7%, 1.5% |
| | S2 | 0.087 | 7.6 | 0.153 [0.131, 0.178] | 0.185 [0.175, 0.195] | 0.5%, 0.7% |

**Fixed charges.** On 300 random molecules of the Tsai test set, with the potential of the atomic charges on the cavity surface and the same exact solve, the median RMSE and panel are 0.217 V and 0.57 for MMFF94, 0.318 V and 1.44 for GFN2-xTB in the gas phase and 0.284 V and 1.04 for GFN2-xTB with ALPB water, against 0.0071 V and 0.0093 for CosMACE on the same molecules.

**Against experiment.** S1’s RMSE lies inside CosMACE’s interval on the 249 octanol/water points of FlexiSol, so the three-dimensional route shows no gain against experiment over a graph surrogate on this set (Supplementary Table 7). S2 has no dielectric energy, so it cannot pick a structure per phase and uses the water-phase structure. At one structure in both phases,

CosMACE is lower than S1 by 0.33 [0.21, 0.45] with seed 1 and by 0.16 [0.01, 0.30] with seed 2, and lower than S2 by 0.08–0.10 over three seeds, with intervals above zero. DFT surfaces give the same values as CosMACE in both designs, so the surface does not decide this comparison. On the route test of Supplementary Note 8, the direct models are, if anything, closer to experiment. On its 104 molecules, with SG, the RMSE is 4.33 for CosMACE, 4.31 for DFT, 4.26 for S1 and 4.16 for S2; the sample is uniform within size strata, so 40 of the 104 molecules have 70 atoms or more and dominate these values. The paired differences from CosMACE are −0.07 [−0.31, +0.17] and −0.21 [−0.56, +0.15] for S1 with seeds 1 and 2, and −0.17 [−0.41, +0.01], −0.25 [−0.45, −0.10] and −0.17 [−0.33, −0.05] for S2 with seeds 1, 2 and 3. Both direct models are lower than CosMACE in every size stratum from 30 atoms on; below 100 atoms the four RMSEs agree within 0.16, and at 100 atoms or more (20 molecules) they are 8.35, 8.33, 8.23 and 8.02. On all 104 molecules the direct models stay further from DFT (Supplementary Table 6), so being closer to DFT does not bring these molecules closer to experiment.

**Supplementary Table 7 | Log K on the octanol/water points of FlexiSol, COSMO-SAC 2002 with SG.** RMSE with 95% interval over molecules, bias and Pearson r.

| Row | RMSE | Bias | r |
| --- | --- | --- | --- |
| CosMACE, structure per phase | 2.033 [1.705, 2.369] | +1.02 | 0.78 |
| DFT, structure per phase | 2.023 [1.699, 2.354] | +1.01 | 0.78 |
| CosMACE, one structure | 1.843 [1.568, 2.128] | +0.86 | 0.81 |
| DFT, one structure | 1.838 [1.565, 2.120] | +0.85 | 0.81 |
| S1, seed 1 | 2.168 [1.908, 2.432] | +1.40 | 0.80 |
| S1, seed 2 | 2.002 [1.778, 2.228] | | |
| S2, water-phase structure, seed 1 | 1.946 [1.660, 2.238] | +1.03 | 0.81 |
| S2, water-phase structure, seeds 2 and 3 | 1.920, 1.923 | | |
| S2, octanol-phase structure | 2.041 [1.762, 2.321] | +1.18 | 0.80 |

**Conformers.** On the 60 conformers of 20 cyclic peptides, compared with DFT, the error in $\Delta G_{\mathrm{tr}}$ is 0.090 kcal $mol^{-1}$ for CosMACE, 0.587 for S2 and 7.15 for S1, which has one profile per peptide. Within a peptide, the root-mean-square error over pairs of conformers is 0.140 for CosMACE and 0.71–0.83 for S2 over three seeds, and the sign of the difference agrees in all pairs for CosMACE and in 92–95% for S2.

**Cost.** Direct models are faster than CosMACE at inference: on a 1080 Ti GPU and a median of 28 atoms, 27 ms for S1 and 76 ms for S2 per molecule, on a saturated GPU; on two CPU threads, 11 ms and 235 ms.

# Supplementary Fig. 1

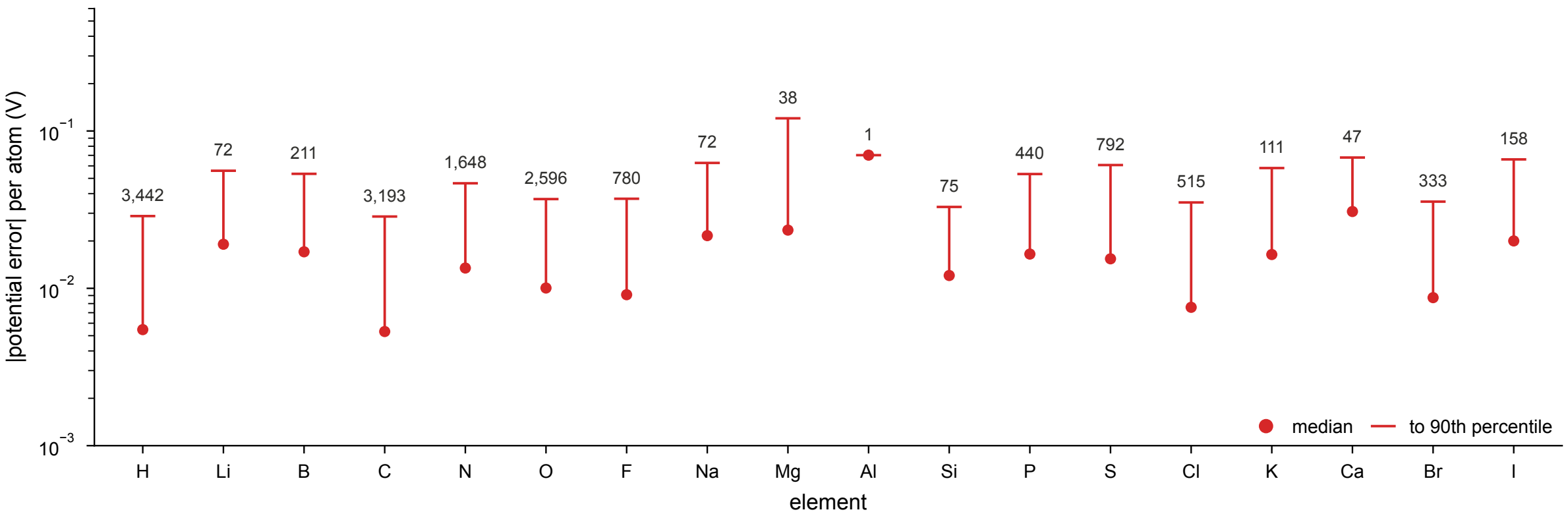

**Supplementary Fig. 1 | Potential error by element.** Median and 90th percentile of the absolute potential error per atom (the error averaged over the surface patch of the atom) on held-out molecules; the numbers give how many held-out molecules contain the element. Al is one atom of one molecule, and Be, As, Se and Sb occur in no held-out molecule. Of the structures containing Li, Na, K, Mg or Ca, 87–98% per element are off the minimum, so these elements cannot be compared directly with those of organic molecules at equilibrium.

# Supplementary Fig. 2

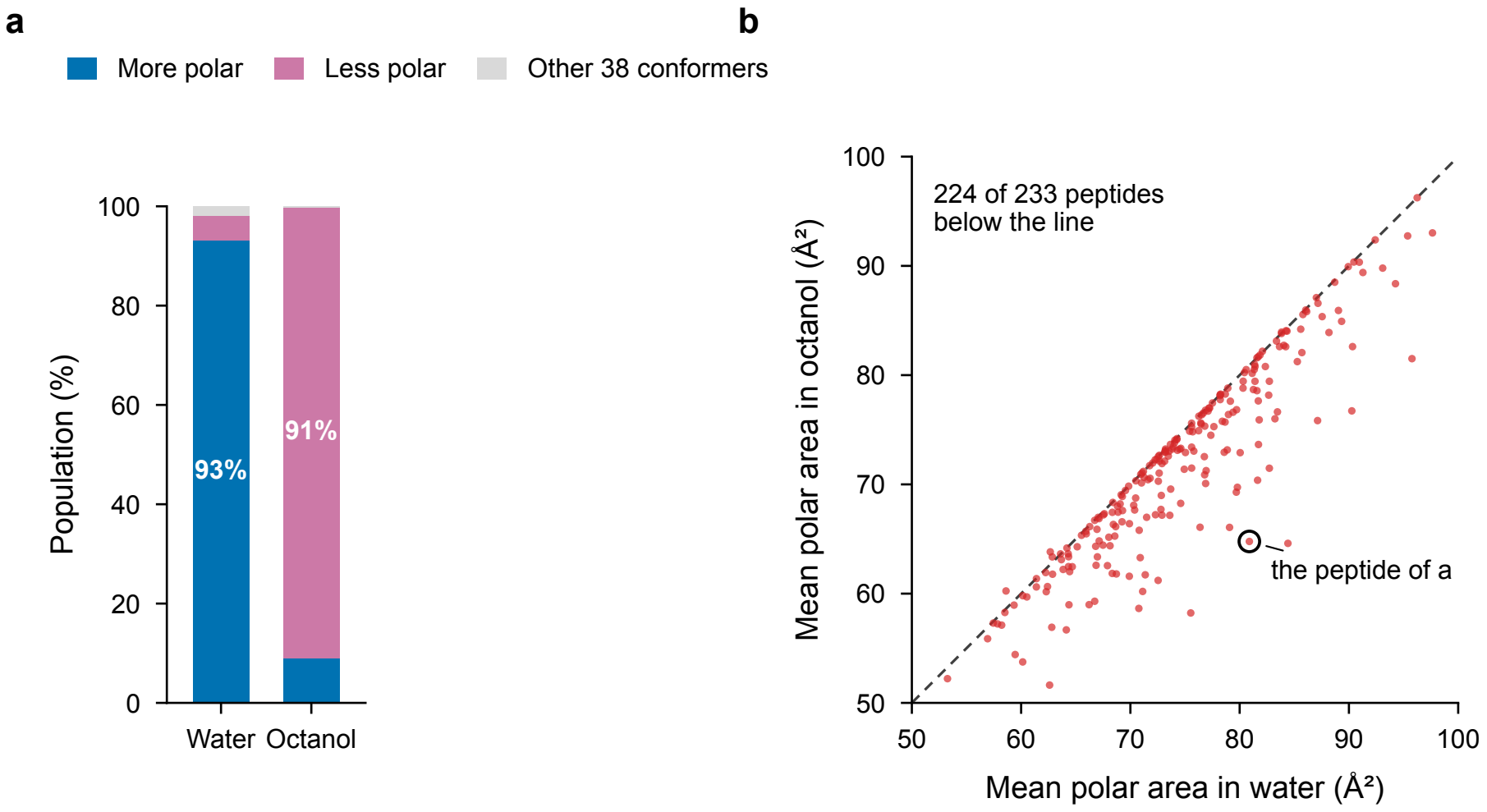

**Supplementary Fig. 2 | Conformer populations of cyclic peptides in water and in octanol.** **a**, Populations of two conformers of one cyclic hexapeptide (CycPeptMPDB SCL7-Me-03, 102 atoms, 40 conformers) in water and in water-saturated octanol, from equation (22) with COSMO-SAC 2002 and CosMACE surfaces, and the other 38 conformers in grey. The more polar conformer has a polar area of 81.7 $Å^2$ and the less polar one 63.0 $Å^2$. The peptide was chosen because its two most populated conformers are the same two in both solvents, each with more than 90% in one of them. **b**, Population-weighted mean polar area of the 233 cyclic peptides in octanol against that in water, with the line of equal area. The circle marks the peptide of **a**. Polar area is the part of the surface with $|\sigma| > 0.0084$ e $Å^{-2}$.